\documentclass[smallcondensed, nospthms]{svjour3}

\usepackage{amsmath,amsfonts,amssymb,amscd,amsthm,amsbsy}
\usepackage{bm}

\allowdisplaybreaks

\usepackage[nointegrals]{wasysym}

\usepackage{amsthm}

\usepackage{upgreek}
\usepackage[cal=dutchcal,scr=rsfs]{mathalfa}

\usepackage{tikz}
\usetikzlibrary{calc,arrows.meta,positioning,fit}

\usepackage{graphicx}

\usepackage{subfigure}

\usepackage{natbib}
\bibpunct{(}{)}{;}{a}{}{,}

\usepackage{appendix}
\usepackage{siunitx}           
\usepackage{booktabs}
\usepackage{makecell}

\usepackage{pdflscape}
\usepackage{longtable}
\usepackage{tabularx}

\usepackage[table]{xcolor}  
\definecolor{rowgray}{gray}{0.97}

\usepackage[table]{xcolor}
\usepackage{booktabs}
\usepackage{colortbl}

\definecolor{tblBase}{HTML}{FBF7EF}   
\definecolor{tblZebra}{HTML}{F2EDE3}  
\definecolor{tblHeader}{HTML}{2D2620} 
\definecolor{tblAccent}{HTML}{E4EDF0} 
\definecolor{tblRule}{HTML}{5A4A3F}   
\definecolor{tblText}{HTML}{201A15}   
\definecolor{tblTerm}{HTML}{1F2E3D}   
\definecolor{tblHeadText}{HTML}{FBF7EF}

\definecolor{terrestrial}{HTML}{C5E2B4}
\definecolor{cislunar}{HTML}{2167AC}
\definecolor{gateway}{HTML}{4B0082}
\definecolor{circumlunar}{HTML}{9093AE}
\definecolor{translunar}{HTML}{47B6C0}
\definecolor{circumsolar}{HTML}{FCFADA}
\definecolor{geolunar}{HTML}{C77C2A}
\definecolor{crossregime}{HTML}{B0B5BA}

\usepackage{caption}
\usepackage{mathtools} 

\usepackage[normalem]{ulem}

\makeatletter
\renewcommand{\makeheadbox}{}

\date{}
\makeatother

\makeatletter
\renewcommand\subsection{\@startsection{subsection}{2}{\z@}%
    {-10.5dd plus-4pt minus-2pt}{10.5dd}%
    {\normalsize\upshape}}
\makeatother
    
\usepackage[colorlinks=true,allcolors=blue]{hyperref}

\begin{document}	

\title{Translunar mean-motion resonance zones, heteroclinic transport, and circumterrestrial interlopers}

\titlerunning{Translunar mean-motion resonance zones}

\author{
Anjali Rawat \and
Bhanu Kumar \and \\
Aaron J. Rosengren \and 
Shane D. Ross
}

\authorrunning{A. Rawat et al.}

\institute{Anjali Rawat \at Department of Aerospace and Ocean Engineering, Virginia Tech, Blacksburg, VA 24061, USA \\
\email{anjalirawat@vt.edu} 
\and Bhanu Kumar \at European Space Operations Centre (ESA-ESOC), 64293 Darmstadt, Germany
\and Aaron J. Rosengren \at Department of Mechanical and Aerospace Engineering, UC San Diego, La Jolla, CA 92037, USA 
\and Shane D. Ross \at Department of Aerospace and Ocean Engineering, Virginia Tech, Blacksburg, VA 24061, USA
\and Portions of this work were presented at the {\itshape AAS/AIAA Astrodynamics Specialist Conference} (Boston, Massachusetts, 2025; Paper AAS 25-569), the {\itshape 7th International Workshop on Key Topics in Orbit Propagation Applied to Space Situational Awareness (KePASSA)} (Toulon, France, 27--29 May 2026), and the {\itshape 30th International Symposium on Space Flight Dynamics (ISSFD)} (Toulouse, France, June 2026).}

\maketitle

\begin{abstract}

The translunar realm---the region beyond the Moon yet within Earth's Hill sphere, and in this sense a circumterrestrial analogue of the trans-Neptunian region---is dominated by a complex network of lunar and solar mean-motion resonances (MMRs). Cislunar space, by contrast---the Earthward region interior to the Moon's orbit---is dynamically analogous to the main asteroid belt: the Moon acts as an exterior perturber, generating a ladder of interior lunar resonances that structures orbital phase space. Here, we study $1{:}n$-type lunar exterior MMRs, namely $1{:}2$, $1{:}3$, and $1{:}4$, in the Earth--Moon planar circular restricted three-body problem (PCR3BP) via apogee Poincar\'e maps in the synodic longitude of perigee--semi-major axis $(\varpi, a)$ plane. Each $1{:}n$ resonance exhibits an embedded manifold structure comprising weak and strong unstable periodic orbits. We delineate their regions of influence---resonance zones---using the semi-major-axis extent of the bounding separatrices and assemble a global dynamical map in the semi-major axis--eccentricity $(a,e)$ plane, revealing zones whose semi-major-axis extents range from cislunar values to nearly Earth's Hill radius within this Earth--Moon model, with substantial mutual overlap. Heteroclinic connections between translunar ($1{:}3$) and cislunar ($2{:}1$, $3{:}1$) resonances are identified through $L_1$--$L_2$ Lyapunov-orbit-tube dynamics, and operational times-of-flight are estimated via a point-to-set proximity measure. Catalog-anchored dynamical reconstructions of ballistic objects in translunar space---circumterrestrial interlopers that undergo translunar--cislunar transitions (Explorer~33 (AIMP-D), Falcon~9~R/B~40391, and CZ-3B~R/B~39459) and a wholly translunar comparator (CZ-3B~R/B~43846)---are overlaid onto PCR3BP Poincar\'e maps, and spatial CR3BP propagations from corresponding initial conditions qualitatively reproduce the principal resonant and chaotic regions sampled by these trajectories and, in several cases, their resonance transitions, supporting the PCR3BP as a baseline model for a portion of the translunar province. The resulting resonance--transport architecture provides a baseline dynamical framework for artificial circumterrestrial interlopers, and may also contribute to understanding the temporary capture and transport of natural small bodies moving between circumsolar, translunar, and cislunar space.

\end{abstract}


\section{Introduction}

Circumterrestrial space can be divided into three distinct regions, following the spatiographic partition proposed by~\citet{rosengren2026primer}: \emph{cislunar} space, extending from Earth to the Earth--Moon $L_1$ point; the \emph{lunar gateway and co-orbital zone}, encompassing the Moon's orbital neighborhood between $L_1$ and $L_2$; and the \emph{translunar} regime, extending from beyond $L_2$ to Earth's Hill sphere. This threefold radial division is a shorthand adopted for the present study rather than the complete partition of~\citet{rosengren2026primer}, which further distinguishes the terrestrial region from the cislunar province, the circumlunar enclave from the shared lunar co-orbital/gateway province, and the inner translunar domain from the outer and fringe domains. Moreover, the $L_1$ and $L_2$ distances serve only as nominal radial markers: the zero-velocity curves and the dividing surfaces that govern transit are not concentric circles. The translunar regime harbors a complex network of lunar and solar mean-motion resonances whose global dynamical structure remains largely uncharted. Dynamically, this outer circumterrestrial province admits two complementary descriptions: it is the exterior realm of the Earth--Moon system, where the Moon acts as an interior perturber, while simultaneously lying within the Earth-associated secondary realm of the Sun--(Earth\texttt{+}Moon) system~\citep{rosengren2026primer, rosengren2026translunarIAC}. In this sense, its resonance architecture is more closely analogous to that of the trans-Neptunian region than to a simple outward continuation of cislunar space. The analogy has limits, however: the Earth--Moon mass ratio is more than two hundred times that of Neptune to the Sun, a comparatively wide lunar gateway connects the translunar and cislunar regions, and the solar tide, which is absent from an Earth--Moon-only model, becomes increasingly important toward Earth's Hill sphere~\citep{rosengren2026primer}. Here, we adopt the first of these viewpoints and study the translunar region primarily through the Earth--Moon planar circular restricted three-body problem (PCR3BP). Despite its proximity to the increasingly active cislunar region interior to the Moon's orbit, the translunar regime has received comparatively little attention: most dynamical studies have concentrated on the Lagrange-point neighborhoods and the interior Earth--Moon domain. Yet this exterior realm is of interest both for mission design and for the dynamics of weakly bound natural objects---its resonant and manifold structures can support low-energy ballistic transport between the translunar and cislunar regions, while pockets of quasi-periodic motion may provide temporary confinement for spacecraft or naturally captured small bodies.

Unlike the comparatively more regular interior cislunar regime, the exterior Earth--Moon phase space is substantially more chaotic and contains both asymmetric stable libration islands and unstable resonant structures whose global dynamical influence remains poorly characterized~\citep{winter1997resonance}. Although asymmetric exterior resonances are familiar from planetary dynamics, resonance atlases developed for very low mass-ratio systems---such as the exterior Neptune resonances studied by~\citet{lan2019neptune} using perigee Poincar\'e maps---do not extend directly to the much larger Earth--Moon mass ratio. \citet{kumar2024survey} demonstrated that apogee-based Poincar\'e maps provide a clearer representation of the resonant dynamics in this exterior regime. Moreover, these studies have focused primarily on the widths and stability of the libration regions, leaving the separatrix geometry and associated transport properties of the unstable resonances largely unquantified~\citep{malhotra2023non}.  For the trans-Neptunian region, \citet{voyatzis2005symmetric} computed the symmetric and asymmetric periodic families of the exterior $1{:}2$, $1{:}3$ and $1{:}4$ resonances with Neptune and used $(x,\dot{x})$ Poincar\'e sections to show how the phase-space topology changes as the asymmetric orbits bifurcate from the symmetric ones, but did not compute the invariant manifolds of the unstable orbits or characterize the resonances globally. For the Sun--Jupiter system, \citet{pan2022resonant} identified the $1{:}2$ and $1{:}3$ asymmetric families together with their bifurcations from the symmetric families and their stability. Most recently, \citet{cui2026cislunar} computed the planar symmetric $1{:}2$, $1{:}3$ and $1{:}4$ exterior resonant families in the Earth--Moon system, located their tangent and period-doubling bifurcations, and continued the planar asymmetric families that branch from them. However, the stability of the asymmetric branches themselves, and the way these bifurcations organize the surrounding phase space, were not examined. \citet{belbruno2008resonance} and~\citet{topputo2008resonant} identified resonance hopping from cislunar to translunar resonances through the weak stability boundary, but did not compute the invariant manifolds of the unstable resonant orbits and their heteroclinic connections that underlie this transport. \citet{guido2026arches} showed that the invariant manifolds of first-order MMRs underlie the Sun--Jupiter ``arches of chaos'' and identified direct interior--exterior heteroclinic connections that bypass the $L_1$/$L_2$ tubes, while invariant-manifold connections between Earth--Moon interior--exterior resonant families have been demonstrated in spatial settings~\citep{VaqueroHowell2014, BonaseraBosanac2023}. In neither case, however, have the associated transport times-of-flight been systematically quantified. In the planar problem, \citet{lei2018resonance} constructed interior--exterior resonance-transition periodic orbits mediated by lunar multiple periodic orbits rather than by the invariant manifolds of the unstable resonant orbits themselves. Finally, the relationship between this PCR3BP resonance structure and the observed trajectories of cataloged translunar spacecraft and rocket bodies identified by~\citet{rosengren2026primer} has not, to the authors' knowledge, been systematically examined.

This work addresses these gaps through three interrelated contributions. First, the $1{:}2$, $1{:}3$, and $1{:}4$ exterior lunar MMRs are characterized using apogee Poincar\'e maps in the $(\varpi,a)$ plane. Each $1{:}n$ resonance exhibits a bifurcation structure in which two asymmetric stable libration islands, enclosed by the separatrices of a symmetric weakly unstable periodic orbit, are embedded within the larger separatrix structure of a symmetric strongly unstable periodic orbit. We delineate the regions of influence of these unstable resonances---here termed \emph{resonance zones}---from the semi-major-axis extent of their bounding separatrices and assemble these zones across Jacobi constant into a global dynamical map projected onto the $(a,e)$ plane. The resulting map shows that the combined resonance zones extend inward across lunar distance into cislunar space and outward toward Earth's Hill sphere, with substantial mutual overlap that can facilitate inter-resonance transport. The $1{:}2$ resonance, being nearest the Moon and therefore most strongly perturbed by it, exhibits a particularly intricate topology: the $L_2$ invariant-manifold tubes deform its lower separatrix structure and create direct phase-space pathways between the translunar and cislunar realms.

Second, heteroclinic connections linking the $1{:}3$ exterior resonance to the $2{:}1$ and $3{:}1$ interior resonances are identified by exploiting the invariant-manifold tubes associated with the $L_1$ and $L_2$ Lyapunov orbits. These connections demonstrate the existence of low-energy ballistic pathways across the lunar gateway between the translunar and cislunar regimes, with corresponding times-of-flight estimated using a point-to-set proximity measure. Third, three-dimensional dynamical reconstructions of representative artificial objects occupying or traversing translunar space---Explorer~33 (AIMP-D; 02258), Falcon~9~R/B (40391), and two CZ-3B rocket bodies (43846 and 39459)---are constructed from two-line element (TLE) histories and projected onto PCR3BP Poincar\'e maps at their corresponding mean Jacobi constants. Spatial CR3BP propagations from selected initial conditions qualitatively reproduce the principal stable and chaotic regions sampled by these reconstructed trajectories and, in several cases, their key resonance transitions; however, they do not reproduce the exact detailed trajectory or chronological sequence of resonance transitions. This supports the Earth--Moon CR3BP as a useful baseline model for portions of the translunar regime despite non-negligible solar perturbations. We refer to objects that migrate across the lunar gateway/co-orbital region between the cislunar and translunar realms as \emph{circumterrestrial interlopers}. Although the examples considered here are artificial celestial bodies, the same resonance--manifold transport mechanisms may also organize the temporary capture and redistribution of natural small bodies within Earth's gravitational domain.

The remainder of the paper is organized as follows. Section~\ref{sec:framework} introduces the dynamical framework, including the PCR3BP equations, the apogee Poincar\'e section, and the computation of periodic orbits and their invariant manifolds. Section~\ref{sec:MMR} describes the principal dynamical features of the exterior $1{:}n$ lunar MMRs, with emphasis on the strong and weak unstable families and their embedded phase-space structure. Section~\ref{sec:zones_local} defines and delineates the resonance zones of the $1{:}2$, $1{:}3$, and $1{:}4$ MMRs and examines their interaction with the $L_2$ invariant-manifold tubes. Section~\ref{sec:zones_global} assembles these local structures into a global dynamical map across Jacobi constant, projected onto the $(a,e)$ plane and compared with the observed distribution of translunar objects. Section~\ref{sec:transfers} identifies heteroclinic connections between exterior and interior resonances through $L_1$--$L_2$ tube dynamics and estimates the associated times-of-flight. Section~\ref{sec:ephem} compares dynamical reconstructions of circumterrestrial interlopers with the PCR3BP phase-space structure and assesses the extent to which the restricted problem captures their principal dynamical transitions. Section~\ref{sec:conclusion} summarizes the main findings and their implications for transport across the cislunar--translunar boundary.

\section{Dynamical Framework}
\label{sec:framework}

\subsection{Planar Circular Restricted Three-Body Problem}
\label{subsec:PCR3BP}

The planar circular restricted three-body problem (PCR3BP) describes the motion of a massless particle under the gravitational influence of two primaries---here, the Earth and Moon---that move on circular orbits about their common barycenter. In normalized units, the inter-primary distance and combined mass are unity, and the angular velocity of the rotating frame is also unity, such that the orbital period of the primaries is $2\pi$. Distances are expressed in normalized distance units (NDU, the Earth--Moon separation) and times in normalized time units (TU, the inverse of the lunar mean motion). The dynamics depend solely on the mass ratio
\begin{equation}
    \mu = \frac{m_2}{m_1+m_2},
    \label{eq:mass_ratio}
\end{equation}
where $m_1$ and $m_2$ denote the masses of the Earth and Moon, respectively. For the Earth--Moon system, we adopt
\begin{equation}
    \mu = 1.2150584270571545 \times 10^{-2},
\end{equation}
{\sloppy which corresponds to the Earth--Moon mass ratio $m_1/m_2=81.3005690699$ of the JPL ephemeris DE421~\citep{folkner2009planetary}.\par}

\begin{figure}
    \centering
        \includegraphics[
            width=0.5\columnwidth
        ]{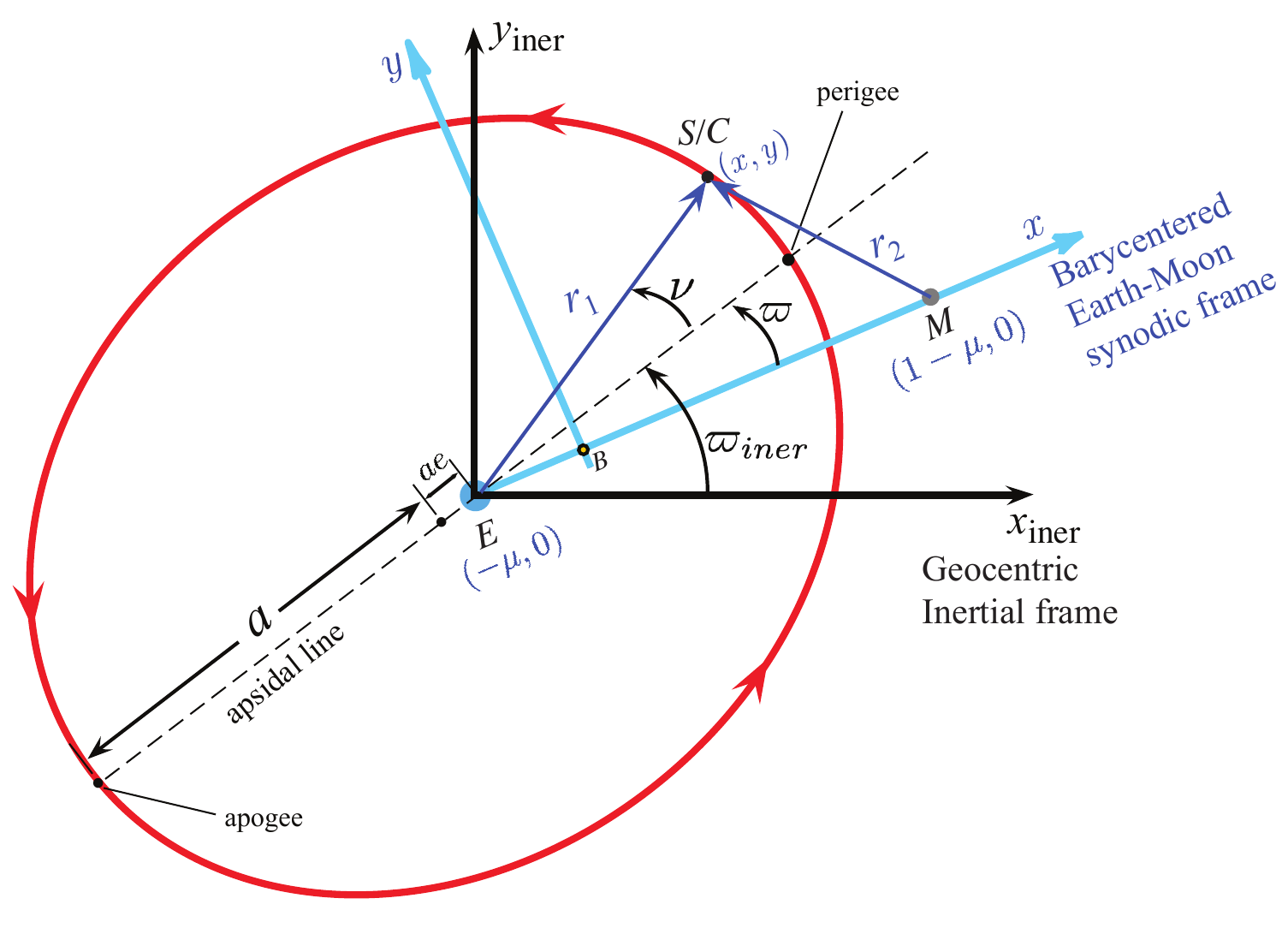}
    \caption{
        Coordinate systems used in the Earth–Moon PCR3BP:
        (Blue) Non-dimensional barycentric (B) co-rotating $(x,y)$ frame, with the Earth and Moon fixed at $(-\mu,0)$ and $(1-\mu,0)$, respectively.
        (Black) Geocentric inertial frame illustrating the osculating orbital elements with respect to the spacecraft's instantaneous synodic position $(x,y)$: inertial longitude of perigee, $\varpi_{\mathrm{iner}}$; synodic longitude of perigee, $\varpi$; true anomaly, $\nu$; semi-major axis, $a$; and eccentricity, $e$.
    }
    \label{fig:frame}
\end{figure}

In the barycentric co-rotating frame shown in Fig.~\ref{fig:frame}, the Earth and Moon are fixed on the $x$-axis at $(-\mu,0)$ and $(1-\mu,0)$, respectively. The equations of motion are
\begin{equation}
    \label{eq:PCR3BP}
    \begin{split}
        \ddot{x} - 2\dot{y}
            &=
            x
            - (1-\mu)\frac{x+\mu}{r_1^3}
            - \mu\frac{x-1+\mu}{r_2^3},
            \\
        \ddot{y} + 2\dot{x}
            &=
            y
            - (1-\mu)\frac{y}{r_1^3}
            - \mu\frac{y}{r_2^3},
    \end{split}
\end{equation}
where
\begin{equation}
    r_1
        =
        \sqrt{(x+\mu)^2+y^2},
    \qquad
    r_2
        =
        \sqrt{(x-1+\mu)^2+y^2}
\end{equation}
are the instantaneous distances from the particle to the Earth and Moon, respectively.

A state $X$ on the four-dimensional phase-space manifold $\mathcal{M}$ may be expressed in rotating Cartesian coordinates as
\begin{equation}
    X = (x,y,\dot{x},\dot{y}),
\end{equation}
or, within the geocentric portion of phase space, in terms of osculating orbital elements as
\begin{equation}
    X = (a,e,\ell,\varpi),
\end{equation}
where $a$ is the semi-major axis, $e$ the eccentricity, $\ell$ the mean anomaly, and $\varpi$ the synodic longitude of perigee measured from the positive Earth--Moon direction (the rotating-frame $+x$ axis). These elements provide coordinates only on their regular domain; we restrict attention to prograde elliptic osculating orbits ($0<e<1$), for which $\ell$ and $\varpi$ are well defined. As discussed in Section~\ref{subsec:poincare}, apogee crossings are identified by $\ell=\pi$, equivalently when the true anomaly $\nu=\pi$. The corresponding inertial and rotating-frame geometries are illustrated in Fig.~\ref{fig:frame}.

The PCR3BP admits the Jacobi integral
\begin{equation}
    \label{eq:jacobi}
    \mathcal{C}(x,y,\dot{x},\dot{y})
        =
        x^2+y^2
        +2\left(
            \frac{1-\mu}{r_1}
            +\frac{\mu}{r_2}
        \right)
        -\left(
            \dot{x}^2+\dot{y}^2
        \right),
\end{equation}
whose level set
\begin{equation}
    \mathcal{M}_C
        =
        \left\{
            X\in\mathcal{M}
            \,\middle|\,
            \mathcal{C}(X)=C
        \right\}
\end{equation}
defines a three-dimensional invariant manifold within the four-dimensional phase space. To leading order in the Earth--Moon mass ratio, the Jacobi constant may also be related to the geocentric osculating elements through the Tisserand approximation,
\begin{equation}
    \label{eq:tisserand}
    \mathcal{C}(a,e,i)
        =
        \frac{1}{a}
        +2\sqrt{a(1-e^2)}\cos i
        +\mathcal{O}(\mu).
\end{equation}
Here $i$ is the inclination relative to the lunar orbital plane; $i=0$ for the planar problem considered in the present analysis. Neglecting terms of order $\mu$, curves of constant $C$ may therefore be projected into the $(a,e)$ plane; these \emph{Tisserand curves} provide approximate dynamical bounds on the osculating element combinations accessible at a given Jacobi constant. This approximation is not uniform near the Moon or at large geocentric distances, where the neglected $\mathcal{O}(\mu)$ terms are no longer small. In the present work, Tisserand curves therefore serve only as reference contours of energy in the $(a,e)$ plane; the extents of the resonance zones in that plane are obtained directly by converting the Cartesian states at osculating apogee into geocentric osculating elements. The differences between the Tisserand approximation and the topology of the PCR3BP energy surface are examined in Appendix~\ref{subsec:ext_curvature}.

The topology of the corresponding Hill regions changes as $C$ passes through the critical values associated with the collinear equilibrium points. For
\begin{equation}
    \label{eq:L1L2_open}
    C_{L_2} > C > C_{L_3},
\end{equation}
the necks at both $L_1$ and $L_2$ are open, allowing trajectories to pass between the cislunar, co-orbital, and translunar realms. Transport through these gateways is organized by the invariant-manifold tubes associated with the $L_1$ and $L_2$ Lyapunov orbits, a geometry that underlies the cislunar--translunar heteroclinic connections developed in Section~\ref{sec:transfers}. Beyond the lunar gateway, the translunar realm contains an extended sequence of geocentric mean-motion resonances and reaches outward to the approximate limit of Earth-bound motion at Earth's Hill radius,
\begin{equation}
    R_H \approx 3.90~\mathrm{NDU},
\end{equation}
where NDU denotes the normalized distance unit, equal to the Earth--Moon separation.

\subsection{Apogee Poincar\'e Section and Resonance Zones}
\label{subsec:poincare}

\begin{figure}
    \centering
    \includegraphics[
        width=0.6\linewidth
    ]{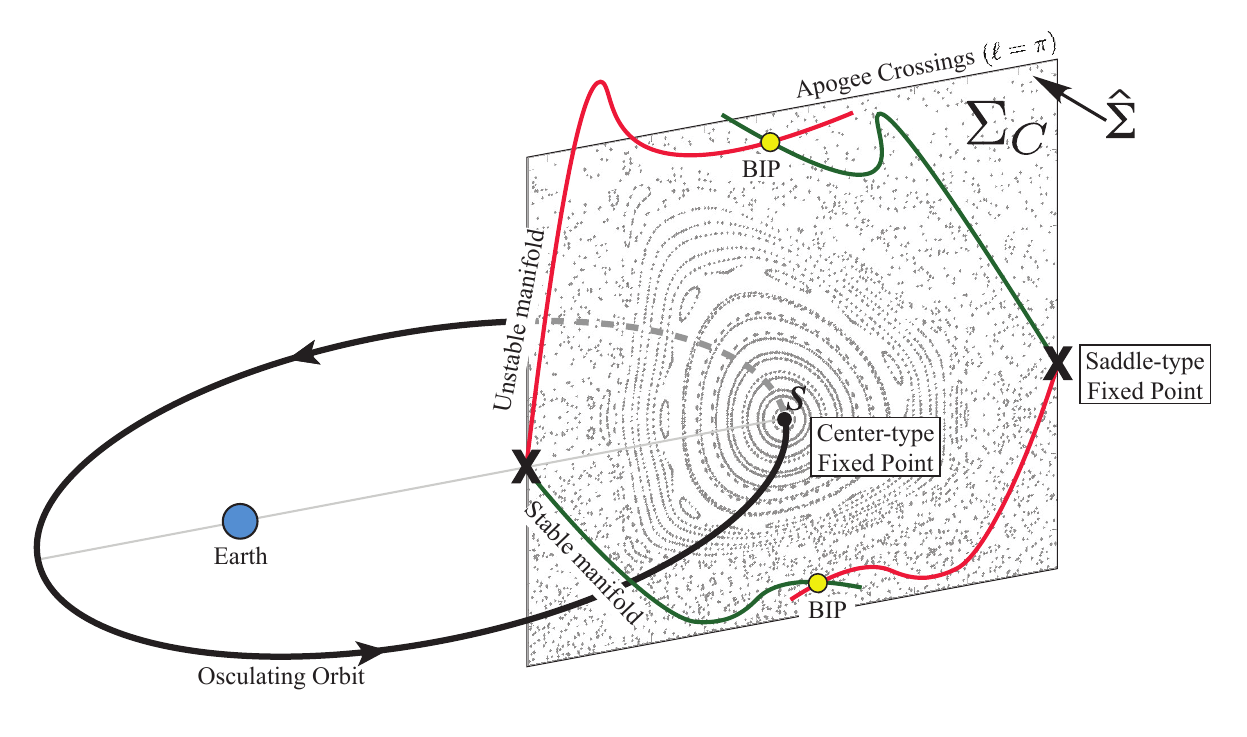}
    \caption{
        Schematic of the apogee Poincaré section $\Sigma_C$, showing center-type (stable) and saddle-type (unstable) fixed points of the map. The stable and unstable manifold branches emanating from the saddle-type fixed point intersect at primary intersection points (PIPs), selected here as boundary intersection points (BIPs) to delimit the separatrix defining the upper and lower boundaries of the enclosed \emph{resonance zone}. The arrow labeled $\hat{\Sigma}$ indicates the sense in which trajectories cross $\Sigma_C$, with only crossings satisfying $\dot{\ell}>0$ retained (Eq.~\ref{eq:poincare_section}).
    }
    \label{fig:PM_schematic}
\end{figure}

To study the exterior MMRs, we employ a Poincar\'e surface of section at osculating apogee, $\ell=\pi$, as illustrated in Fig.~\ref{fig:PM_schematic}. For a fixed Jacobi constant $C$, the section is defined as
\begin{equation}
    \Sigma_C
        =
        \left\{
            X\in\mathcal{M}_C
            \,\middle|\,
            \ell=\pi,\ \dot{\ell}>0
        \right\}.
    \label{eq:poincare_section}
\end{equation}
Fixing the Jacobi constant first restricts the four-dimensional phase space to the three-dimensional invariant manifold $\mathcal{M}_C$; imposing the apogee constraint then yields the two-dimensional surface $\Sigma_C$. Apogee crossings are identified using a continuous event function, with the crossing corresponding to $\ell=\pi$ selected during numerical integration.\footnote{
    The event function used for apogee detection is
    $h(\ell)=-\cos\ell-\tfrac{1}{4}\sin\ell-1$;
    the root corresponding to $\ell=\pi$ with $\dot\ell>0$ is selected.
    Because $\dot\ell$ can change sign near lunar encounters, the anomaly is verified after each event: $\ell$ is recomputed from the geocentric state at the crossing, and the event is retained only if $|\cos\ell+1|<0.01$, i.e., $\ell$ lies within about $8^\circ$ of $\pi$. This rejects the second root of $h$, at $\ell\simeq3.63$~rad ($208^\circ$). Repeated detections of the same crossing, separated by less than $10^{-5}$~TU, are counted once.
}
An apogee section is particularly well suited to exterior lunar resonances because the resulting Poincar\'e maps provide a clearer representation of their resonant structure than the corresponding perigee sections which give better results in the cislunar realm~\citep{kumar2024survey}.

The section $\Sigma_C$ is transverse to the flow on $\mathcal{M}_C$ and has cylindrical topology,
\begin{equation}
    (\varpi,a)\in\mathbb{S}^{1}\times I,
\end{equation}
where $\varpi$ is the synodic longitude of perigee and $I$ denotes the accessible interval in semi-major axis. The associated Poincar\'e map
\begin{equation}
    P:\Sigma_C\rightarrow\Sigma_C
\end{equation}
is area preserving. For a $k{:}k_m$ lunar mean-motion resonance, the spacecraft completes $k$ geocentric revolutions while the Moon completes $k_m$ revolutions over one resonant period. Because the spacecraft crosses the apogee section once per geocentric revolution, a resonant periodic orbit appears as a period-$k$ point of $P$. Consequently, the exterior $1{:}n$ resonances considered here appear as period-1 fixed points of the apogee map.

The stability character of the fixed points determines the local phase-space structure of the Poincar\'e map (Fig.~\ref{fig:PM_schematic}). As described in detail by~\citet{rawat2026cislunar}, center-type (stable) fixed points are surrounded by nested quasi-periodic invariant curves. The semi-major-axis span of the outermost invariant curve defines the \emph{stable resonance width}, which characterizes the extent of the libration region associated with the stable resonant orbit. Saddle-type (unstable) fixed points, by contrast, possess one-dimensional stable and unstable manifolds on $\Sigma_C$. Intersections of these manifold branches form primary intersection points (PIPs): an intersection qualifies as a PIP if the stable and unstable segments from the saddle-type fixed point up to that intersection intersect nowhere else~\citep{romkedar1990transport, wiggins1990geometry, rawat2026cislunar}. Any PIP can be selected as a boundary intersection point (BIP) to define a boundary, or separatrix, made up of the stable and unstable manifold segments that connect the fixed point to the BIP~\citep{wiggins1990geometry}. These segments delimit a bounded region of phase space that we term the \emph{resonance zone}, representing the dynamical region of influence of the unstable resonant periodic orbit.

Because the choice of BIP is not unique, a selection rule must be specified. In this study, we select the PIP that minimizes the longer of its two manifold segments, $\max(\ell_u,\ell_s)$, where $\ell_u$ and $\ell_s$ are the arc lengths along the unstable and stable manifolds from the fixed point to the PIP, measured in the $(\varpi,a)$ plane with $\varpi$ in radians and $a$ in NDU. The selection is made at a reference Jacobi constant $C_0$, with $C_0=3.20$ for the $1{:}3$ and $1{:}4$ resonances and $C_0=3.10$ for the $1{:}2$ resonance. For the global analysis, the same intersection point is then followed as $C$ varies and is retained as the BIP for as long as it remains a valid PIP; otherwise, the selection is repeated.

The extent of a resonance zone is quantified here by the minimum and maximum semi-major axes attained along its bounding separatrix. This generalizes the resonance-width construction used by~\citet{rawat2026cislunar} by accounting explicitly for deformation of the separatrix, rather than characterizing the structure by a single nominal width. Transport across these boundaries is governed by the associated homoclinic and heteroclinic lobe dynamics~\citep{koon2022dynamical, romkedar1990transport, koon2004geometric, dellnitz2005transport, ross2012detecting, naik2017computational, hiraiwa2026design}, although a full lobe-dynamics analysis is beyond the scope of the present work.

Intersections between the stable and unstable manifolds of the \emph{same} hyperbolic periodic orbit are homoclinic points and generate recurrent transport within and around a single resonance zone. Intersections between manifolds associated with \emph{different} hyperbolic periodic orbits are heteroclinic points, establishing dynamical connections between distinct resonance zones and thereby enabling inter-resonance transport---provided that no rotational invariant curves (RICs) intervene as phase-space barriers~\citep{Meiss1992,RoSc2007,werner2022multiple}. These homoclinic and heteroclinic structures, together with the invariant-manifold tubes associated with the $L_1$ and $L_2$ Lyapunov orbits that mediate passage among the cislunar, co-orbital, and translunar realms, form the dynamical backbone of the transport mechanisms examined in Section~\ref{sec:transfers}.

\subsection{Computation of Periodic Orbits and Manifolds}
\label{subsec:manifold_computation}

Families of $k{:}k_m$ resonant periodic orbits are computed by continuation from the rotating Kepler problem, corresponding to the limit $\mu=0$. The initial condition is a Keplerian orbit whose semi-major axis satisfies
\begin{equation}
    \left(
        \frac{a}{a_m}
    \right)^{3/2}
        =
        \frac{k_m}{k},
    \label{eq:keplerian_commensurability}
\end{equation}
where $a_m$ denotes the lunar semi-major axis. The synodic longitude of perigee and true anomaly are initialized at perigee as
\begin{equation}
    (\varpi,\nu)
        =
        \begin{cases}
            (0,0),   & \text{strong unstable family}, \\
            (\pi,0), & \text{weak unstable family},
        \end{cases}
    \label{eq:perigee_init}
\end{equation}
with the dynamical distinction between the strong and weak unstable families discussed in Section~\ref{sec:MMR}. These angles refer to the perigee initialization, not to the longitude displayed on the apogee section.

Using the method of perpendicular $x$-axis crossings, the periodic orbits are first continued in $\mu$ from the rotating Kepler limit to the physical Earth--Moon mass ratio, and subsequently continued along each resonant family using the $x$-coordinate of the perpendicular axis crossing as the continuation parameter~\citep{parker2014low}. The stable and unstable invariant manifolds associated with the resulting hyperbolic periodic orbits, together with their intersections with the apogee section $\Sigma_C$, are computed using the parameterization method for invariant manifolds implemented by~\citet{kumar2026multi}.

\section{Phase-Space Structure of Exterior Lunar MMRs}
\label{sec:MMR}

An exterior lunar mean-motion resonance (MMR) is denoted by the ratio $k{:}k_m$, where $k<k_m$ are coprime positive integers representing the number of geocentric revolutions completed by the spacecraft and Moon, respectively, over a common resonant interval in an Earth-centered inertial frame. Their orbital periods therefore satisfy approximately
\begin{equation}
    \frac{T}{T_m}
        \approx
        \frac{k_m}{k},
\end{equation}
where $T$ is the spacecraft period and $T_m$ is the lunar sidereal period. The discussion below focuses on the embedded phase-space structure of the exterior $1{:}n$ resonances, which appear as period-1 fixed points of the apogee Poincar\'e map. Expressing the map in $(\varpi,a)$ coordinates facilitates direct resonance identification: the semi-major-axis location of a fixed point can be compared with the nominal Keplerian commensurability given by Eq.~\eqref{eq:keplerian_commensurability} and with the broader lunar and solar resonance inventory of the translunar realm compiled by~\citet{rosengren2026primer}. This permits individual structures on the Poincar\'e map to be associated with specific resonance families and later compared with the reconstructed trajectories of circumterrestrial interlopers in Section~\ref{sec:ephem}.

\subsection{Symmetric and Asymmetric Resonant Families}
\label{subsec:strong-and-weak}

Exterior $1{:}n$ resonances possess two distinct classes of symmetric unstable periodic orbits. The strongly unstable resonant family corresponds to configurations with perigee directed toward the Moon, whereas the weakly unstable family is associated with perigee directed away from the Moon. The latter originates from a symmetric resonant family within the stable apocentric libration zone~\citep{malhotra2023non}. As eccentricity increases, this stable symmetric family undergoes a symmetry-breaking pitchfork bifurcation, becoming weakly unstable while giving rise to a pair of asymmetric stable resonant families~\citep{rimmer1978symmetry}.

\begin{figure}
    \centering
    \includegraphics[
        width=0.60\linewidth
    ]{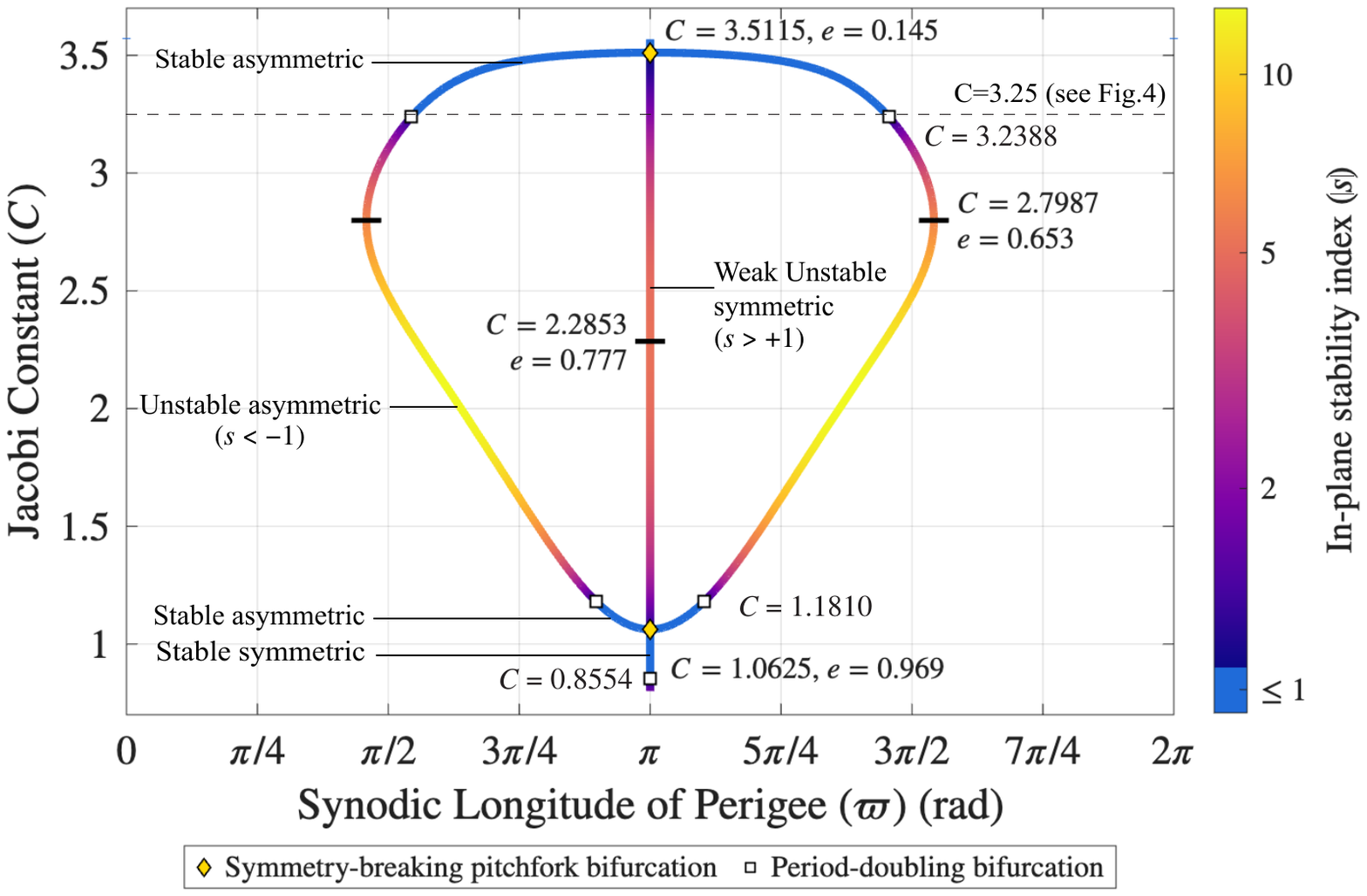}

    \caption{
        Symmetry-breaking pitchfork bifurcation diagram for $1{:}4$ weak unstable and asymmetric orbits. This behavior is shown by $1{:}2$ and $1{:}3$ orbits as well. Color gives the magnitude of the stability index $s$ (Eq.~\ref{eq:stability_index}); between the two pitchforks the symmetric orbits have $s>1$, whereas the unstable asymmetric orbits have $s<-1$. Squares mark period-doubling bifurcations ($s=-1$), labeled by their Jacobi constant.
    }
    \label{fig:bifurcation}
\end{figure}

We assess the linear stability of each periodic orbit from its in-plane monodromy eigenvalues. Besides the trivial pair at unity, a planar periodic orbit has a single reciprocal pair of eigenvalues, $\lambda$ and $1/\lambda$, which we combine into the stability index
\begin{equation}
    s = \frac{1}{2}\left(\lambda + \frac{1}{\lambda}\right).
    \label{eq:stability_index}
\end{equation}
When $|s| < 1$, the eigenvalues form a complex-conjugate pair on the unit circle and the orbit is linearly stable. When $|s| > 1$, the eigenvalues are real; taking $|\lambda|>1$, $\lambda$ and $1/\lambda$ then correspond to the unstable and stable directions, respectively, and the orbit is unstable. Changes in stability occur at $|s| = 1$: $s = +1$ (all four multipliers at unity) marks a pitchfork or fold bifurcation, and $s = -1$ ($\lambda = -1$) marks a period-doubling bifurcation.

Figure~\ref{fig:bifurcation} traces the pitchfork bifurcation sequence and stability transitions for the $1{:}4$ resonance in the $(\varpi, C)$ plane. At low eccentricity the symmetric branch is stable until it undergoes a symmetry-breaking pitchfork bifurcation at $C=3.5115$ and $e=0.145$, giving rise to two stable asymmetric branches and itself becoming weakly unstable.  As eccentricity increases, a monodromy eigenvalue of the asymmetric orbits reaches $\lambda = -1$ at $C = 3.2388$, marking a period-doubling bifurcation. Beyond this point the asymmetric period-1 orbits are unstable, and a new family of period-2 orbits branches from them. Here we only note the occurrence of these period-doubling bifurcations; the bifurcating period-2 families are not followed in this study. The dashed line in Fig.~\ref{fig:bifurcation} marks $C=3.25$, the Jacobi constant of the Poincar\'e map in Fig.~\ref{fig:ext_resonance}. At this energy the asymmetric $1{:}4$ orbits lie just above the period-doubling bifurcation, which is why their stable islands are so small in Fig.~\ref{fig:ext_resonance}; as $C$ decreases further, these orbits become unstable. At very high eccentricity the eigenvalue returns through $\lambda = -1$ ($C = 1.1810$) in a reverse period-doubling bifurcation, and the asymmetric orbits again become stable. The asymmetric branch then rejoins the symmetric family at a second pitchfork, at $C = 1.0625$ and $e = 0.969$. This second bifurcation reverses the first: the asymmetric pair merges back into the symmetric family, which becomes stable again. The $1{:}3$ and $1{:}2$ resonances show the same pair of symmetry-breaking pitchforks, at $C = 3.3492$ and $1.1625$ ($1{:}3$) and at $C = 3.1644$ and $1.3414$ ($1{:}2$). In each case the connecting asymmetric family loses and regains stability through period-doubling bifurcations, at $C = 3.1290$ and $1.3500$ ($1{:}3$) and at $C = 2.9854$ and $1.6925$ ($1{:}2$), and is unstable over the intermediate range of eccentricity.

The symmetric configurations are centered at $\varpi=0$ or $\pi$, whereas the resulting asymmetric stable islands are displaced to intermediate values of $\varpi$, as illustrated in Figs.~\ref{fig:bifurcation} and~\ref{fig:ext_resonance}. To illustrate this bifurcation, the asymmetric resonant periodic orbits are computed and continued using methods that do not rely on the symmetry-based differential correction applicable to symmetric orbits~\citep{kumar2025networks,parker2014low}. Unlike symmetric orbits, which cross the $x$-axis perpendicularly ($\dot x=0$), asymmetric orbits cross obliquely. Initial conditions are identified from the Poincaré map and corrected by targeting a fixed point of the full-period return map, with $x$ and $\dot x$ free at fixed Jacobi constant. The family is then traced to its pitchfork bifurcations using multiple shooting and pseudo-arclength continuation~\citep{boudad2022trajectory}. The resonance-zone analysis in the remainder of this paper, however, considers only the symmetric strongly and weakly unstable periodic orbits.

\subsection{The embedded separatrix structure}

\begin{figure}
    \centering
    \includegraphics[
        width=0.80\linewidth
    ]{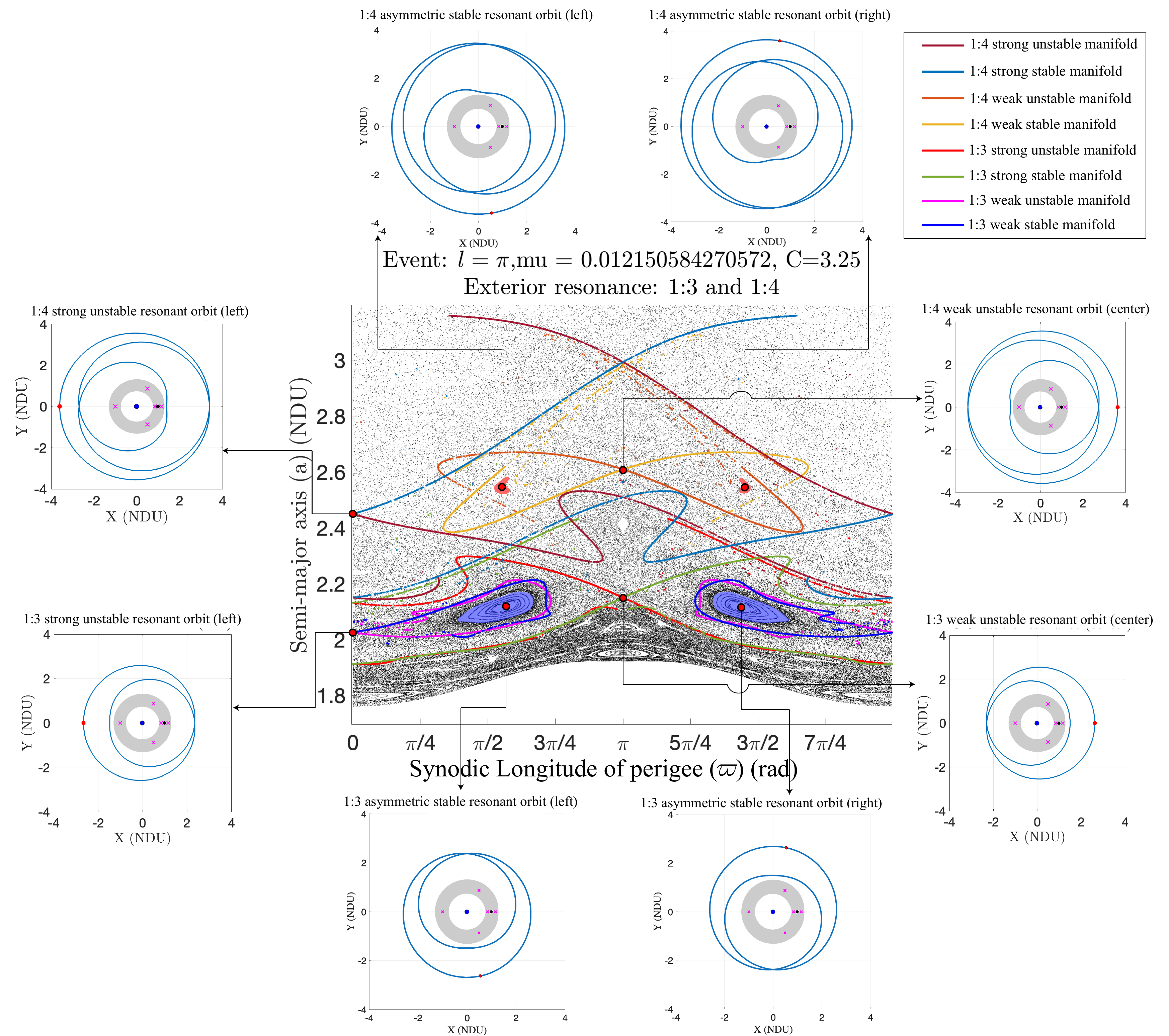}

    \caption{
        Apogee Poincar\'e map at $C=3.25$ showing the exterior $1{:}3$
        and $1{:}4$ lunar MMRs. Stable and unstable invariant manifolds
        associated with the symmetric strong and weak unstable resonant
        periodic orbits surround pairs of asymmetric stable resonant islands,
        revealing the embedded phase-space structure characteristic of the
        exterior $1{:}n$ resonances.
    }
    \label{fig:ext_resonance}
\end{figure}

To illustrate the phase-space structure of the exterior $1{:}n$ resonances, an apogee Poincar\'e map is constructed at $C=3.25$, with the invariant manifolds associated with the $1{:}3$ and $1{:}4$ resonant fixed points overlaid in Fig.~\ref{fig:ext_resonance}. The map reveals multiple stable libration islands embedded within an extensive chaotic sea, including a pair of asymmetric $1{:}3$ islands and a smaller pair associated with the $1{:}4$ resonance. The surrounding separatrix geometry is considerably more intricate than that encountered for the corresponding interior lunar resonances.

The resonance is organized by two disconnected asymmetric stable islands enclosed by the separatrices of a symmetric weakly unstable periodic orbit and embedded within the larger separatrix structure associated with a symmetric strongly unstable periodic orbit. The weakly unstable orbit therefore organizes the local libration region surrounding the stable islands, whereas the strongly unstable orbit governs the broader resonance zone, hence, the principal region of influence of the unstable resonance. The Poincar\'e map also exhibits a lower boundary in semi-major axis below which no section crossings are accessible at this Jacobi constant, reflecting the geometric constraint imposed by the constant-$C$ energy surface.

The Poincar\'e maps reveal small pockets of stable motion at specific perigee longitudes throughout the translunar region. The size of these islands varies with the Jacobi constant, and they may become too small to resolve at the adopted map resolution. At $C=3.25$, for example, the $1{:}3$ stable islands are clearly visible in Fig.~\ref{fig:ext_resonance}, whereas the $1{:}4$ islands are much smaller. This is consistent with $C=3.25$ lying just above the period-doubling bifurcation of the asymmetric $1{:}4$ orbit at $C=3.2388$ (Section~\ref{subsec:strong-and-weak}), below which these islands lose their stable center and become unstable. These islands would reappear at higher eccentricities or much lower values of the Jacobi constant.

\section{Delineation of Resonance Zones}
\label{sec:zones_local}

Two complementary measures of resonant structure were introduced in Section~\ref{subsec:poincare}: the \emph{stable resonance width}, defined by the outermost quasi-periodic invariant curve enclosing a stable libration island in the $(\varpi,a)$ plane, and the \emph{resonance zone}, delimited by the separatrix structure associated with an unstable resonant periodic orbit and representing its broader region of dynamical influence. Here, we quantify the semi-major axis extent of the resonance zones associated with the exterior $1{:}2$, $1{:}3$, and $1{:}4$ lunar MMRs.

Exterior resonances exhibit a particularly rich nested manifold structure. At energies for which the topology remains well ordered, the separatrices associated with the weakly unstable periodic orbit lie within the larger separatrix structure of the strongly unstable family. As the energy level varies, however, these structures deform substantially: the inner separatrices intersect the outer separatrices, producing increasingly intricate homoclinic and heteroclinic tangles and eventually losing the simple nested geometry apparent at other Jacobi constants. The resonance-zone construction developed below is therefore based on the actual manifold geometry of weak and strong unstable orbits at each energy level. At each Jacobi constant, the extent of the resonance zone is defined as the range in semi-major axis spanned by the separatrix bounding the resonance zone.

The two families bound their resonance zones differently. For the strongly unstable orbit, the upper manifold branches from the two sides of the saddle-type fixed point intersect each other, as do the lower branches, so that the zone has one upper and one lower BIP. For the weakly unstable orbit, the separatrices bound two asymmetric resonance regions, one on either side of the saddle-type fixed point. The BIP of each region is formed by the intersection of the upper and lower branches on the same side of the saddle, one of which is stable and the other unstable. The two regions are mirror images of each other and therefore have the same semi-major-axis extent.

Delineating these resonance zones provides a quantitative description of the phase-space domains influenced by the principal exterior lunar MMRs considered here. Their boundaries identify where individual resonances dominate, reveal regions of mutual overlap in which inter-resonance transport may occur, and furnish a dynamical framework for both trajectory design and the interpretation of observed motion across the cislunar--translunar environment.

\subsection{The $1{:}4$ Resonance}
\label{subsec:14_zones_local}

\begin{figure}
    \centering

    \subfigure[]{%
        \label{fig:14zones}%
        \includegraphics[
            width=0.32\linewidth
        ]{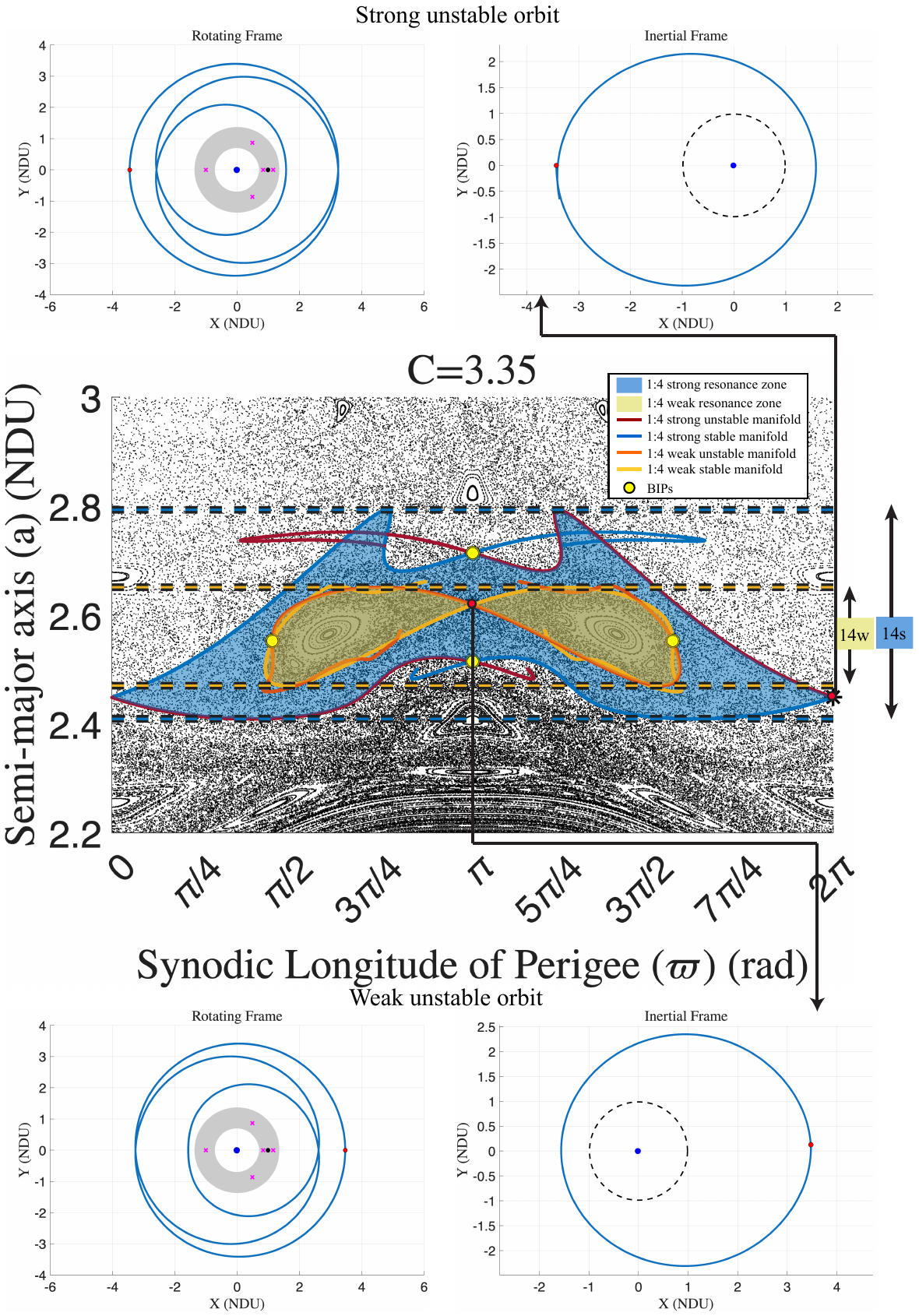}%
    }%
    \hfill
    \subfigure[]{%
        \label{fig:13zones}%
        \includegraphics[
            width=0.32\linewidth
        ]{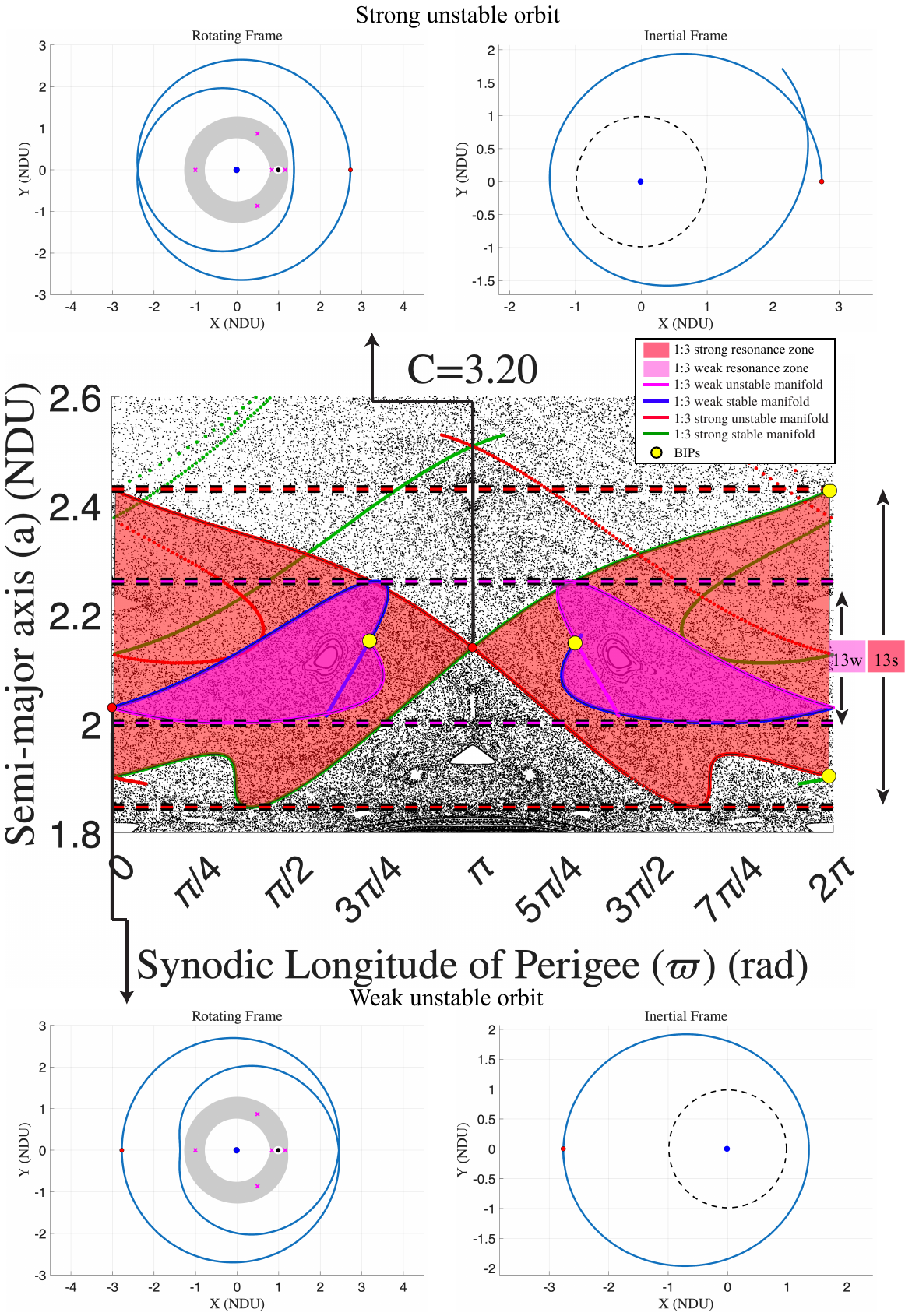}%
    }%
    \hfill
    \subfigure[]{%
        \label{fig:12zones}%
        \includegraphics[
            width=0.32\linewidth
        ]{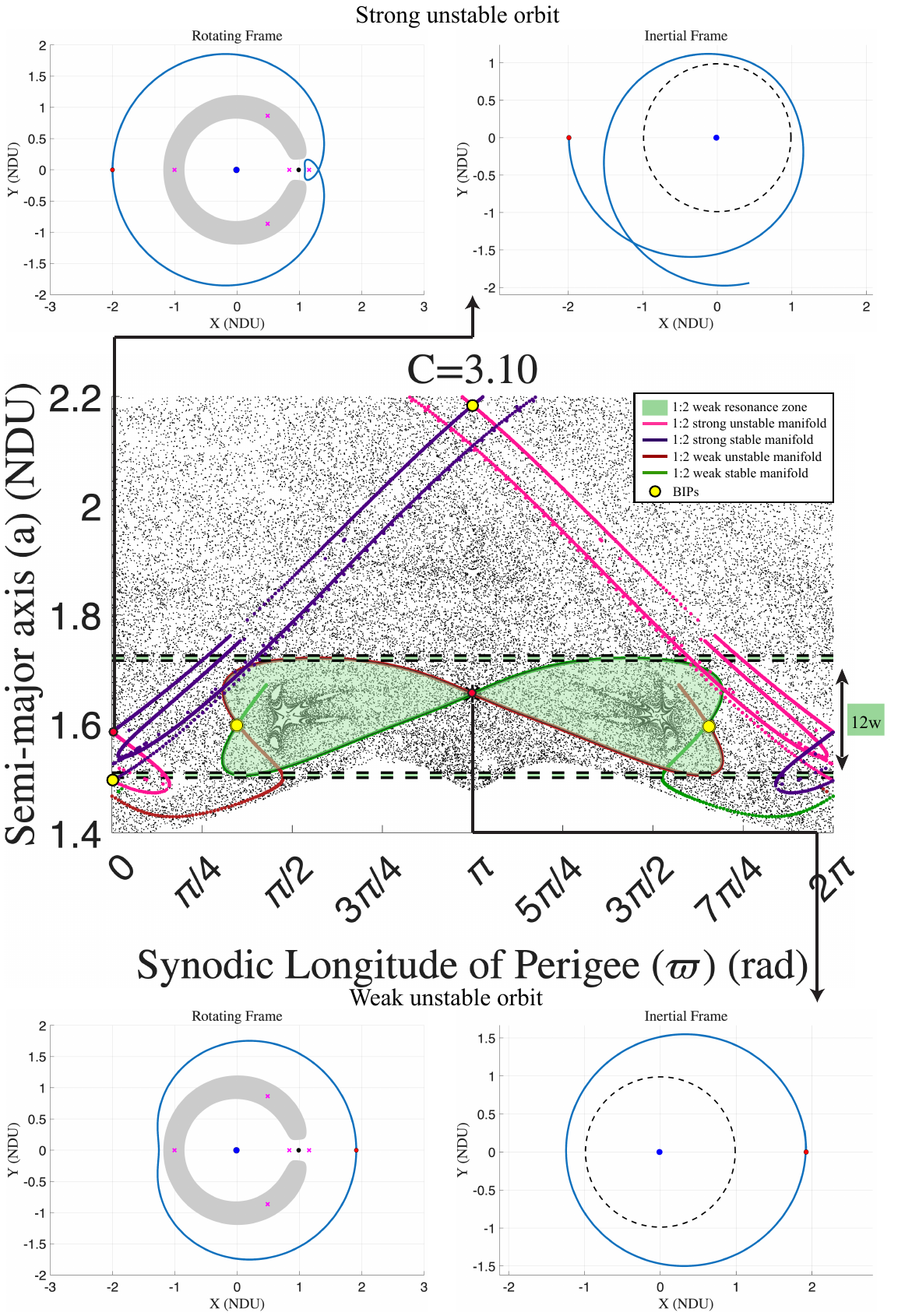}%
    }%

    \caption{
        Resonance-zone structure associated with the exterior
        (a) $1{:}4$ ($C=3.35)$, (b) $1{:}3$ ($C=3.20$), and (c) $1{:}2$ ($C=3.10$) lunar MMRs, showing the
        strongly and weakly unstable periodic orbits and their bounding
        invariant manifolds. Labels such as ``14w'' and ``14s'' mark the
        semi-major-axis extents of the weak- and strong-family resonance
        zones, respectively.
    }
    \label{fig:zones}
\end{figure}

The $1{:}4$ MMR is the outermost of the three exterior resonances considered here. Its resonant fixed points are located near $a=2.45$ NDU on the apogee Poincar\'e map, and the corresponding periodic orbits have periods of approximately $4(2\pi)$ TU, or 109 days. These computed locations need not coincide with the nominal Keplerian commensurabilities of Eq.~\eqref{eq:keplerian_commensurability}: accounting for the Earth's gravitational parameter, $a=(1-\mu)^{1/3}n^{2/3}$ gives $1.581$, $2.072$ and $2.510$~NDU for the $1{:}2$, $1{:}3$ and $1{:}4$ resonances, whereas the osculating semi-major axes of the CR3BP fixed points on the apogee section lie near $1.6$, $2.1$ and $2.45$~NDU, respectively. Fig.~\ref{fig:14zones} shows the nested manifold structure at $C = 3.35$, in which the boundary intersection points (BIPs) are identified and each resonance zone is bounded by the separatrix segments joining them. At this Jacobi constant, the zone associated with the weakly unstable periodic orbit is entirely contained within the larger zone of the strongly unstable orbit. The semi-major-axis extents of the two zones are marked in the figure as ``14w'' (weakly unstable zone) and ``14s'' (strongly unstable zone).

The weakly unstable $1{:}4$ periodic orbits are centered at $\varpi=\pi$ and belong to a single continuous family extending from $C=0.80$ to $C=3.57$. The lower bound is a cutoff at which the perigee of the orbit reaches 1000~km altitude above the Earth's surface. As described in Section~\ref{subsec:strong-and-weak}, the family is weakly unstable for $1.06 < C < 3.51$, between the two symmetry-breaking pitchforks, and linearly stable beyond them, for $0.86<C<1.06$ and $3.51<C\leq3.57$. Below $C\approx0.86$ the family undergoes a period-doubling bifurcation and becomes unstable again. 

The strongly unstable periodic orbits, centered at $\varpi=0$, occur on three distinct branches characterized by low, intermediate, and high eccentricity. Figure~\ref{fig:14zones} shows a representative orbit from the low-eccentricity branch. The low-eccentricity branch is computed over $3.13\leq C\leq3.57$ and remains entirely within the translunar realm: its geocentric distance ranges from $1.21$ to $3.73$~NDU, always beyond $L_2$, which lies $1.17$~NDU from the Earth. The high-eccentricity branch, by contrast, extends across the lunar orbital distance and through the Earthward lunar gateway into cislunar space, occupying the lower-Jacobi-constant range $0.79\leq C\leq2.81$. Its minimum geocentric distance decreases from $0.98$~NDU at $C=2.81$ to $0.02$~NDU at $C=0.79$, falling below the $L_1$ distance of $0.85$~NDU for $C\lesssim2.69$, while its maximum distance increases from $4.10$ to $5.01$~NDU. Between these lies the intermediate-eccentricity branch, $2.82\leq C\leq3.13$, whose trajectories penetrate the lunar gateway and co-orbital region surrounding the Moon's orbit but do not pass through the Earthward $L_1$ gateway into cislunar space: along this branch the minimum geocentric distance lies between $0.93$ and $1.12$~NDU and the maximum between $3.86$ and $4.19$~NDU. Thus, as the Jacobi constant decreases and the accessible region of phase space expands, the geometry of the strongly unstable $1{:}4$ family evolves from purely translunar motion, through trajectories sampling the lunar gateway and co-orbital region, to trajectories that penetrate into the cislunar realm. The intermediate-eccentricity branch is the most strongly unstable of the
three, with $|s|$ (Eq.~\ref{eq:stability_index}) exceeding $10^{3}$. Along both the low- and high-eccentricity branches, the instability increases as the corresponding Jacobi constants approach the range occupied by the intermediate-eccentricity branch. The apogees of the intermediate- and high-eccentricity branches approach or exceed Earth's Hill radius, where solar perturbations neglected here become important.

\subsection{The $1{:}3$ Resonance}
\label{subsec:13_zone_local}

The $1{:}3$ MMR lies between the $1{:}4$ and $1{:}2$ resonances considered here, with its resonant fixed points located near $a=2.1$ NDU and corresponding periodic-orbit periods of approximately $3(2\pi)$ TU, or 82 days. Several additional exterior lunar resonances, including the $2{:}5$, $3{:}8$, and $2{:}7$ MMRs, occupy the intervening semi-major-axis range but are not considered in this analysis. Figure~\ref{fig:13zones} shows the strong and weak resonance zones at $C=3.20$. At this Jacobi constant, the separatrix structures associated with the weakly and strongly unstable periodic orbits intersect, producing heteroclinic connections between distinct periodic-orbit families of the same $1{:}3$ resonance.

The symmetric weakly unstable periodic orbits are centered at $\varpi=0$, whereas the symmetric strongly unstable periodic orbits are centered at $\varpi=\pi$, opposite to the arrangement observed for the unstable $1{:}4$ and $1{:}2$ resonant orbits. This reversal is kinematic. Between successive perigee and apogee passages of a nominal $1{:}n$ resonant orbit, half an orbital period, or $n\pi$ in normalized time, elapses; the rotating frame therefore turns through $n\pi$ while the apsidal line remains nearly fixed in inertial space, so that the synodic longitude of perigee at apogee is $\varpi_a=\varpi_p-n\pi$ (mod $2\pi$). For even $n$ the apsidal orientations $\varpi=0$ and $\pi$ are unchanged between perigee and apogee, whereas for odd $n$ they are interchanged. Since the families are initialized at perigee (Eq.~\ref{eq:perigee_init}), the weak $1{:}2$ and $1{:}4$ orbits appear at $\varpi=\pi$ on the apogee section, whereas the weak $1{:}3$ orbits appear at $\varpi=0$, and conversely for the strong families. The same relation holds for the continued periodic orbits at the physical mass ratio: along the weak families the perigee passages occur at $\varpi=\pi$, and the apogee passages at $\varpi=\pi$ for $1{:}2$ and $1{:}4$ but at $\varpi=0$ for $1{:}3$. Correspondingly, all three strong families have their perigee passages at $\varpi=0$, with apogee passages at $\varpi=0$ for $1{:}2$ and $1{:}4$ but at $\varpi=\pi$ for $1{:}3$. The weak family is a single continuous family extending from $C=0.88$ to $C=3.37$, with the lower bound set by the same 1000~km perigee-altitude cutoff. This family is weakly unstable for $1.16 < C < 3.35$, between the two symmetry-breaking pitchforks, and linearly stable beyond them at both ends, for $0.88\leq C<1.16$ and $3.35<C\leq3.37$. 

The strongly unstable $1{:}3$ periodic orbits occur on distinct low-, intermediate-, and high-eccentricity branches. The low-eccentricity branch is computed over $3.09\leq C\leq3.36$, the intermediate-eccentricity branch over $2.86\leq C\leq3.08$, and the high-eccentricity branch over $0.88\leq C\leq2.84$. Similar to other $1{:}n$ resonances, the intermediate-eccentricity branch is the most strongly unstable, with the stability index increasing as the neighboring low- and high-eccentricity branches approach its Jacobi-constant range.

\subsection{The $1{:}2$ Resonance}
\label{subsec:12_zone_local}

The $1{:}2$ MMR is the innermost of the three exterior resonances considered here and therefore lies closest to the lunar orbit. Its resonant fixed points are located near $a \approx 1.6$~NDU, and the associated periodic orbits have periods of approximately $2(2\pi)$~TU, or about 55~days. Fig.~\ref{fig:12zones} shows the phase-space structure and resonance zones of the $1{:}2$ resonance at $C = 3.10$, with the manifolds of both the weakly and strongly unstable orbits overlaid on the Poincar\'e map. Intersections between the unstable manifold of one orbit and the stable manifold of the other indicate heteroclinic connections between the two symmetric periodic-orbit families of the $1{:}2$ resonance. 

Owing to its proximity to the lunar orbit, the $1{:}2$ resonance experiences the strongest lunar perturbation and accordingly exhibits the most intricate phase-space structure of the three resonances. As seen in Fig.~\ref{fig:12zones}, at $C=3.10$ there exists a bounded weak resonance zone but no bounded strong resonance zone. For $C=3.10$, which lies between $C_{L_2}$ and $C_{L_3}$, the necks at both $L_1$ and $L_2$ are open and invariant-manifold tubes permit transport between the translunar region, the lunar gateway, and cislunar space. The manifolds associated with the strongly unstable $1{:}2$ orbit interact particularly strongly with the $L_2$ tube, substantially deforming the resonance topology, as discussed further in Section~\ref{subsec:L2tubes}. The upper separatrix retains a well-defined boundary with a BIP near $\varpi=\pi$, whereas the lower branches curl upward and intersect near $\varpi=0$, forming separatrices that no longer close with the upper branch to define a simple bounded resonance zone.

This behavior is found at all sampled energies in $3.06\leq C\leq3.10$. For $C\leq3.05$, the lower separatrix again develops a more conventional boundary structure but extends across the lunar orbital region, through the lunar gateway, and into cislunar space. For $C\leq2.89$, the lower stable and unstable arcs of the strong zone meet at the Moon on $\varpi=\pi$. No regular BIP exists there, so the lower boundary is taken as the two arcs followed up to this collision; the minimum semi-major axis is reached before it. The resulting topology illustrates how the $1{:}2$ resonance can provide a direct dynamical connection between the exterior translunar region and the interior Earth--Moon domain, as shown in Fig.~\ref{fig:all_zones}.

A further structural transition occurs within the stable $1{:}2$ resonance islands near $C=3.10$, where the island structure is consistent with a period-quadrupling bifurcation that reorganizes the local phase-space structure; see Fig.~\ref{fig:12zones}. The period-quadrupling bifurcation is confirmed at $C\approx3.10$, where the nontrivial eigenvalues of the stable asymmetric $1{:}2$ periodic orbit reach $\lambda=\pm i$, resulting in $s=0$ (Eq.~\ref{eq:stability_index}). The resulting deformation replaces the simpler island geometry with a more intricate separatrix-dominated structure and neighboring chaotic layers, qualitatively resembling the invariant-curve destruction scenario discussed by~\citet{greene1981universal}.

The symmetric weakly unstable periodic orbits are centered at $\varpi=\pi$, whereas the symmetric strongly unstable periodic orbits are centered at $\varpi=0$, the same arrangement as observed for the $1{:}4$ resonance. The symmetric weak-family periodic orbits form a single continuous family, computed over $1.03\leq C\leq3.16$. It is weakly unstable for $1.34 < C < 3.16$, between the two pitchfork bifurcations, and linearly stable for $1.03\leq C<1.34$, below the lower pitchfork. Beyond the upper pitchfork  $C > 3.16$, the family ceases to be a 1:2 resonant family and instead becomes a sequence of progressively larger, nearly circular prograde orbits around the Earth–Moon system. These orbits are almost entirely linearly stable up to C = 5.249, the largest Jacobi constant computed. The family is therefore not considered beyond $C = 3.16$.

The strongly unstable $1{:}2$ family is continued along an intermediate-eccentricity branch, computed over $2.82 \leq C \leq 3.11$, and a high-eccentricity branch, computed over $1.03 \leq C \leq 2.90$. A substantial portion of the high-eccentricity branch ($C \lesssim 2.10$) is linearly stable, which we attribute to its perigee remaining well separated from the lunar orbit, so that close lunar encounters are avoided.

In contrast to the $1{:}3$ and $1{:}4$ resonances, no low-eccentricity branch of the strongly unstable family was found for the $1{:}2$ resonance. To test for one, a densely sampled line of initial conditions at $\varpi=0$, covering $1.4<a<2$~NDU, was propagated for one return to the apogee map at Jacobi constants $3.12\leq C\leq3.15$. The resulting residuals in $(\varpi,a)$ remained large across the sampled range, and none of the initial conditions could be differentially corrected to a periodic orbit centered at $\varpi=0$ for the $1{:}2$ resonance. This suggests that no strongly unstable symmetric period-1 orbit exists near $a\approx1.6$~NDU at these energies, although this numerical search does not establish its nonexistence. Accordingly, for $C\geq3.12$ the manifolds of the weakly unstable orbit are no longer enclosed by the separatrix structure of a strongly unstable orbit. Along the computed branches, the stability index varies in a manner qualitatively similar to that found for the $1{:}3$ and $1{:}4$ resonances. As in those cases, the strongly unstable family is far more unstable than the weakly unstable family. At $C = 3.10$, for example, the weakly unstable orbit has $s = 1.45$, whereas the strongly unstable orbit, which lies on the intermediate-eccentricity branch, has $s \approx 1.1\times10^{3}$.

\subsection{Interaction with the $L_2$ Invariant-Manifold Tubes}
\label{subsec:L2tubes}

\begin{figure}
    \centering
    \includegraphics[
        width=0.6\linewidth,
    ]{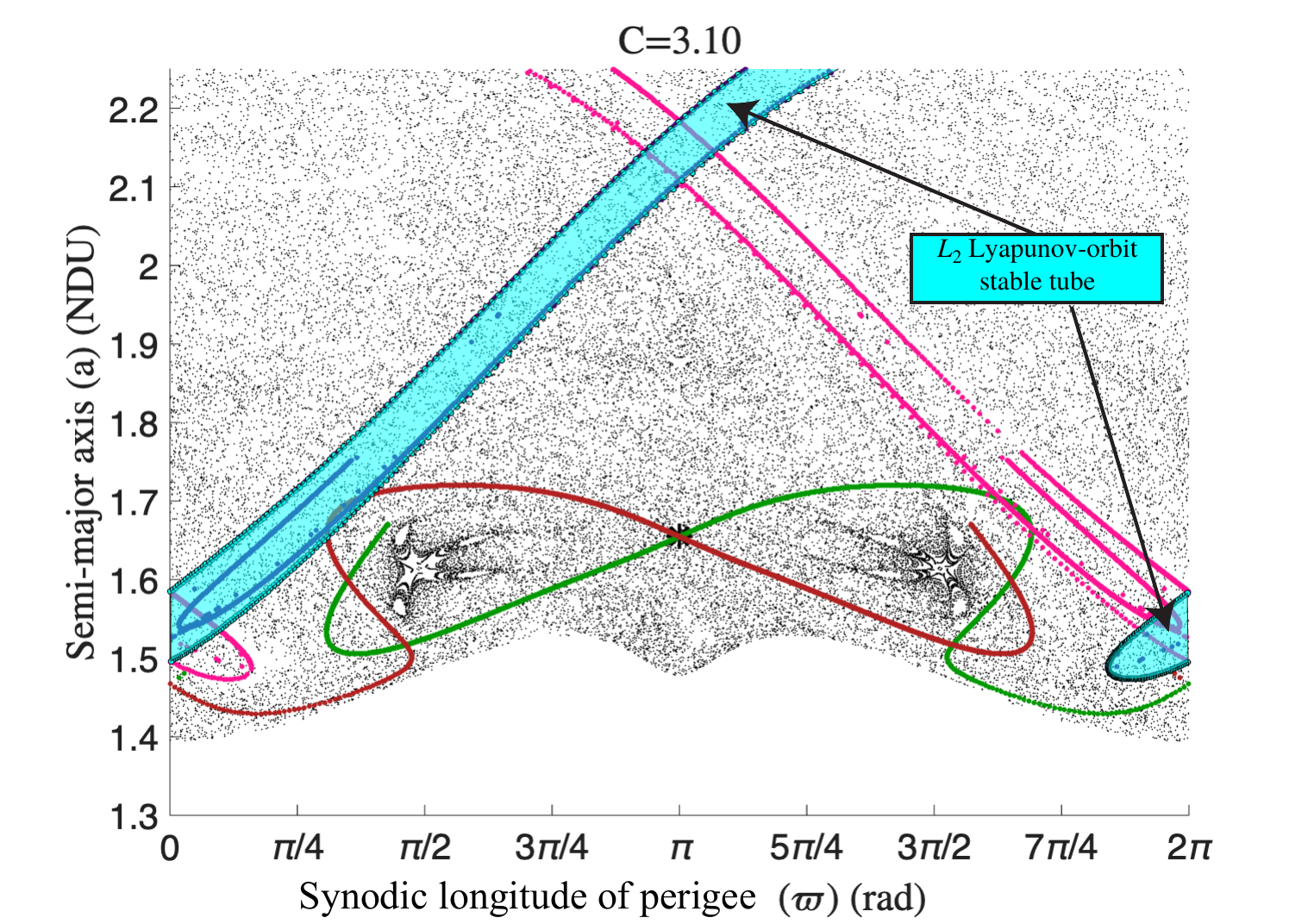}

    \caption{
        Interaction between the $1{:}2$ resonant manifold structure and the
        apogee-section cut of the $L_2$ Lyapunov-orbit stable manifold tube at $C=3.10$.
    }
    \label{fig:12_L2}
\end{figure}

As noted above, the stable manifold of the strongly unstable $1{:}2$ periodic orbit interacts strongly with the $L_2$ Lyapunov-orbit stable manifold tube (Fig.~\ref{fig:12_L2}); by time-reversal symmetry, the corresponding unstable manifolds exhibit an analogous interaction. On the apogee section at $C=3.10$, the $L_2$ stable-tube cut passes close to the $1{:}2$ fixed point, with the lower branch of the resonant stable manifold curling upward to follow the tube geometry. Portions of this branch lie immediately outside the tube boundary, while other portions enter its interior. Initial conditions lying within the tube correspond to transit trajectories that leave the translunar region through the $L_2$ gateway, pass through the lunar neighborhood, and may subsequently re-emerge into translunar space.

Portions of the invariant manifolds associated with both the weakly and strongly unstable $1{:}2$ periodic orbits intersect the $L_2$ stable tube, providing pathways by which trajectories can pass from the exterior translunar region through the lunar gateway and potentially onward into cislunar space. The dynamical role of intersections between lobes associated with unstable resonant periodic orbits and tubes associated with Lyapunov orbits has been established in earlier studies of resonance-mediated transport~\citep{koon2000heteroclinic, koon2001resonance, ross2003trade}. Such intersections provide the geometric mechanism by which exterior resonant trajectories may enter the lunar gateway, interact with the $L_1$--$L_2$ transport network, and connect with interior cislunar MMRs, thereby enabling exterior-to-interior ballistic transport~\citep{ross2003trade, grebow2010trajectory, rawat2025regions, kumar2025cislunar, hiraiwa2024designing}. Explicit heteroclinic connections constructed from this tube dynamics are developed further in Section~\ref{sec:transfers}.

Taken together, the $1{:}2$, $1{:}3$, and $1{:}4$ resonance-zone analyses reveal a common nested architecture of stable islands, unstable periodic-orbit families, and bounding manifold structures, while also exposing substantial differences in their bifurcation behavior and interaction with the lunar gateway. The especially strong coupling of the $1{:}2$ resonance to the $L_2$ transport tubes provides a direct geometric link between translunar resonant dynamics and transport toward the cislunar region, setting the stage for the global resonance map and heteroclinic-transfer analysis that follow.

\section{Global Map of Translunar Resonance Zones}
\label{sec:zones_global}

\begin{figure}
    \centering
    \includegraphics[
        width=0.8\linewidth
    ]{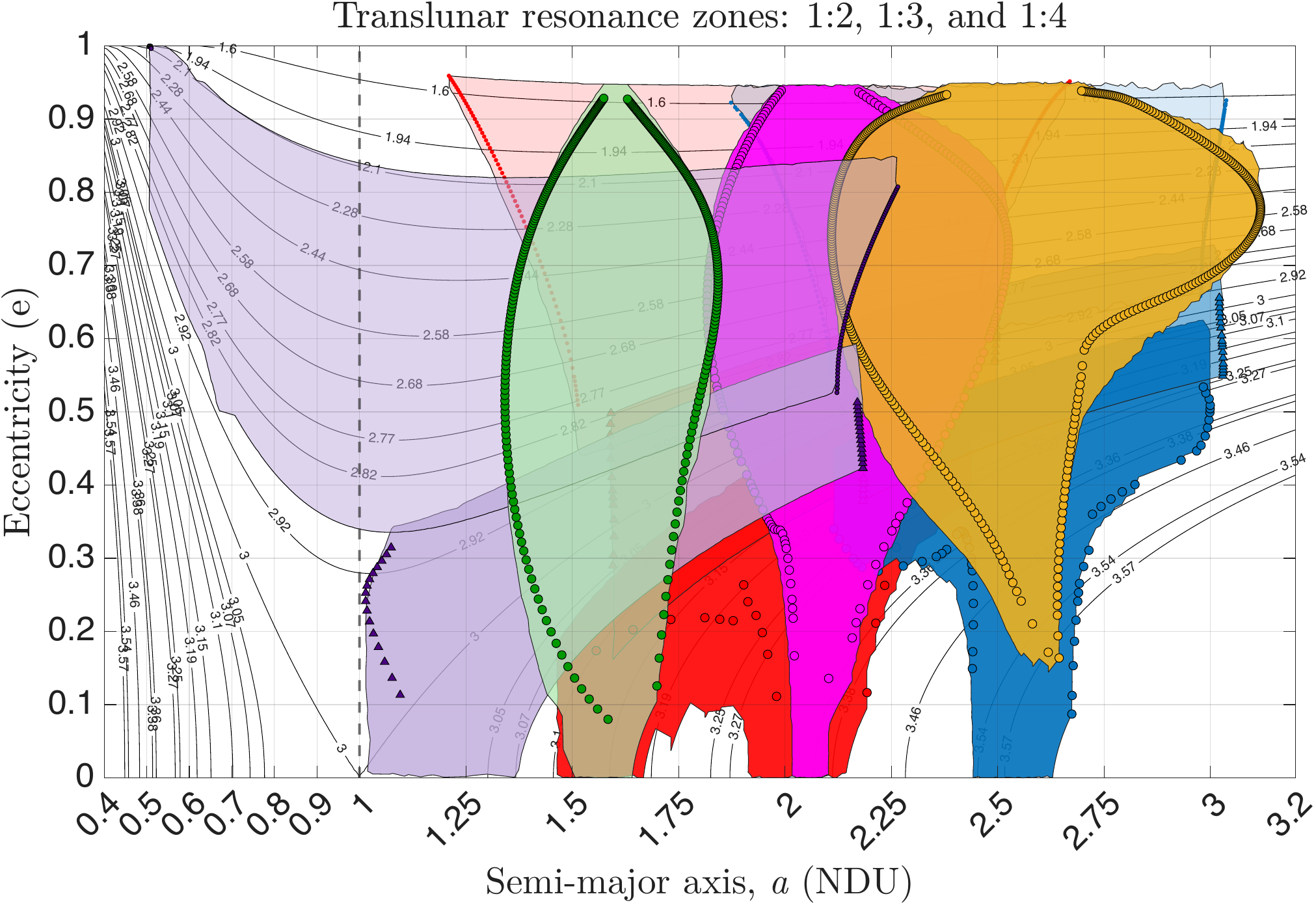}

    \caption{
        Global $(a,e)$ projection of the resonance zones associated with the
        strong and weak families of the exterior $1{:}2$, $1{:}3$, and
        $1{:}4$ lunar MMRs, assembled over $1.50\leq C\leq3.56$ in
        increments of $\Delta C=0.02$. Purple, red, and blue shading denote
        the strong zones of the $1{:}2$, $1{:}3$, and $1{:}4$ resonances,
        respectively, with lighter shades for the branches of higher
        eccentricity; green, magenta, and gold denote the corresponding weak
        zones. Markers show $a_{\min}$ and $a_{\max}$ of each zone at the
        sampled Jacobi constants, with triangles for the
        intermediate-eccentricity strong branches and circles for all other
        zones. Thin black curves are Tisserand curves
        (Eq.~\ref{eq:tisserand}) labeled by $C$, and the dashed vertical line
        marks the lunar distance, $a=1$~NDU.
    }
    \label{fig:all_zones}
\end{figure}

The resonance zones delineated in Section~\ref{sec:zones_local} describe the phase-space structure at individual values of the Jacobi constant. To construct a global picture of the exterior lunar resonance architecture, the strong- and weak-family resonance zones of the $1{:}2$, $1{:}3$, and $1{:}4$ MMRs are computed over $1.50\leq C\leq3.56$ in increments of $\Delta C=0.02$. At each Jacobi constant, the semi-major-axis extent of the bounding manifold structure is determined and projected into the geocentric osculating $(a,e)$ plane. The resulting composite map is shown in Fig.~\ref{fig:all_zones}.

\begin{figure}
    \centering
    \includegraphics[
        width=\linewidth
    ]{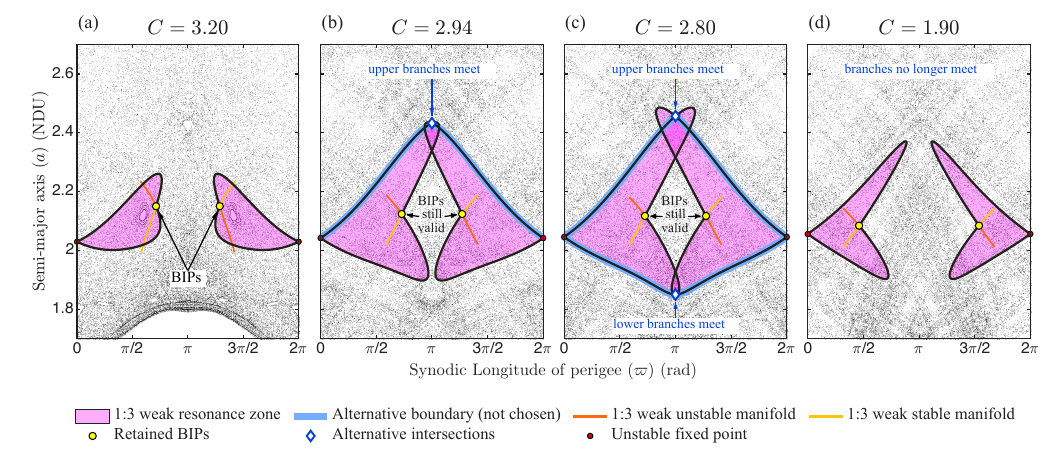}

    \caption{
        Weak $1{:}3$ resonance zones at (a) $C=3.20$, (b) $C=2.94$,
        (c) $C=2.80$, and (d) $C=1.90$. As $C$ decreases, the separatrices
        expand and meet at $\varpi=\pi$, first along the upper branches (b)
        and then also along the lower branches (c), forming an alternative
        boundary which is not chosen (blue). At still lower $C$, the zones contract and the
        branches no longer meet (d). The original BIPs (yellow) remain valid
        PIPs throughout and are retained.
    }
    \label{fig:13_bip_alternative}
\end{figure}

As $C$ varies, the BIPs selected according to Section~\ref{subsec:poincare} are followed and tested at each energy. For the weak zones, the separatrices expand and can meet on the symmetry axis opposite the saddle, at $\varpi=0$ for the $1{:}2$ and $1{:}4$ resonances and $\varpi=\pi$ for the $1{:}3$ resonance. The upper branches then intersect each other, as do the lower branches, forming an alternative upper and lower boundary, as illustrated for the $1{:}3$ resonance in Fig.~\ref{fig:13_bip_alternative}. Both intersections occur for $2.0\lesssim C\lesssim3.0$ in the $1{:}4$ resonance and for $2.4\lesssim C\lesssim2.9$ in the $1{:}3$ resonance, whereas in the $1{:}2$ resonance only the upper branches meet in this way, for $2.6\lesssim C\lesssim2.8$. Because these intersections pair different stable and unstable branches from those that define the original BIP, they do not disqualify it, and we verified that it remains a valid PIP at every energy at which it was resolved. We therefore retain the original BIP, so that the weak zones are defined consistently at all energies. The retained boundary still captures the extent of the weak zone, spanning a semi-major-axis range at least as wide as that of the alternative boundary.

\begin{figure}
    \centering
    \includegraphics[
        width=\linewidth
    ]{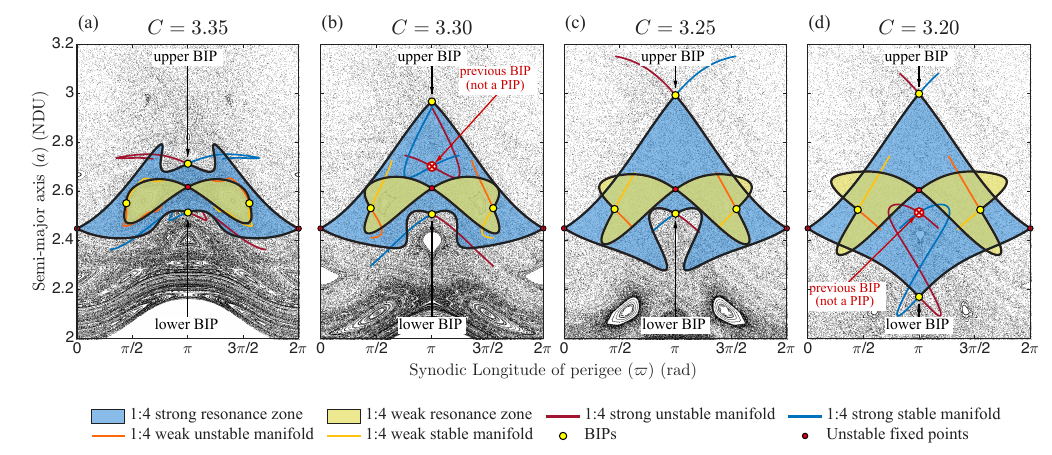}

    \caption{
        Resonance zones of the $1{:}4$ strongly and weakly unstable orbits at
        (a) $C=3.35$, (b) $C=3.30$, (c) $C=3.25$, and (d) $C=3.20$, showing the changes of the upper and lower strong-zone BIPs. As $C$ decreases, the expanding lobes
        intersect at $\varpi=\pi$ at a shorter arc length, first on the upper
        boundary (b) and then on the lower boundary (d). The previous BIP (red
        cross) is then no longer a PIP, and the new intersection is selected.
        The BIPs of the weak zone are retained throughout.
    }
    \label{fig:14_bip_change}
\end{figure}

For the strong zones, by contrast, the BIP can change, as illustrated for the $1{:}4$ resonance in Fig.~\ref{fig:14_bip_change}. Here, the BIPs lie on $\varpi=\pi$. As $C$ decreases, the manifold lobes expand until a lobe reaches this axis and creates a new intersection at a shorter arc length. The previously selected point then no longer qualifies as a PIP, and the BIP is reselected. This occurs near $C\approx3.30$ for the upper boundary (Fig.~\ref{fig:14_bip_change}(b)) and $C\approx3.23$ for the lower boundary, which has therefore changed by $C=3.20$ (Fig.~\ref{fig:14_bip_change}(d)). The $1{:}3$ strong zone behaves similarly, with its BIPs on $\varpi=0$ changing near $C\approx3.22$ for the upper boundary and $C\approx3.14$ for the lower boundary. The change of BIP does not interrupt the continuous variation of the semi-major-axis extent, because the lobe that supplies the new BIP already determined the extreme semi-major axis of the boundary before the change. The area enclosed by the boundary, by contrast, jumps at these energies, because the zone abruptly gains the area associated with this lobe.

In the translunar regime, the projection of a fixed-$C$ PCR3BP energy surface into the $(a,e)$ plane increasingly departs from the leading-order Tisserand approximation of Eq.~\eqref{eq:tisserand}. Consequently, section crossings belonging to a single Jacobi constant do not collapse onto a single Tisserand curve but instead occupy a finite range in eccentricity; this effect is examined further in Appendix~\ref{subsec:ext_curvature} and Fig.~\ref{fig:ext_resonance_curvature}. For the global map, the resonance-zone boundary at each $C$ is therefore represented by the full semi-major-axis extent attained over all $\varpi$. This construction slightly broadens the projected zone, particularly where the fixed-$C$ surface exhibits appreciable curvature; however, the broadening is small compared with the zone widths and separations, and the large-scale pattern of resonance extent and overlap in Fig.~\ref{fig:all_zones} is unaffected. The finite eccentricity spread also explains why the discrete boundary markers in Fig.~\ref{fig:all_zones} do not everywhere coincide exactly with the edges of the shaded regions: a resonance zone computed at one Jacobi constant occupies a finite $(a,e)$ footprint that can overlap the projected footprints of neighboring energy surfaces.

Taken together, the resonance zones of the $1{:}2$, $1{:}3$, and $1{:}4$ MMRs occupy an extensive portion of circumterrestrial phase space, extending from well inside the Moon's orbital distance to $a\approx3.1$~NDU (about $1.2$~Mkm), roughly $80\%$ of Earth's Hill radius ($R_H\approx1.5$~Mkm); the largest apogee distances approach or exceed $R_H$. To compare the zones, we average the semi-major-axis span, $a_{\max}-a_{\min}$, over the sampled Jacobi constants. The strong-family $1{:}2$ resonance zone exhibits the largest mean span, approximately $606{,}000$ km. In particular, the high-eccentricity branch extends from $a\approx0.5$ NDU in cislunar space to $a\approx2.3$ NDU in the translunar realm. Its inward reach therefore overlaps the semi-major-axis domains occupied by interior lunar resonances, including the $2{:}1$, $5{:}2$, and $3{:}1$ MMRs, indicating the possibility of direct inter-resonance transport between the exterior and interior resonance networks.

The intermediate-eccentricity branch of the $1{:}2$ zone has a mean span of approximately $435{,}000$ km and extends into the lunar gateway and co-orbital region. The corresponding mean spans of the strong-family $1{:}3$ and $1{:}4$ resonance zones are approximately $407{,}000$ and $331{,}000$ km, respectively. The weak-family zones are narrower: the $1{:}2$ weak resonance zone has the smallest mean span, approximately $125{,}500$ km, while the $1{:}3$ and $1{:}4$ weak zones have mean spans of approximately $193{,}000$ and $251{,}000$ km, respectively.

The weak-family resonance zones lie largely within the regions of influence of the corresponding strong-family resonances, although their bounding manifolds intersect as the Jacobi constant varies. At intermediate Jacobi constants, however, the upper boundaries of the $1{:}3$ and $1{:}4$ weak zones extend beyond those of the strong zones, by up to $0.04$ and $0.13$ NDU, respectively. Substantial overlap also occurs among the $1{:}2$, $1{:}3$, and $1{:}4$ resonance zones, particularly at lower Jacobi constants, where the separatrix structures extend over larger ranges of semi-major axis. These overlap regions identify portions of phase space in which manifold intersections and inter-resonance transport occur, including heteroclinic connections between weakly and strongly unstable periodic-orbit families of the same or different MMRs. At higher Jacobi constants, the resonance zones narrow and their mutual overlap decreases as the associated lobes contract; when the relevant stable and unstable manifold branches cease to intersect, the corresponding inter-resonance flux between these three resonances vanishes. More generally, the transport flux associated with a turnstile mechanism is related to the area of its lobes~\citep{meiss2015thirty}.

The present analysis considers only the exterior $1{:}n$ lunar resonances, although the translunar realm contains a substantially denser resonance network. Additional first- and higher-order lunar MMRs, including the $3{:}4$, $2{:}3$, $3{:}5$, and $2{:}5$ commensurabilities, as well as solar MMRs such as $6{:}1$, $5{:}1$, and $4{:}1$, are cataloged by~\citet{rosengren2026primer}. Many of these resonances occupy the same broad regions of $(a,e)$ space as the $1{:}n$ zones considered here and may therefore contribute additional structure to the observed resonance-overlap network. Their presence reinforces the interpretation of the translunar realm as a dynamically intricate environment containing a dense hierarchy of interacting lunar and solar resonances.

For the weakly unstable families of the $1{:}3$ and $1{:}4$ resonances, the stability index varies over a substantially smaller range than for the corresponding strongly unstable families. Its variation broadly follows that of the resonance-zone extent, with greater instability occurring toward the central portion of the sampled Jacobi-constant interval and weaker instability toward its endpoints. The strong-family resonance zones, by contrast, are distributed among distinct low-, intermediate-, and high-eccentricity branches, producing small offsets between the portions of the global zone associated with each family. The resonance-zone extent does not, however, scale monotonically with the linear stability index: the high-eccentricity branch can occupy a broader region of phase space despite possessing a smaller stability index than the intermediate-eccentricity branch.

With the exception of the weakly unstable $1{:}4$ resonance zone, all resonance zones considered here extend toward nearly circular motion ($e\rightarrow 0$). This distinction arises from the location of the symmetry-breaking pitchfork bifurcation and the geometry of the corresponding Jacobi energy contours in the $(a,e)$ plane. For the $1{:}4$ resonance, the pitchfork bifurcation occurs near $C\approx 3.51$ and $e\approx 0.145$, where the symmetric periodic orbit transitions from linearly stable to weakly unstable and gives rise to a pair of asymmetric stable families (Fig.~\ref{fig:bifurcation}). At higher Jacobi constants, the symmetric orbit remains linearly stable and therefore lacks the invariant manifolds that bound the weak resonance zone. Consequently, the weakly unstable $1{:}4$ resonance zone does not extend toward $e\rightarrow0$ in the global $(a,e)$ projection. The weakly unstable $1{:}3$ family undergoes a similar pitchfork bifurcation near $C\approx 3.35$ and $e\approx 0.144$; however, the curvature of the corresponding Jacobi energy contours allows its resonance zone to extend toward $e\rightarrow0$. For the $1{:}2$ resonance, the pitchfork bifurcation occurs near $C\approx 3.16$ and $e\approx 0$, allowing the weak resonance zone to reach nearly circular motion.

As discussed in Section~\ref{subsec:12_zone_local}, the high-eccentricity branch of the $1{:}2$ strong family becomes stable for $C\lesssim2.10$. In this interval, the separatrix-based resonance-zone construction used for hyperbolic periodic orbits is no longer applicable. Instead, the associated stable libration region may be characterized by its \emph{stable resonance width}, defined by the semi-major-axis extent of the outermost invariant curve surrounding the stable island, as employed for the interior lunar resonances by~\citet{rawat2026cislunar}. These stable widths are not computed in the present analysis. Consequently, the $1{:}2$ strong-family resonance zone terminates at high eccentricity in Fig.~\ref{fig:all_zones}; this termination reflects the change in stability of the periodic-orbit family rather than the disappearance of the underlying resonant structure.

The Poincar\'e maps (e.g. Fig.~\ref{fig:ext_resonance}) show that the stable libration islands associated with each MMR lie entirely within the surrounding weak resonance structure, so their widths are smaller than that of the weak resonance zone. Consequently, in the global $(a,e)$ map, the stable resonance widths are enclosed within the extent of the weak resonance zone. Moreover, Fig.~\ref{fig:bifurcation} shows that the asymmetric family is linearly stable only near its two ends, at high and low Jacobi constants, adjacent to the symmetry-breaking pitchforks. At intermediate Jacobi constants, corresponding to intermediate eccentricities, the asymmetric orbits become unstable. Consequently, the associated period-1 stable libration islands disappear, resulting in gaps in the stable resonance widths over the corresponding eccentricity range. This loss of stability of the asymmetric period-1 orbits does not, however, preclude stable islands associated with higher-period orbits, which are not continued in this study.

\begin{figure}
    \centering
    \includegraphics[
        width=0.95\linewidth
    ]{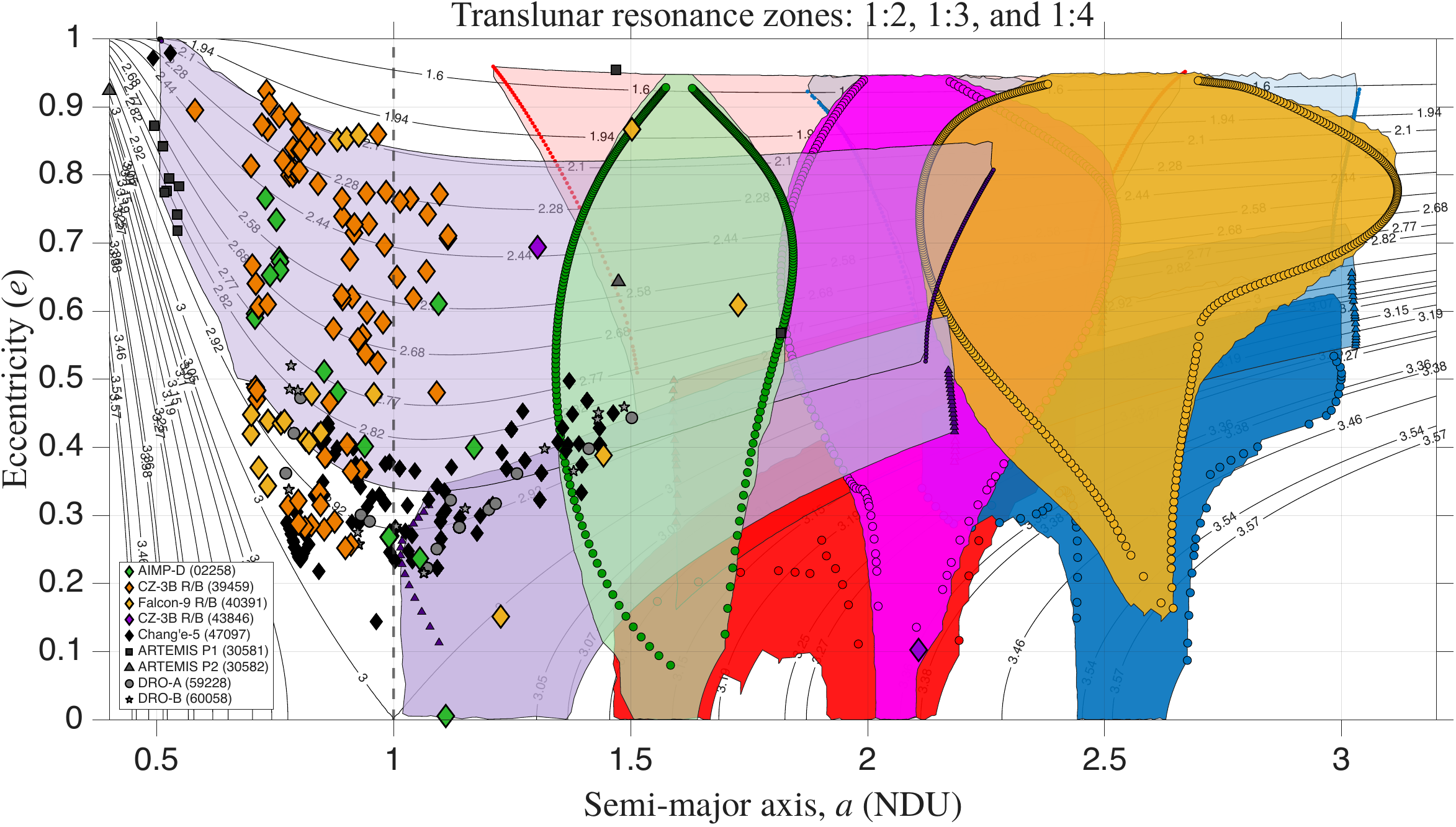}

    \caption{ 
        Translunar spacecraft and rocket bodies from a Space-Track TLE extraction (accessed 27 August 2026) projected into
        the geocentric $(a,e)$ plane and overlaid on the global resonance-zone
        map of Fig.~\ref{fig:all_zones}. Colored markers denote TLE-derived
        orbital states, which are geocentric osculating elements computed from SGP4 states at the TLE epochs, not the original TLE mean elements. The epochs of the plotted states span 28 April 1967 to 10 August 2026. The highlighted objects are examined in detail in
        Section~\ref{sec:ephem}.
    }
    \label{fig:all_zones_TLE}
\end{figure}

The cataloged translunar population is overlaid on the global $(a,e)$ resonance-zone map in Fig.~\ref{fig:all_zones_TLE} to provide context for the portions of phase space sampled by known artificial objects. Four representative objects---Explorer~33 (AIMP-D; 02258), Falcon~9~R/B (40391), and the CZ-3B rocket bodies 43846 and 39459---are highlighted and examined in greater dynamical detail in Section~\ref{sec:ephem}. The cataloged population remains sparse: some objects remain near the lunar co-orbital region, whereas others cross repeatedly among the cislunar, lunar-gateway, and translunar domains over their observational histories. We refer to the latter as \emph{circumterrestrial interlopers}.

The available catalog states lie predominantly within the broad $(a,e)$ footprints of the weak- and strong-family $1{:}2$ resonance zones, with fewer samples extending toward the $1{:}3$ region. This comparison should be interpreted cautiously. The catalog is neither a complete census of the translunar population nor are individual TLE states synchronized with the apogee section on which the PCR3BP resonance zones are constructed. The overlay therefore identifies regions of potential dynamical relevance rather than establishing that a particular object occupies a specific resonance. The trajectory reconstructions and section-based comparisons developed in Section~\ref{sec:ephem} provide a more direct assessment of that relationship.

Taken together, the results of this section reveal the global extent and substantial mutual overlap of the resonance zones associated with the exterior $1{:}2$, $1{:}3$, and $1{:}4$ unstable lunar MMRs. Their separatrix geometries extend across the cislunar--translunar environment and interact with the $L_2$ gateway structure, producing a connected phase-space architecture capable of supporting transport among dynamically distinct regions. The resulting map provides a global representation of these exterior lunar resonance zones and establishes the phase-space framework for the heteroclinic transport analysis that follows.

\section{Heteroclinic Connections and Operational Times-of-Flight}
\label{sec:transfers}

The substantial overlap among the $1{:}2$, $1{:}3$, and $1{:}4$ resonance zones (Figs.~\ref{fig:all_zones} and~\ref{fig:all_zones_TLE}) identifies broad regions of phase space in which heteroclinic connections may facilitate inter-resonance transport. Of particular interest are pathways linking the translunar and cislunar regimes at Jacobi constants for which the $L_1$ and $L_2$ necks are open (cf.\ Section~\ref{subsec:L2tubes}). As discussed in Section~\ref{sec:ephem}, existing spacecraft and rocket bodies already traverse the lunar gateway and transition among these regions. Natural small bodies may follow analogous pathways: an asteroid or comet entering the translunar region may become temporarily captured within Earth's gravitational domain and subsequently transported toward cislunar space through multi-body dynamics. A planetary analogue of such resonance-mediated transport is provided by comet Oterma in the Sun--Jupiter system~\citep{koon2001resonance}. Such objects may represent either an impact hazard or an opportunity for close-proximity scientific investigation.

Identifying heteroclinic connections within the network of MMRs spanning cislunar and translunar space, and characterizing their interactions with the $L_1$ and $L_2$ invariant-manifold tubes, therefore provides a dynamical framework for constructing low-energy transfer pathways that can subsequently be assessed in higher-fidelity models. The same transport architecture also expands the mission-design space for applications ranging from asteroid capture and retrieval to the establishment and servicing of cislunar and translunar infrastructure.

\begin{figure}
    \centering
    \includegraphics[
        width=\linewidth
    ]{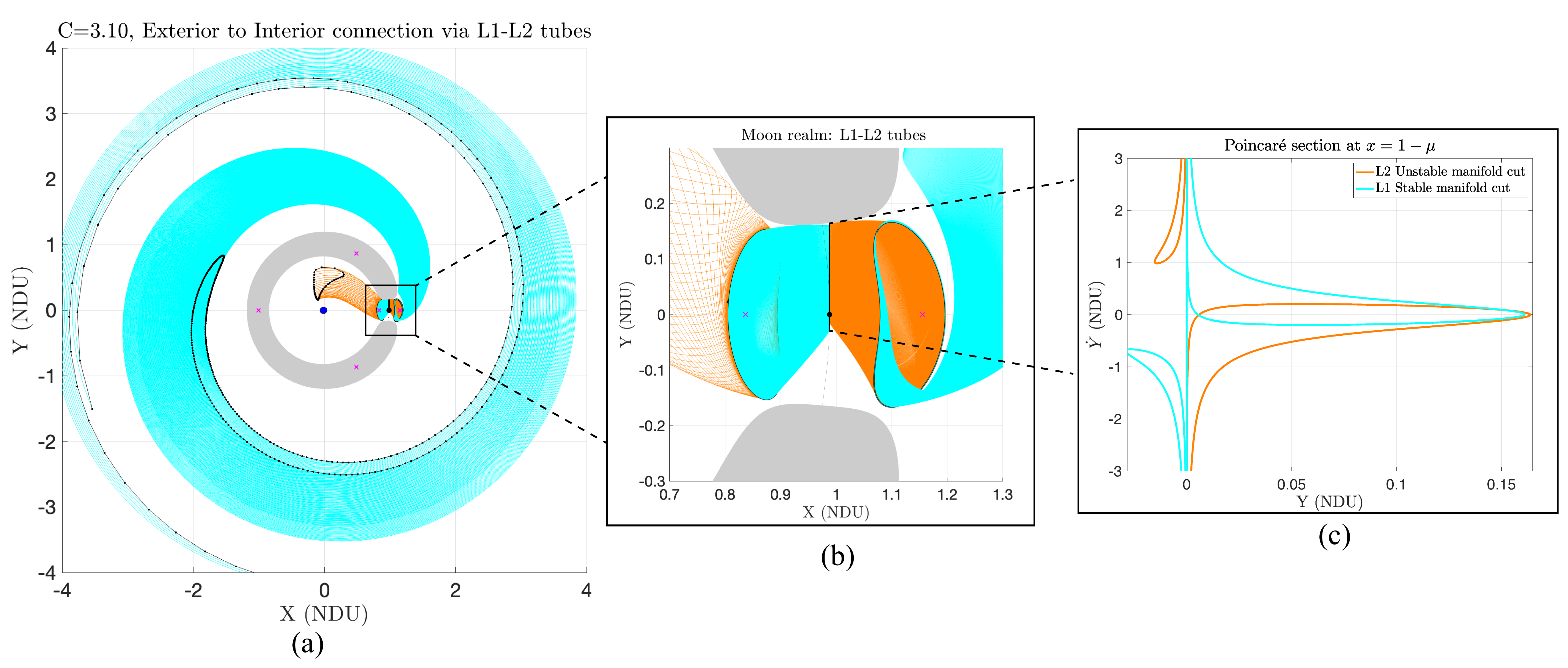}

    \caption{
        Tube dynamics at $C=3.10$ associated with the $L_1$ and $L_2$
        Lyapunov orbits and their stable and unstable invariant manifolds
        across the translunar, lunar-gateway, and cislunar regions. Black
        curves denote the apogee-section cut of the $L_2$ tube in the
        translunar region and the perigee-section cut of the $L_1$ tube in
        cislunar space. Insets: (b) intersection of the $L_2$ unstable and
        $L_1$ stable manifold tubes on the section $x=1-\mu$; (c) the
        corresponding tube cuts in the $(y,\dot{y})$ plane.
    }
    \label{fig:tube_dynamics}
\end{figure}

At still lower Jacobi constants, corresponding to higher energies, direct connections may exist between cislunar and translunar resonant structures; for example, the high-eccentricity $1{:}2$ resonance zone extends well into cislunar space. Of particular interest here is the intermediate-energy regime defined by Eq.~\eqref{eq:L1L2_open}, in which the $L_1$ and $L_2$ necks are open while the $L_3$ neck remains closed. In this regime, transport between the translunar and cislunar regions is organized by the invariant-manifold tubes associated with the $L_1$ and $L_2$ Lyapunov orbits. Their stable and unstable manifolds form codimension-one separatrices within the constant-$C$ manifold $\mathcal{M}_C$, partitioning transit and non-transit trajectories. For the adopted Earth--Moon mass ratio, the critical values are $C_{L_1}\simeq3.1883$, $C_{L_2}\simeq3.1722$ and $C_{L_3}\simeq3.0121$, so the heteroclinic connections constructed below at $C=3.10$ and $3.15$ lie in this regime. The reconstructed trajectories of Section~\ref{sec:ephem}, by contrast, have mean Jacobi constants $1.864\leq\overline{C}\leq2.209$ (Table~\ref{tab:ephem_arcs}), below all three collinear critical values and below $C_{L_4}=C_{L_5}=3-\mu+\mu^2$. At these energies the zero-velocity constraints no longer enforce the same two-neck passage geometry. The tube-mediated routes constructed in this section are therefore not proposed as the mechanisms responsible for the motions described in Section~\ref{sec:ephem}, which belong to a different dynamical regime.

Figure~\ref{fig:tube_dynamics} illustrates this transport mechanism at $C=3.10$. In the translunar region, the apogee-section cut of the $L_2$ stable manifold tube is shown by the black curves and may be compared with the exterior-resonance Poincar\'e map to determine which MMR structures interact with the $L_2$ gateway. Trajectories initialized within the corresponding transit tube pass through the $L_2$ neck into the lunar-gateway region and subsequently follow the interior branch of the $L_2$ transport structure. Within this region, the $L_2$ unstable manifold tube intersects the $L_1$ stable manifold tube, providing a heteroclinic pathway from the outer to the inner lunar gateway.

\begin{figure}
    \centering
    \includegraphics[
        width=0.8\linewidth
    ]{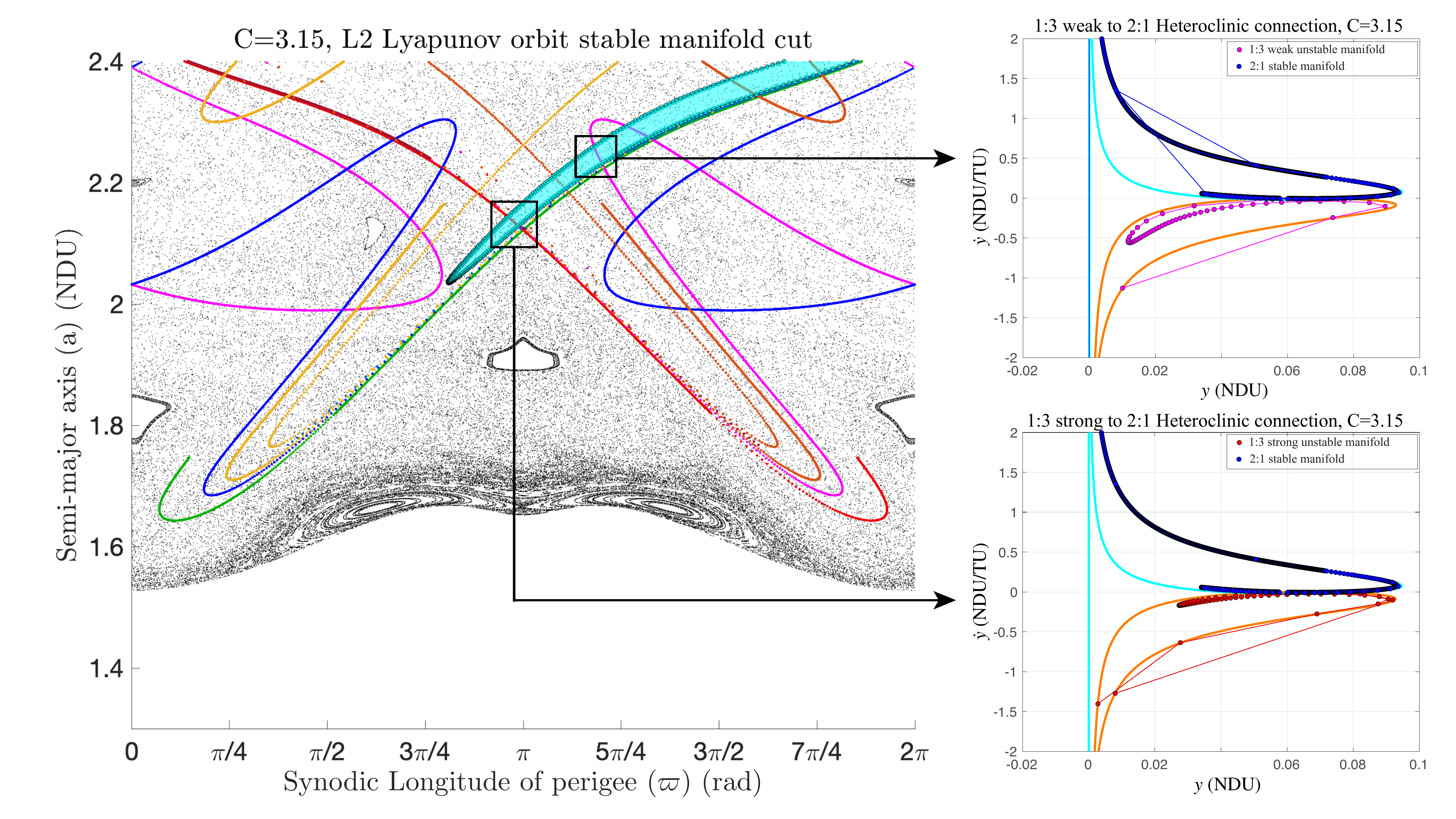}

    \caption{
        Apogee Poincar\'e section in the translunar region at $C=3.15$,
        showing the first cut of the $L_2$ Lyapunov-orbit stable manifold
        tube and selected unstable-manifold segments of the strongly and
        weakly unstable $1{:}3$ resonant periodic orbits. Insets show the
        corresponding manifold curves along with the $2{:}1$ manifold curves on the $x=1-\mu$ section. The
        $L_1$--$L_2$ tube-overlap region is substantially smaller than at
        $C=3.10$, and no heteroclinic intersection is found within the
        manifold branches examined here.
    }
    \label{fig:13strong_weak_21_C=3.15}
\end{figure}

To characterize this connection systematically, a Poincar\'e section is introduced at $x=1-\mu$. The first cut of the $L_2$ unstable manifold is recorded during forward propagation with decreasing $x$, while the first cut of the $L_1$ stable manifold is obtained by backward propagation with increasing $x$; both cuts therefore correspond to crossings with $\dot{x}<0$ in forward time. These cuts in the $(y,\dot{y})$ plane, shown in Fig.~\ref{fig:tube_dynamics}(c), exhibit a substantial overlap region. Following~\citet{koon2000heteroclinic}, a connection formed by the $q_{\rm cut}$-th cut of the $L_2$ unstable tube and the $p_{\rm cut}$-th cut of the $L_1$ stable tube winds $(q_{\rm cut}+p_{\rm cut}-1)/2$ times around the Moon. A connection on the first cuts ($p_{\rm cut}=q_{\rm cut}=1$) therefore corresponds to half a revolution around the Moon during passage through the lunar gateway. On the second cuts ($p_{\rm cut}=q_{\rm cut}=2$), both manifolds cross the section in the opposite direction, and a connection there corresponds to one and a half revolutions. The second cuts are examined only when no heteroclinic connection between the resonant orbits is found on the first cuts, as in the case of $C=3.15$ discussed in Fig.~\ref{fig:13strong_weak_21_C=3.15}. Initial conditions within this intersection are carried from the $L_2$ transit structure into the $L_1$ stable tube and subsequently through the $L_1$ gateway into cislunar space. The perigee-section cut of the resulting $L_1$ transport tube may then be overlaid on a cislunar perigee Poincar\'e map to identify the interior resonant structures accessible through this pathway. The time-reversed construction analogously describes transport from the cislunar to the translunar regime.

\begin{figure}
    \centering

    \subfigure[]{%
        \label{fig:cut_ext}%
        \includegraphics[
            width=0.49\linewidth
        ]{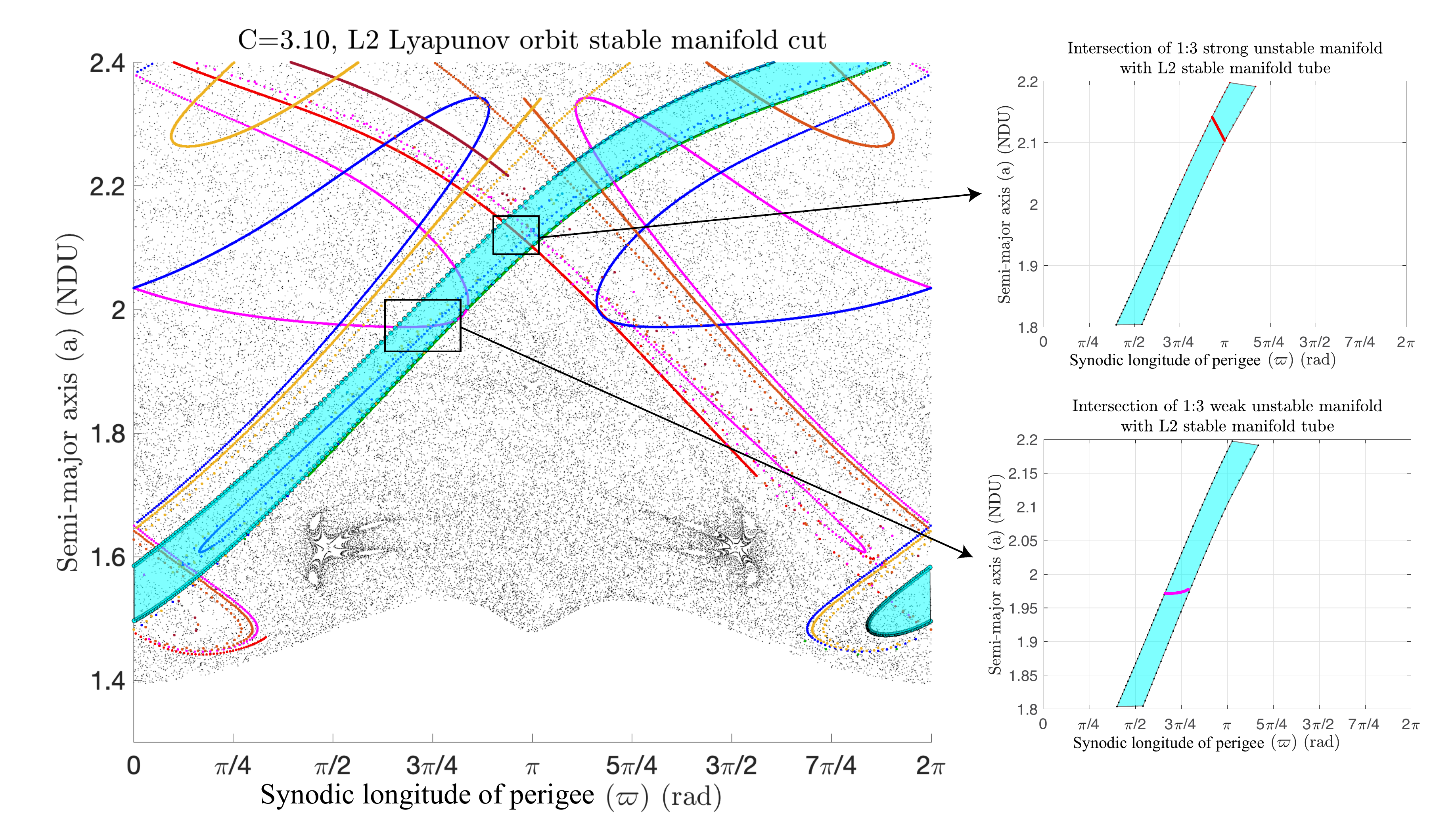}%
    }%
    \hfill
    \subfigure[]{%
        \label{fig:cut_int}%
        \includegraphics[
            width=0.49\linewidth
        ]{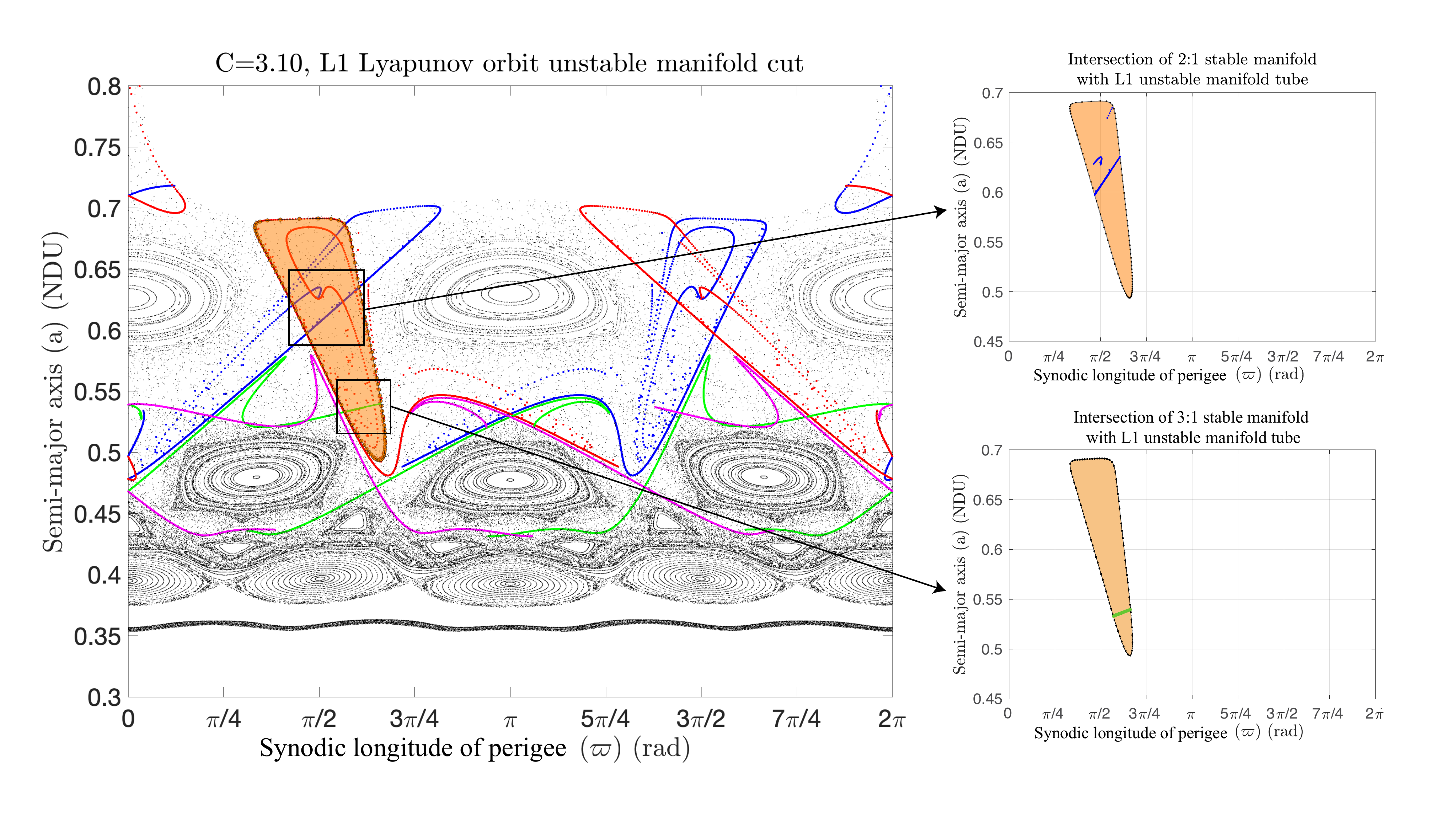}%
    }%

    \caption{
        Poincar\'e-section cuts of the lunar-gateway transport tubes at
        $C=3.10$. (a) Apogee section in the translunar region with the
        first cut of the $L_2$ Lyapunov-orbit stable manifold tube.
        Insets show intersections of the unstable manifolds of the
        strongly and weakly unstable $1{:}3$ resonant periodic orbits
        with the $L_2$ stable tube. (b) Perigee section in cislunar
        space with the first cut of the $L_1$ Lyapunov-orbit unstable
        manifold tube. Insets identify intersections with the stable
        manifolds of the interior $2{:}1$ and $3{:}1$ unstable resonant orbits.
    }
    \label{fig:cut}
\end{figure}

The first apogee-section cut of the $L_2$ stable manifold tube, expressed in orbital-element coordinates, is overlaid on the apogee Poincar\'e map $\Sigma_C$ at $C=3.10$ in Fig.~\ref{fig:cut_ext}. In the exterior region, this cut defines an ``exit'' set: trajectories lying within the transit tube pass through the $L_2$ gateway and subsequently enter the lunar-gateway region, as illustrated schematically in Fig.~\ref{fig:tube_dynamics}. Overlaying the tube cut on the Poincar\'e map therefore identifies portions of the unstable manifolds of exterior resonant periodic orbits that participate in this transport pathway. Although the analysis below focuses on the $1{:}3$ resonance, the $1{:}4$ manifold structure also visibly interacts with the $L_2$ tube. The $1{:}2$ manifolds are omitted here because their interaction with the $L_2$ tube has already been established in Fig.~\ref{fig:12_L2}.

An intersection between the unstable manifold of an exterior MMR periodic orbit and the $L_2$ stable manifold tube establishes a heteroclinic connection between the resonant orbit and the $L_2$ Lyapunov-orbit transport structure. Portions of the resonant unstable manifold lying within the tube correspond to trajectories that transit through the $L_2$ gateway. For both the strongly and weakly unstable $1{:}3$ periodic orbits, the connection analysis uses the first segment of the unstable manifold that falls inside the $L_2$ tube cut, measured along the manifold from the corresponding fixed point on $\Sigma_C$. This segment has undergone the least stretching and is shown in the insets of Fig.~\ref{fig:cut_ext}.

Similarly, Fig.~\ref{fig:cut_int} shows the perigee Poincar\'e map in cislunar space at $C=3.10$, together with the stable and unstable manifolds of the interior $2{:}1$ and $3{:}1$ resonant periodic orbits and the first cut of the $L_1$ Lyapunov-orbit unstable manifold tube. The region enclosed by this cut defines the corresponding ``exit'' set into cislunar space for trajectories arriving through the lunar-gateway transport network. Stable-manifold segments of the $2{:}1$ and $3{:}1$ resonant periodic orbits lying within the cut are selected to construct heteroclinic connections with the strongly and weakly unstable $1{:}3$ exterior resonant orbits. For the $2{:}1$ resonance, several additional disconnected portions of the stable manifold also lie within the tube cut; these are not considered here because they undergo greater stretching and would correspond, when connected, to longer transfer trajectories.

\begin{figure}
    \centering

    \subfigure[]{%
        \label{fig:13strong_21_traj}%
        \includegraphics[
            width=0.48\linewidth
        ]{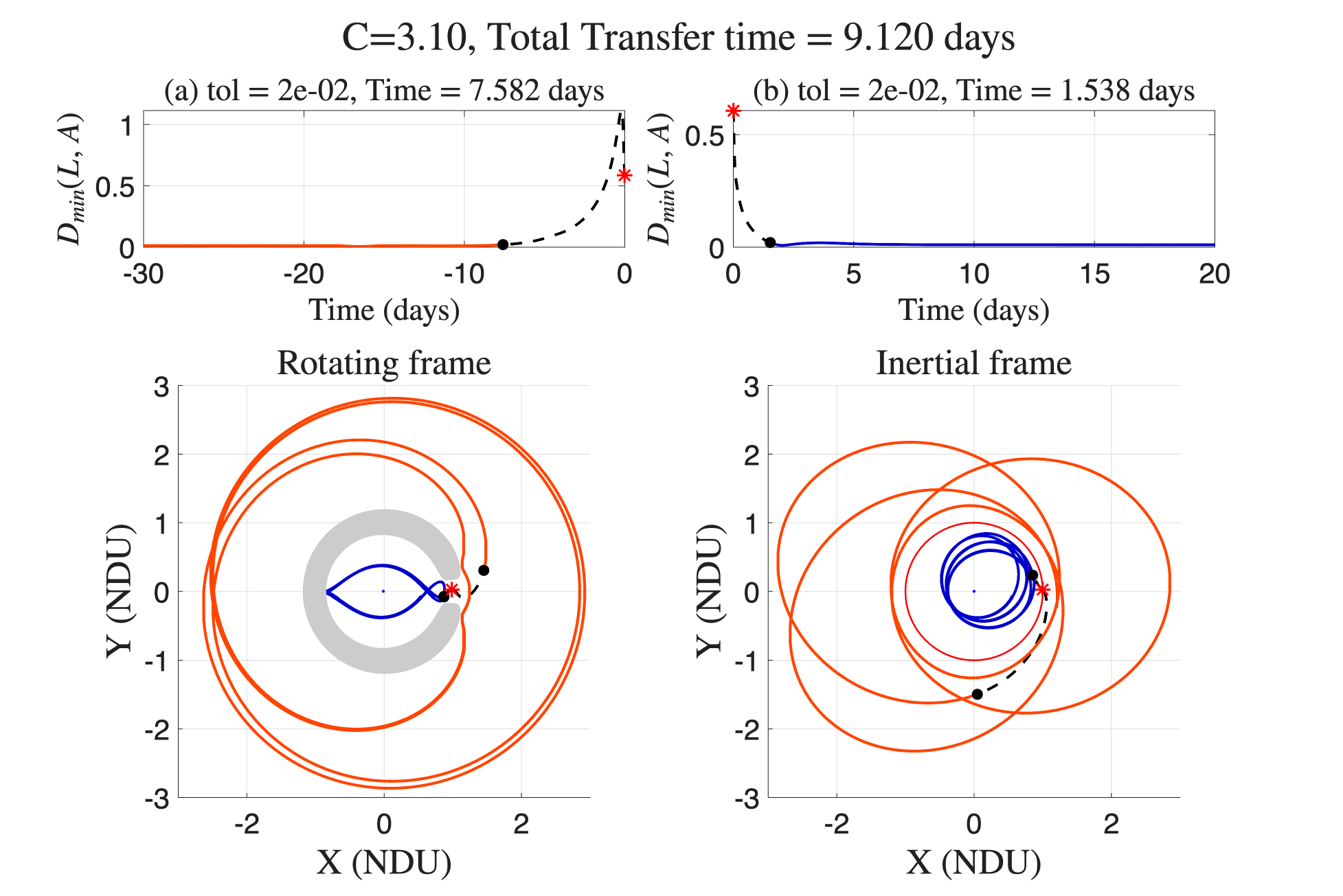}%
    }%
    \hfill
    \subfigure[]{%
        \label{fig:13strong_21_cut}%
        \includegraphics[
            width=0.48\linewidth
        ]{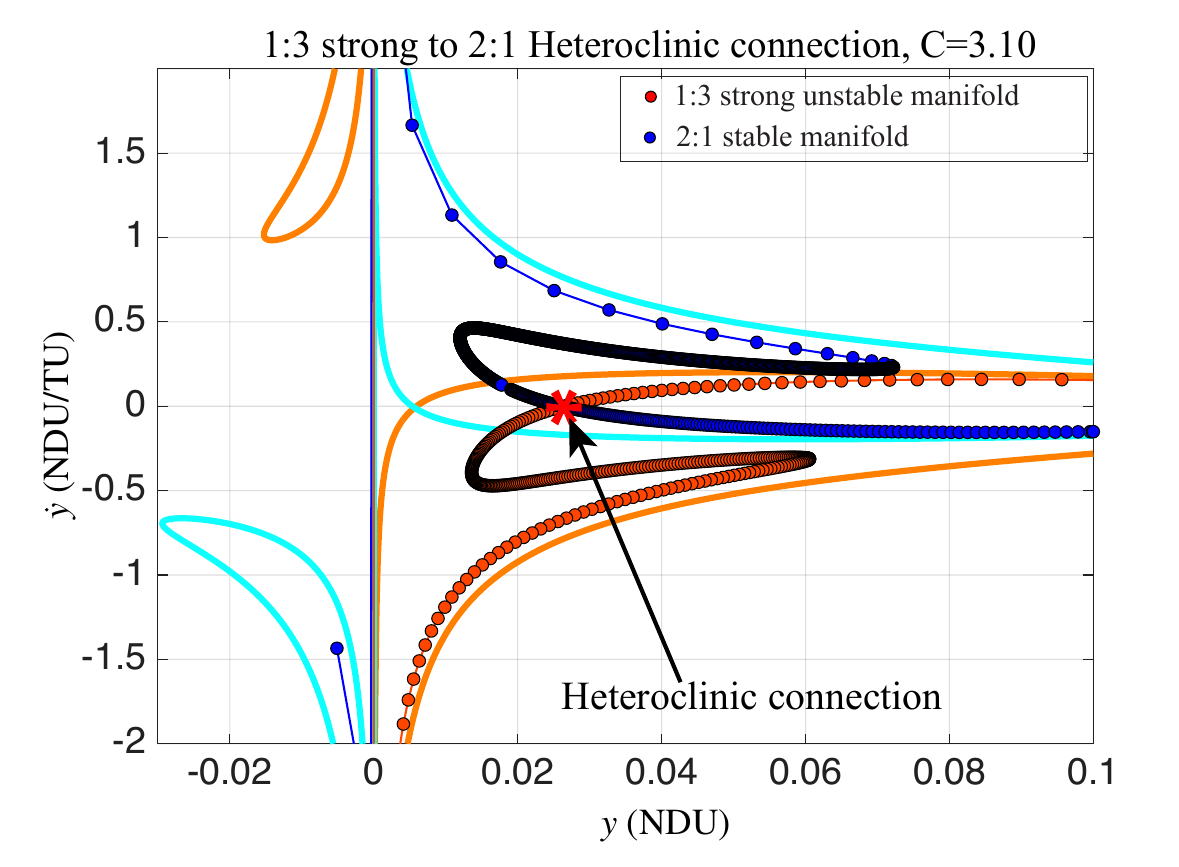}%
    }%

    \caption{
        Heteroclinic transport from the strongly unstable exterior
        $1{:}3$ resonant periodic orbit to the interior $2{:}1$ resonant
        periodic orbit at $C=3.10$.
        (a) Transfer trajectory and associated point-to-set proximity measure.
        (b) Intersection of the exterior unstable and interior stable
        manifold curves within the $L_1$--$L_2$ tube-overlap region on
        the $x=1-\mu$ section.
    }
    \label{fig:13strong_21_C=3.10}
\end{figure}

To establish a heteroclinic connection between exterior and interior resonant orbits, the selected unstable-manifold segment of the strongly or weakly unstable $1{:}3$ periodic orbit must intersect the selected stable-manifold segment of the interior $2{:}1$ or $3{:}1$ periodic orbit within the $L_1$--$L_2$ overlap region on the section $x=1-\mu$. The exterior unstable-manifold segment is therefore propagated forward in time and the interior stable-manifold segment backward in time until each intersects this section.

\begin{figure}
    \centering

    \subfigure[]{%
        \label{fig:13weak_21_traj}%
        \includegraphics[
            width=0.48\linewidth
        ]{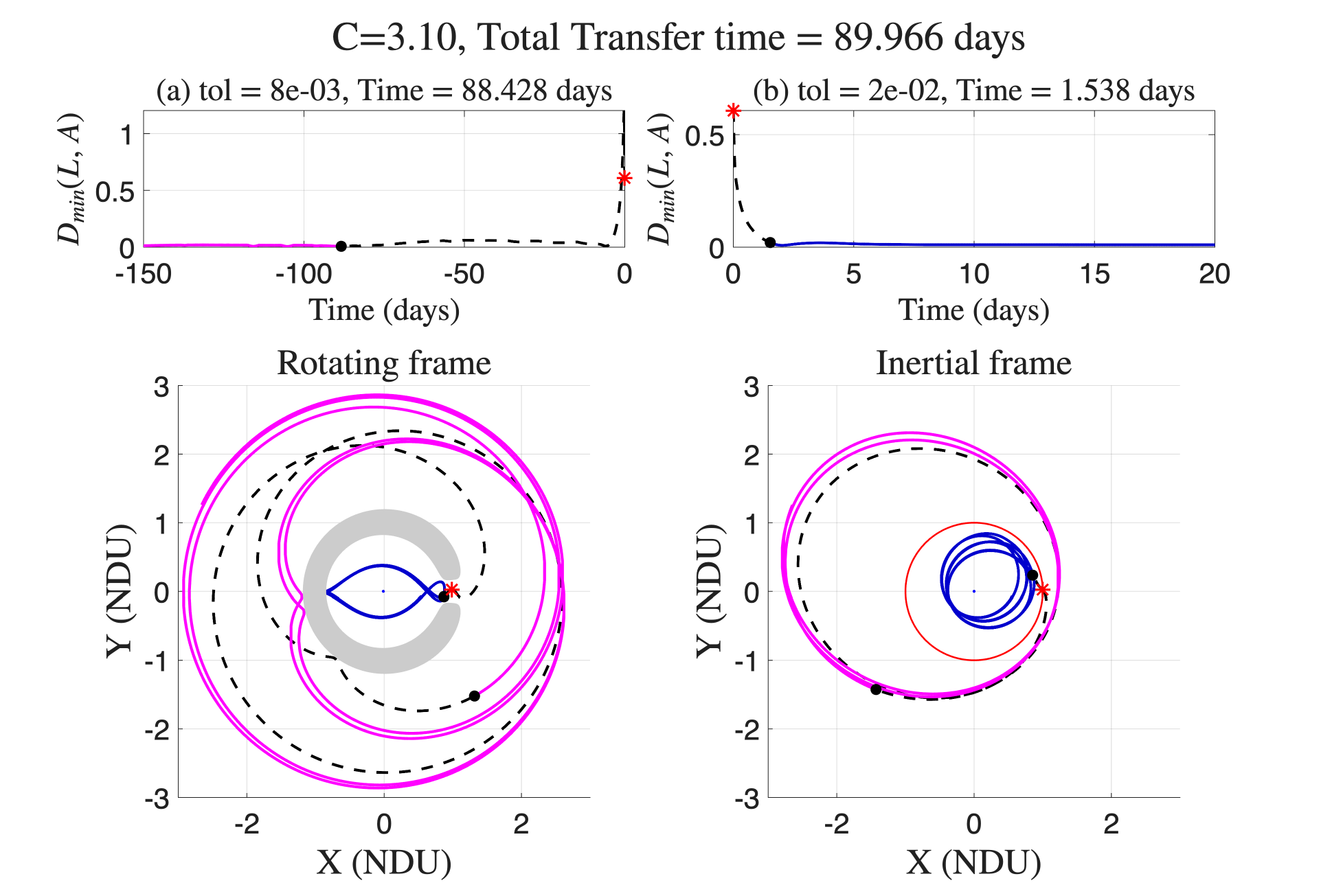}%
    }%
    \hfill
    \subfigure[]{%
        \label{fig:13weak_21_cut}%
        \includegraphics[
            width=0.48\linewidth
        ]{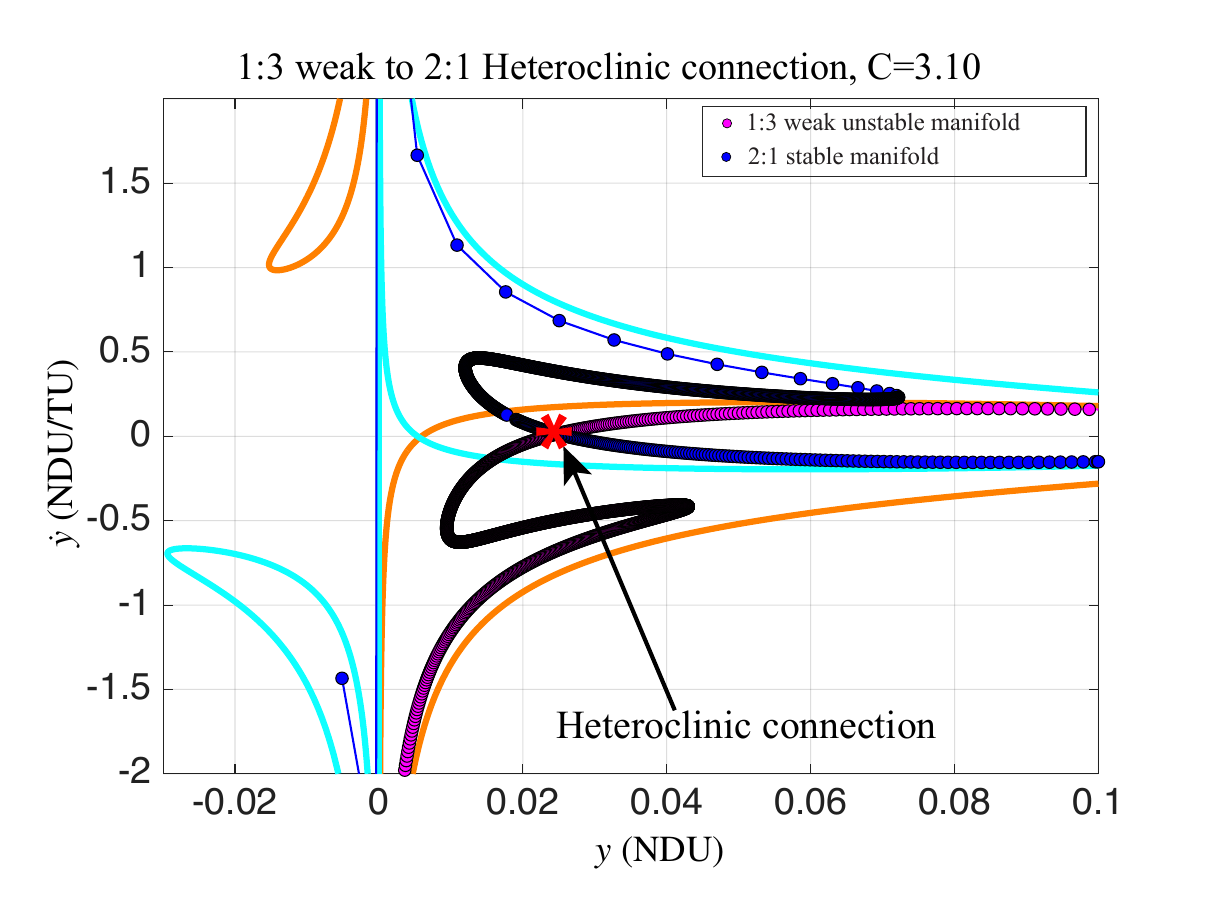}%
    }%

    \caption{
        Heteroclinic transport from the weakly unstable exterior
        $1{:}3$ resonant periodic orbit to the interior $2{:}1$ resonant
        periodic orbit at $C=3.10$.
        (a) Transfer trajectory and associated point-to-set proximity measure.
        (b) Intersection of the exterior unstable and interior stable
        manifold curves within the $L_1$--$L_2$ tube-overlap region on
        the $x=1-\mu$ section.
    }
    \label{fig:13weak_21_C=3.10}
\end{figure}

As shown in Figs.~\ref{fig:13strong_21_cut} and~\ref{fig:13weak_21_cut}, the initially compact manifold segments undergo substantial stretching and evolve into extended curves on the $x=1-\mu$ section. To resolve these curves, the selected segments are densified before propagation. The manifold points within each segment are parameterized by arclength in the $(\varpi,a)$ plane of the corresponding Poincar\'e section and resampled uniformly using shape-preserving piecewise-cubic Hermite interpolation of the orbital elements (MATLAB \texttt{pchip}). Unlike an ordinary cubic spline, this interpolant introduces no spurious oscillations between samples and therefore does not create artificial crossings on the $x=1-\mu$ section. The interpolated elements are converted to Cartesian states and corrected to lie on the energy surface $\mathcal{M}_C$ by rescaling their speed.

Crossings between the exterior unstable and interior stable manifold curves on the $x=1-\mu$ section are identified from the densified curves. Because both curves are continuous, a crossing in the $(y, \dot y)$ plane at fixed energy implies an intersection of the two manifolds and hence the existence of a heteroclinic connection. The transfer trajectory is then approximated using the pair of discretized points, one on each curve, nearest the crossing. The point on the exterior unstable manifold is propagated backward toward the $1{:}3$ periodic orbit, and the point on the interior stable manifold is propagated forward toward the interior resonant orbit.

Figures~\ref{fig:13strong_21_traj} and~\ref{fig:13weak_21_traj} show representative transfers from the strongly and weakly unstable $1{:}3$ resonant periodic orbits, respectively, to the interior $2{:}1$ resonance. The apsidal geometry of the two exterior families remains evident along these trajectories. The perigee of the strongly unstable $1{:}3$ orbit is directed toward the Moon and exhibits comparatively large variations in inertial longitude of perigee, whereas that of the weakly unstable orbit is directed away from the Moon and remains less strongly perturbed.

Mathematically, a heteroclinic trajectory approaches its asymptotic periodic orbits only in the limits $t\rightarrow\pm\infty$. For practical applications, we therefore define an operational \emph{time-of-flight} using empirically selected tolerances on the proximity of the trajectory to the departure and destination orbits. Proximity is quantified using the point-to-set proximity measure $D_{\min}$ introduced by~\citet{kumar2025cislunar}, evaluated in the combined angular-momentum ($\mathbf{L}$) and Laplace-vector ($\mathbf{A}$) representation. Let $\Gamma_i$ and $\Gamma_f$ denote the departure and destination periodic orbits, and let $\mathcal{M}(t)$ denote the state along the heteroclinic trajectory. Then $D_{\min}(\mathcal{M}(t),\Gamma_f)$ is the minimum distance between $\mathcal{M}(t)$ and the set of states comprising $\Gamma_f$. Since the trajectory lies on the stable manifold of $\Gamma_f$, $D_{\min}(\mathcal{M}(t),\Gamma_f)\rightarrow0$ as $t\rightarrow\infty$; likewise, since it lies on the unstable manifold of $\Gamma_i$, $D_{\min}(\mathcal{M}(t),\Gamma_i)\rightarrow0$ as $t\rightarrow-\infty$.

Following~\citet{kumar2025cislunar}, the arrival time $t_2$ is defined by the instant at which $D_{\min}(\mathcal{M}(t_2),\Gamma_f)=\epsilon_f$ such that $D_{\min}(\mathcal{M}(t),\Gamma_f)<\epsilon_f$ for all $t>t_2$, and the departure time $t_1$ is defined analogously with respect to $\Gamma_i$ and the tolerance $\epsilon_i$. The operational time-of-flight is then $t_2-t_1$, and therefore includes finite truncations of both asymptotic legs of the heteroclinic trajectory. Since $\mathbf{L}$ and $\mathbf{A}$ are evaluated in the normalized units of the CR3BP, $D_{\min}$ and the associated tolerances are dimensionless. Each tolerance is selected empirically as the level below which $D_{\min}$ decreases monotonically, so that the trajectory remains within $\epsilon_i$ of $\Gamma_i$ for all $t<t_1$ and within $\epsilon_f$ of $\Gamma_f$ for all $t>t_2$. The convergence behavior differs between periodic orbits, so the tolerances are chosen separately for each departure and destination orbit; the adopted values are listed in Table~\ref{tab:13_transfers}. 

Figures~\ref{fig:13strong_21_traj} and~\ref{fig:13weak_21_traj} also show the evolution of $D_{\min}$ along the transfer from the manifold-intersection point toward the destination orbit, with the adopted tolerance indicated. Past this threshold, the transfer trajectory lies operationally close and closely follows the shape of the departure or destination periodic orbit, providing a finite and reproducible termination criterion for an otherwise asymptotic transfer.

\begin{figure}
    \centering

    \subfigure[]{%
        \label{fig:13strong_31}%
        \includegraphics[
            width=0.48\linewidth
        ]{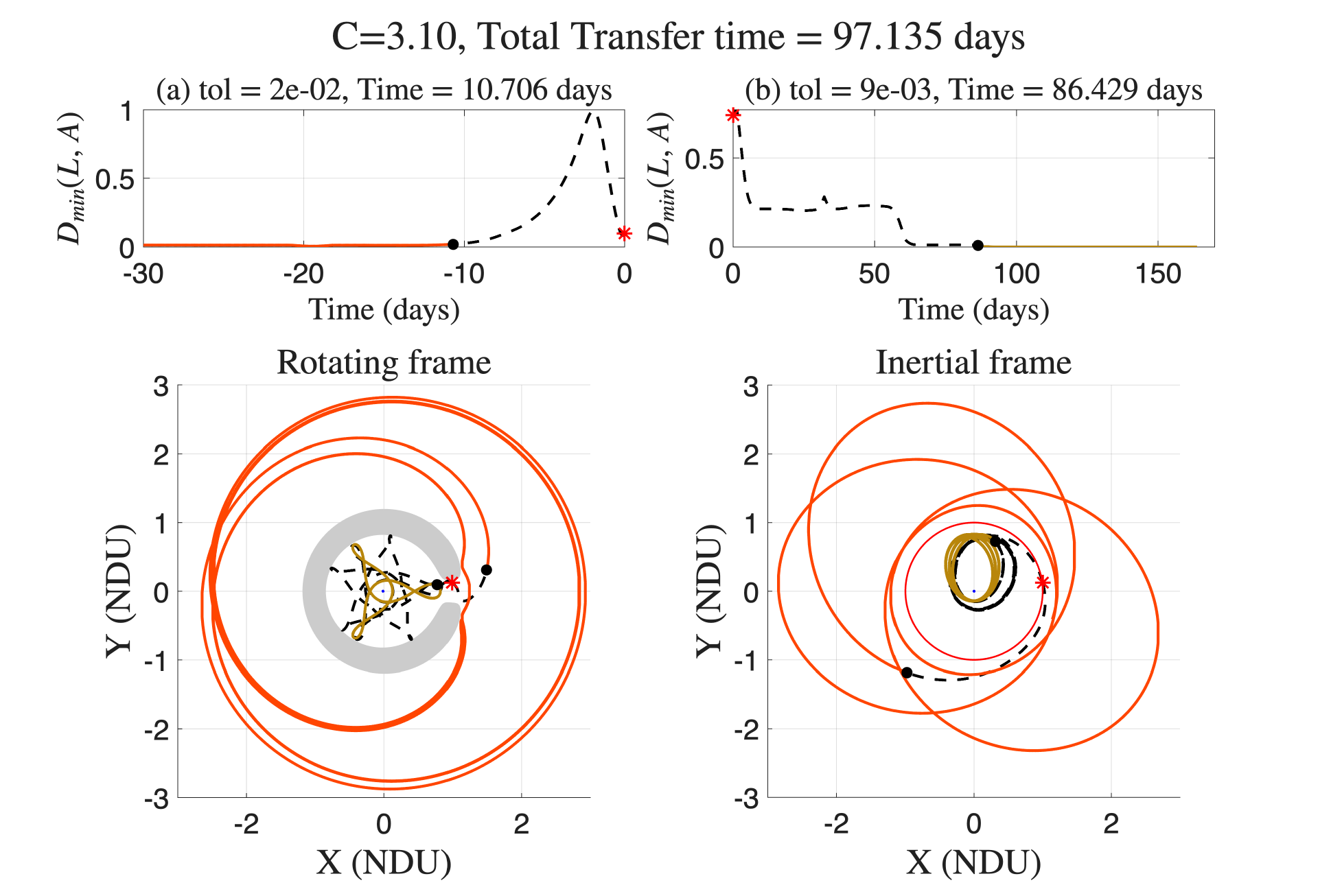}%
    }%
    \hfill
    \subfigure[]{%
        \label{fig:13weak_31}%
        \includegraphics[
            width=0.48\linewidth
        ]{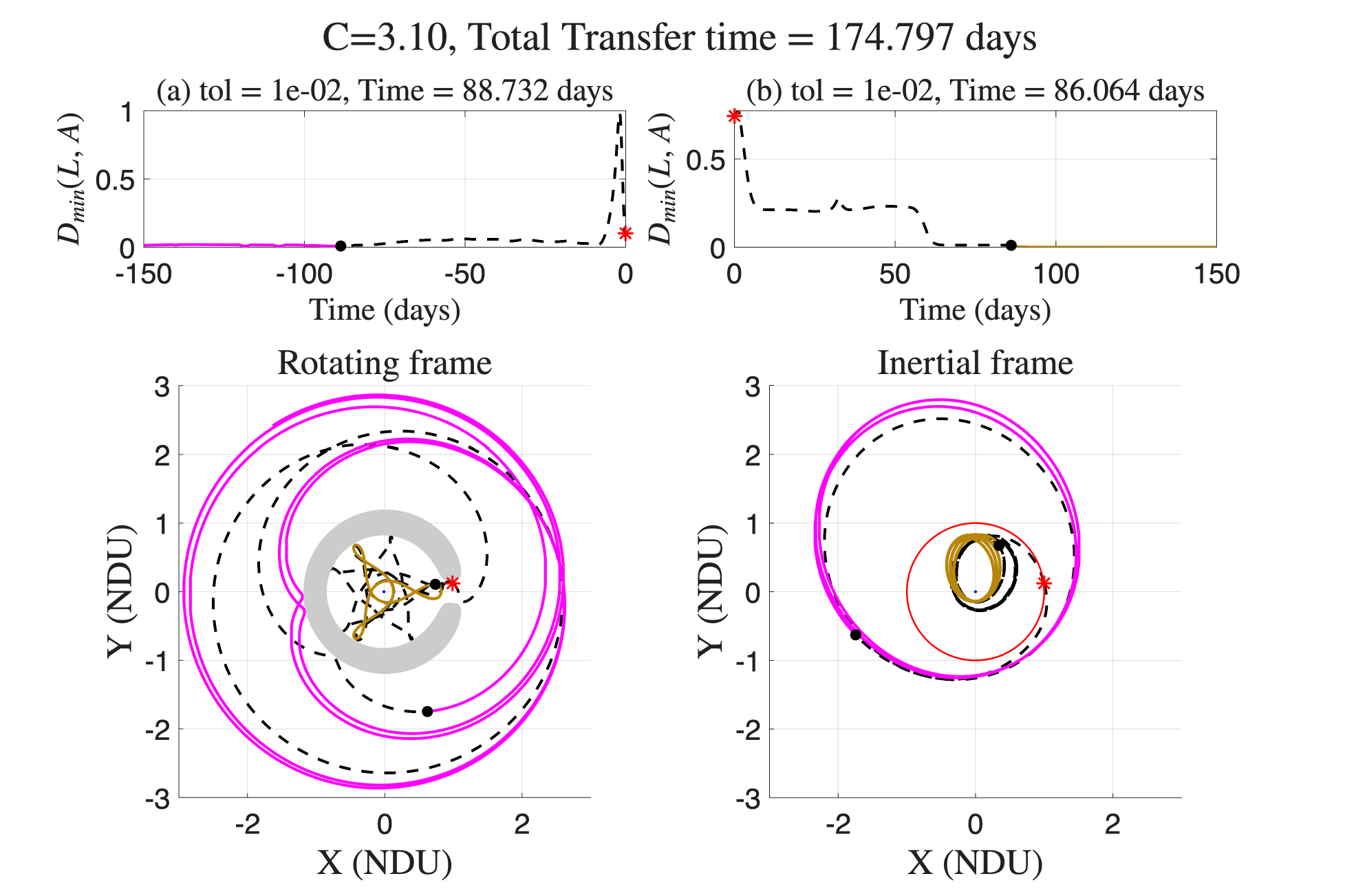}%
    }%

    \caption{
        Heteroclinic transfer trajectories from the exterior $1{:}3$
        resonance to the interior $3{:}1$ resonance at $C=3.10$.
        (a) Transfer from the strongly unstable $1{:}3$ periodic orbit.
        (b) Transfer from the weakly unstable $1{:}3$ periodic orbit.
        The corresponding point-to-set proximity measure is shown for each
        trajectory.
    }
    \label{fig:13_31_C=3.10}
\end{figure}

The operational transfer time from the strongly unstable $1{:}3$ orbit to the interior $2{:}1$ resonance is approximately 9~days, whereas the corresponding transfer from the weakly unstable $1{:}3$ orbit requires approximately 90~days. The latter is considerably longer because the selected manifold segment interacting with the $L_2$ tube lies substantially farther, in propagation time, from the weakly unstable periodic orbit and therefore requires additional revolutions before reaching the gateway geometry near $\varpi=0$ (Fig.~\ref{fig:cut}).

Transfer trajectories are also identified from the strongly and weakly unstable $1{:}3$ periodic orbits to the interior $3{:}1$ resonance, as shown in Fig.~\ref{fig:13_31_C=3.10}. Both transfers are substantially longer than their $1{:}3\rightarrow2{:}1$ counterparts. Before approaching the $3{:}1$ destination orbit, both trajectories undergo a transient interaction with the intermediate $5{:}2$ resonance: in the rotating frame, the trajectory traces approximately one full cycle of the characteristic $5{:}2$ resonant geometry. The weak-family transfer is again the slower of the two for the same geometric reason discussed above. Table~\ref{tab:13_transfers} summarizes the operational times-of-flight and the distance tolerances adopted for the four connections.

\begin{table}
    \centering
    \caption{
        Operational times-of-flight for the $1{:}3\rightarrow2{:}1$ and
        $1{:}3\rightarrow3{:}1$ heteroclinic transfers at $C=3.10$.
        The quantities $\epsilon_i$ and $\epsilon_f$ denote the prescribed
        dimensionless tolerances relative to the departure (exterior) and
        destination (interior) periodic orbits, respectively.
        Times are rounded to the nearest day because they depend on the
        adopted tolerances.
    }
    \label{tab:13_transfers}

    \begin{tabular}{l l r c c}
        \toprule
        Initial orbit &
        Destination orbit &
        Time (days) &
        $\epsilon_i$ &
        $\epsilon_f$
        \\
        \midrule
        $1{:}3$ weak   & $2{:}1$ & 90  & $8\times10^{-3}$ & $2\times10^{-2}$ \\
        $1{:}3$ weak   & $3{:}1$ & 175 & $1\times10^{-2}$ & $1\times10^{-2}$ \\
        $1{:}3$ strong & $2{:}1$ & 9   & $2\times10^{-2}$ & $2\times10^{-2}$ \\
        $1{:}3$ strong & $3{:}1$ & 97  & $2\times10^{-2}$ & $9\times10^{-3}$ \\
        \bottomrule
    \end{tabular}
\end{table}

Exterior-to-interior heteroclinic connections involving the strongly and weakly unstable $1{:}3$ resonant periodic orbits and the interior $2{:}1$ and $3{:}1$ resonances are explored at $C=3.15$ using the same construction. At this Jacobi constant, the apogee-section cut of the $L_2$ stable manifold tube begins within the $1{:}3$ resonance zone and wraps through a smaller portion of the surrounding phase space than at $C=3.10$ (Fig.~\ref{fig:13strong_weak_21_C=3.15}). As $C$ increases further, the lower boundary of the accessible $L_2$ tube cut shifts toward larger semi-major axis, reducing its interaction with the exterior resonant-manifold structures.

The overlap between the $L_2$ unstable and $L_1$ stable tube cuts on the $x=1-\mu$ section is also substantially reduced at $C=3.15$. Within the manifold branches examined, the exterior unstable and interior stable curves approach one another but do not intersect, and hence no heteroclinic connection is identified on the first tube cut. The same search was repeated on the second tube cut, where no $L_1$--$L_2$ overlap region was found.

Accordingly, the present search finds no exterior-to-interior heteroclinic connection at $C=3.15$ within the selected manifold branches and the first and second tube cuts. This result should be interpreted as a restriction on the short-transfer pathways examined here rather than as proof that no heteroclinic connection exists anywhere on the full invariant manifolds at this Jacobi constant.

\section{Comparison with Circumterrestrial Interlopers}
\label{sec:ephem}

The cataloged population sampling the translunar regime remains sparse relative to that of cislunar space (Fig.~\ref{fig:all_zones_TLE}). Of the nine cataloged objects shown in Fig.~\ref{fig:all_zones_TLE}, eight have at least one cataloged state with a semi-major axis beyond $L_2$. Among these, CZ-3B~R/B~43846 is the only object whose available TLE history remains entirely within the translunar regime, and its observational record contains only two usable epochs. The other seven translunar-sampling objects traverse two or more circumterrestrial regimes over their catalog histories, transitioning among the cislunar, co-orbital, and translunar realms. We refer to such objects as \emph{circumterrestrial interlopers}: their dynamical classification changes over finite observational intervals rather than remaining associated with a single orbital regime.

Although Fig.~\ref{fig:all_zones_TLE} places numerous catalog states within the broad $(a,e)$ footprints of the $1{:}2$ and $1{:}3$ resonance zones, the TLE histories of these objects are generally sparse and contain substantial temporal gaps. Moreover, the available TLE-derived states are not synchronized with the apogee section on which the Poincar\'e maps are constructed and therefore cannot by themselves establish resonance occupancy. Spatial multi-body trajectory reconstructions are consequently used to assess whether the planar Earth--Moon CR3BP structures developed in the preceding sections provide a useful dynamical baseline for the observed motion. The comparison is necessarily qualitative: the reconstructed objects possess appreciable inclination, while solar perturbations, lunar eccentricity, and other effects absent from the planar CR3BP can substantially modify their evolution.

Because the available TLE histories are frequently sparse and interrupted by long observational gaps, the complete history of an object is not treated as a single continuous ballistic trajectory. Duplicate epochs are first removed, and the remaining TLE-derived states are partitioned into temporally and dynamically coherent segments. A 180-day gap provides the primary separation criterion, with additional subdivisions introduced when the local sampling cadence or semi-major-axis coherence indicates that neighboring groups of observations should not be joined. A semi-major-axis coherence threshold of $150{,}000$~km is applied, and epochs deviating by more than three median absolute deviations in $a$, $e$, or $i_{\rm ecl}$ are flagged as outliers, although flagged epochs are not necessarily excluded from the subsequent dispersion analysis. Segments containing mutually coherent states are retained as ballistic arcs, whereas isolated observations are retained as singleton states rather than forced into an adjacent arc.

Within each ballistic arc, the available catalog epochs are tested as candidate initial conditions by propagating each state to the other observed epochs in the same arc. All propagations use an Earth--Moon--Sun (EMS) point-mass model in \textsc{rebound}: the Earth, Moon and Sun are initialized from JPL Horizons states at the initial-condition epoch and integrated as mutually interacting point masses, with the spacecraft treated as a massless particle. Integration uses IAS15 with accuracy parameter $10^{-9}$, and orbital elements are output at a 10-min cadence. The reconstructions presented here are taken from the \textsc{rebound} calculations of 27~July~2026. A representative initial condition is selected from the resulting dispersion using a scaled $\ell^1$ score in $(a,e,i_{\rm ecl})$. For candidate $j$,
\begin{equation}
    S_j=\frac{1}{3N_j}\sum_{k\in\mathcal{K}_j}\left(\frac{|a_{jk}-\tilde{a}_k|}{s_a}+\frac{|e_{jk}-\tilde{e}_k|}{s_e}+\frac{|i_{{\rm ecl},jk}-\tilde{i}_{{\rm ecl},k}|}{s_i}\right),
\end{equation}
where the tildes denote the componentwise medians of the surviving propagated ensemble at epoch $t_k$, $\mathcal{K}_j$ is the set of $N_j$ valid comparison epochs (the catalog epochs plus an approximately daily grid spanning the arc), and the fixed scales are $s_a=10^5$~km, $s_e=0.1$ and $s_i=10^\circ$. The selected state is therefore representative of the dispersion ensemble rather than an optimal fit to the observational record. Agreement in $(a,e,i_{\rm ecl})$ does not by itself imply agreement in position and velocity, and the score does not penalize candidates with fewer valid comparison epochs. The selected state is then propagated independently forward and backward in time to reconstruct the surrounding ballistic evolution. Forward propagation extends toward the subsequent observational segment, while backward propagation samples the preceding gap; for the terminal ballistic arc in a catalog history, the propagation may continue for up to three years beyond the final TLE epoch unless terminated earlier by the adopted dynamical-fate criterion (e.g., Earth reentry, lunar impact, or escape). The resulting trajectories are therefore interpreted as \emph{dynamical reconstructions} consistent with individual observational arcs rather than as precision orbit determinations or unique ephemerides across intervals in which the object was unobserved.

Four representative objects are examined through five reconstructed analysis intervals: AIMP-D (Explorer~33; 02258), CZ-3B~R/B~39459, Falcon~9~R/B~40391, and CZ-3B~R/B~43846. Table~\ref{tab:obs_arcs} lists the observational arc and initial-condition epoch from which each reconstruction is initialized, and Table~\ref{tab:ephem_arcs} gives the resulting analysis intervals. The intervals are selected to sample both translunar residence and transitions between cislunar and translunar motion near lunar distance. For each interval, the ecliptic inclination provides a measure of the departure from the planar approximation.

\begin{table}
    \centering
    \caption{
        Observational arcs from which the five reconstructions are initialized,
        in the same order as in Table~\ref{tab:ephem_arcs}. Ballistic arcs
        contain several mutually coherent TLE epochs, whereas singletons are
        isolated TLE epochs. ``Epochs'' is the number of TLE epochs in the arc,
        and the IC epoch is that of the TLE-derived state used as the initial
        condition. The IC epoch may lie outside the analysis interval: the
        Falcon~9~R/B~40391 interval is obtained entirely by backward
        propagation.
    }
    \label{tab:obs_arcs}

    \begin{tabular}{lcccc}
        \toprule
        Object (NORAD) &
        Arc type &
        Epochs &
        Observational interval &
        IC epoch
        \\
        \midrule
        AIMP-D~(Explorer~33)~02258 &
        Ballistic &
        7 &
        25~Nov~1969--12~May~1971 &
        01~Apr~1971
        \\
        CZ-3B~R/B~39459 &
        Ballistic &
        33 &
        22~Oct~2015--20~Jun~2017 &
        08~May~2016
        \\
        CZ-3B~R/B~39459 &
        Singleton &
        1 &
        12~Jul~2017 &
        12~Jul~2017
        \\
        Falcon~9~R/B~40391 &
        Ballistic &
        12 &
        15~Feb~2021--09~Sep~2021 &
        20~Mar~2021
        \\
        CZ-3B~R/B~43846 &
        Singleton &
        1 &
        20~Mar~2022 &
        20~Mar~2022
        \\
        \bottomrule
    \end{tabular}
\end{table}

\begin{table}
    \centering
    \caption{
        Reconstructed analysis intervals used in the CR3BP comparison.
        The listed intervals denote portions of the propagated dynamical
        reconstructions and may therefore extend beyond the TLE epochs used
        to initialize or assess the corresponding observational arc.
        $\bar{i}_{\rm ecl}$ is the mean ecliptic inclination over the
        analysis interval and $\sigma_i$ its standard deviation;
        $\overline{C}$ is the mean Jacobi constant evaluated at the
        reconstructed apogees and $\sigma_C$ its standard deviation.
    }
    \label{tab:ephem_arcs}

    \begin{tabular}{lcccc}
        \toprule
        Object &
        Interval &
        Duration (yr) &
        $\bar{i}_{\rm ecl}\pm\sigma_i$ (deg) &
        $\overline{C}\pm\sigma_C$
        \\
        \midrule
        AIMP-D~(Explorer~33)~02258 &
        06~Feb~1969--07~Dec~1971 &
        2.83 &
        $42.9\pm5.2$ &
        $2.209\pm0.091$
        \\
        CZ-3B~R/B~39459 &
        01~Aug~2014--12~Jul~2017 &
        2.95 &
        $35.1\pm11.2$ &
        $2.163\pm0.119$
        \\
        CZ-3B~R/B~39459 &
        12~Jul~2017--08~Mar~2020 &
        2.66 &
        $38.4\pm3.7$ &
        $2.134\pm0.078$
        \\
        Falcon~9~R/B~40391 &
        04~Jan~2016--04~Jan~2019 &
        3.00 &
        $46.9\pm8.2$ &
        $2.158\pm0.057$
        \\
        CZ-3B~R/B~43846 &
        20~Mar~2022--05~Apr~2024 &
        2.05 &
        $41.5\pm9.7$ &
        $1.864\pm0.155$
        \\
        \bottomrule
    \end{tabular}
\end{table}

\begin{figure}
    \centering

    \subfigure[Explorer~33 (1969--1971)]{%
        \label{fig:ephem_aimpd_oe}%
        \includegraphics[
            width=0.48\linewidth
        ]{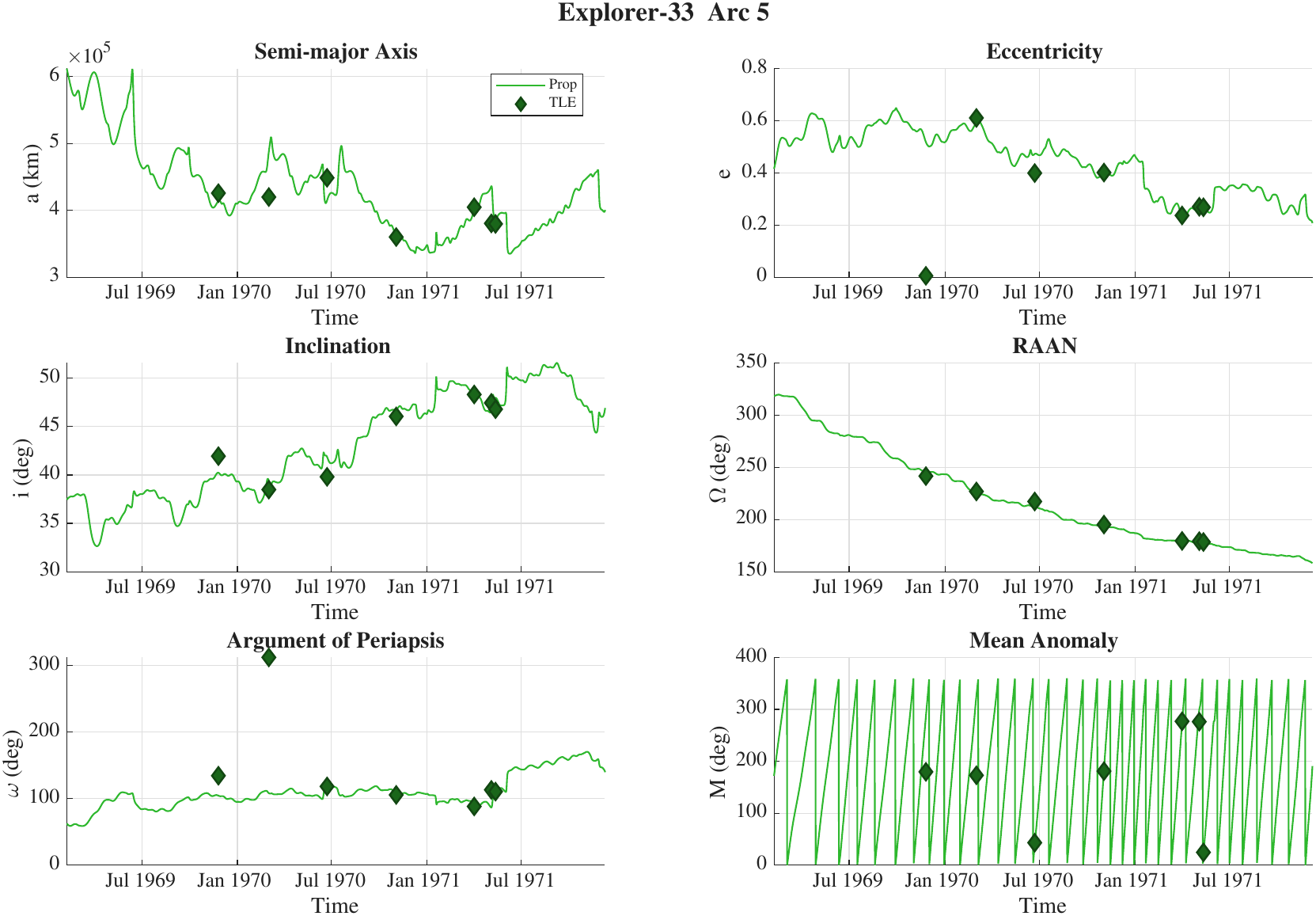}%
    }%
    \hfill
    \subfigure[CZ-3B~R/B~39459 (2014--2017)]{%
        \label{fig:ephem_39459_arc1_oe}%
        \includegraphics[
            width=0.48\linewidth
        ]{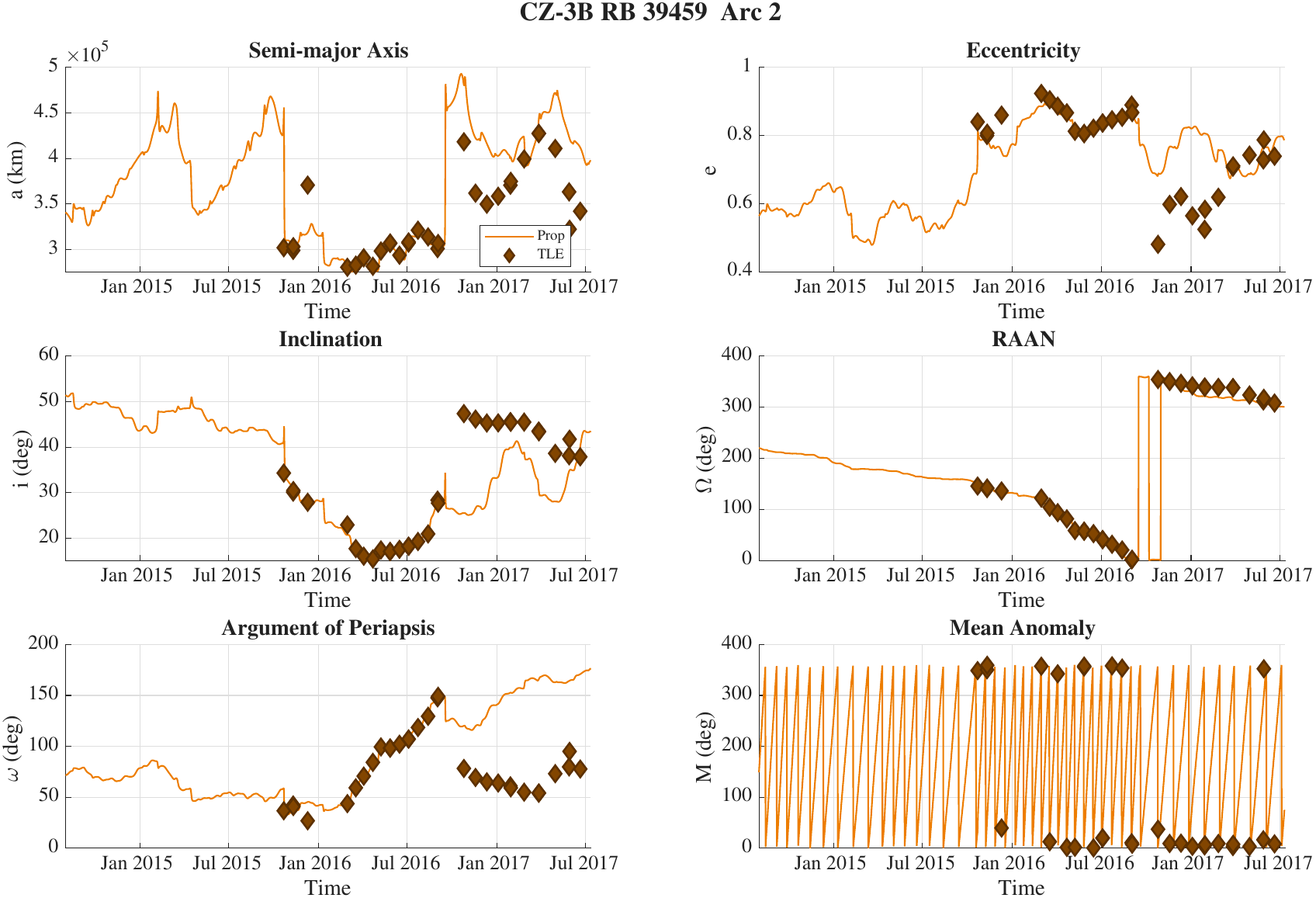}%
    }%

    \vspace{0.5em}

    \subfigure[CZ-3B~R/B~39459 (2017--2020)]{%
        \label{fig:ephem_39459_arc2_oe}%
        \includegraphics[
            width=0.48\linewidth
        ]{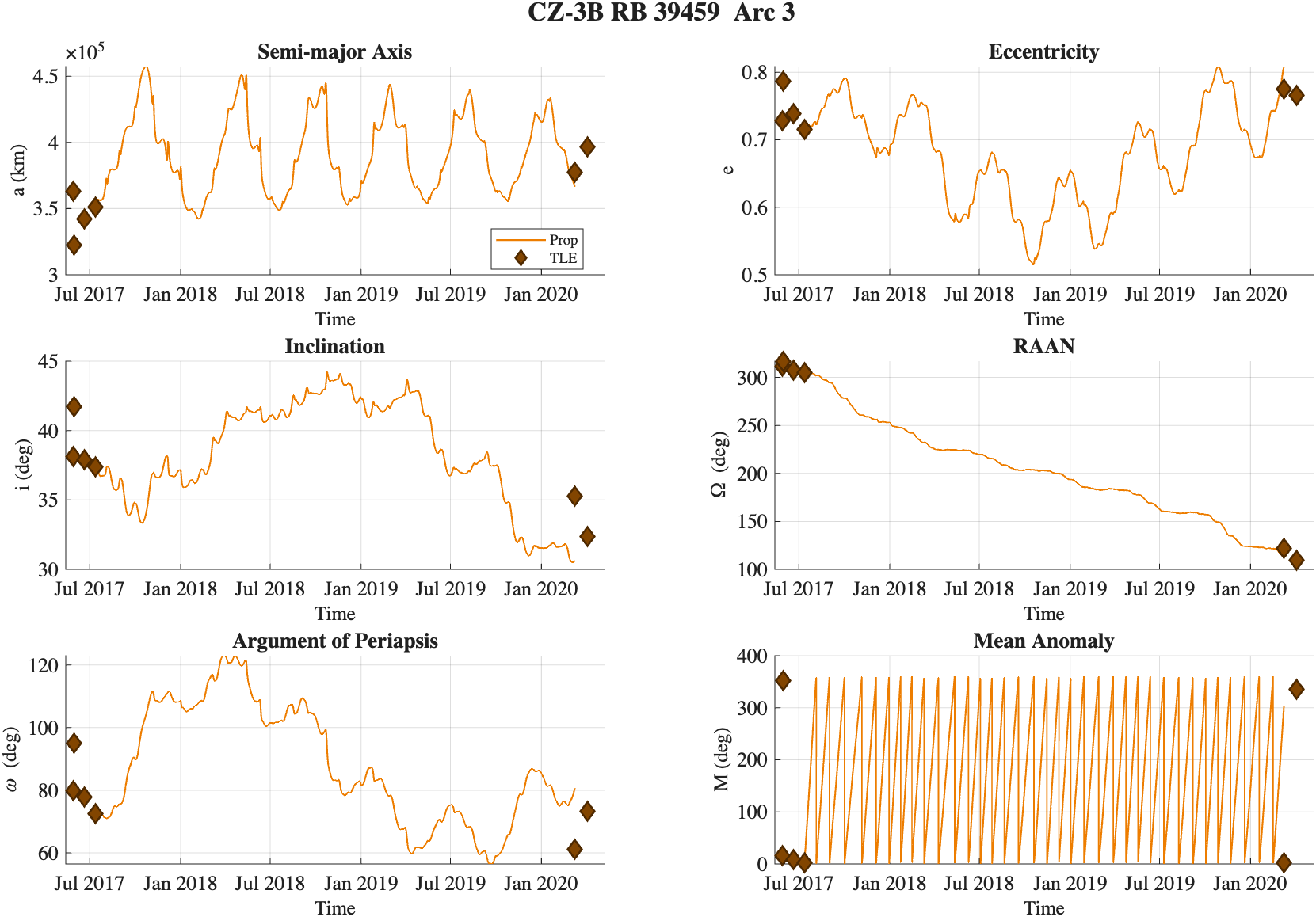}%
    }%
    \hfill
    \subfigure[Falcon~9~R/B~40391 (2016--2019)]{%
        \label{fig:ephem_falcon9_oe}%
        \includegraphics[
            width=0.48\linewidth
        ]{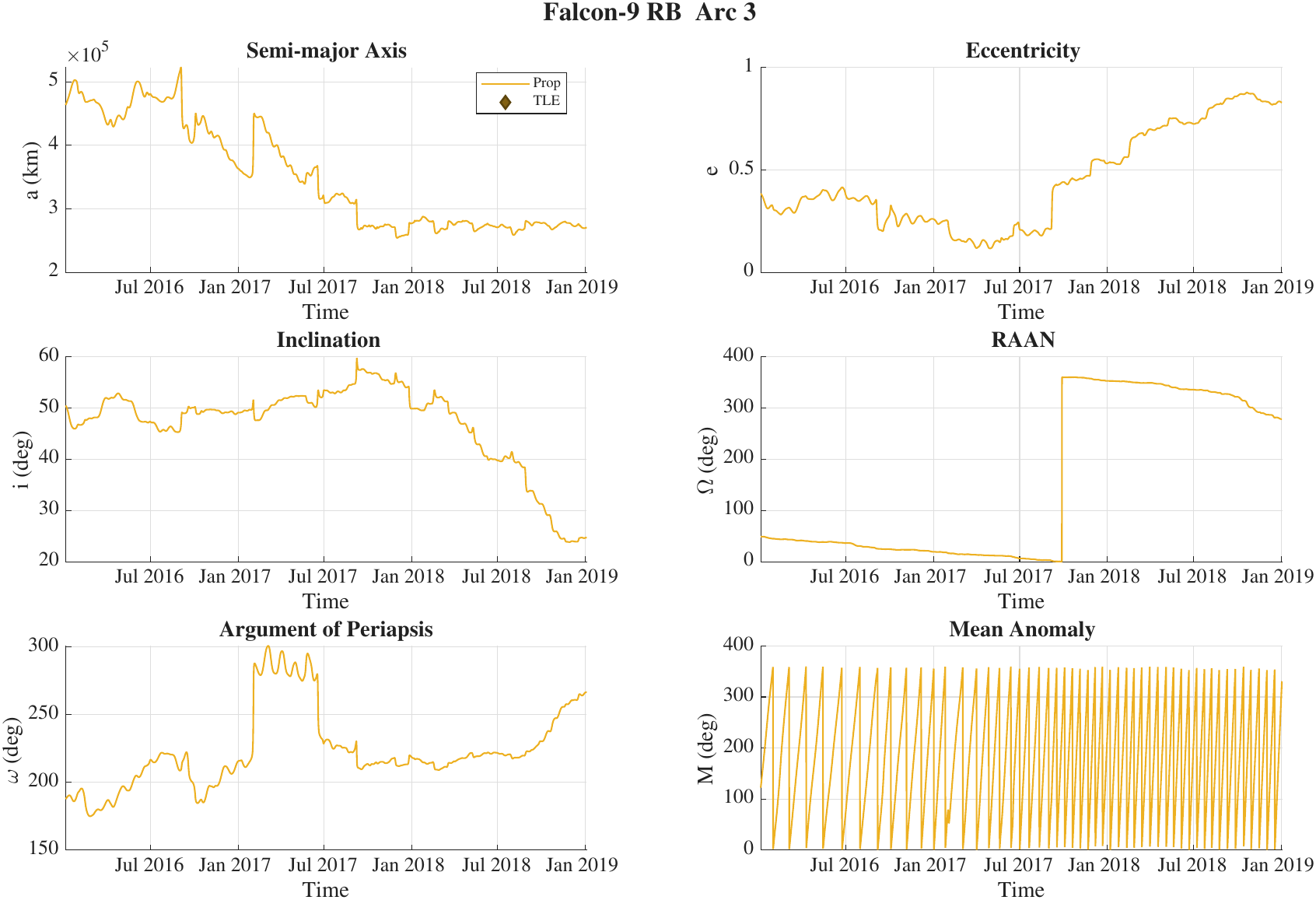}%
    }%

    \vspace{0.5em}

    \subfigure[CZ-3B~R/B~43846 (2022--2024)]{%
        \label{fig:ephem_43846_oe}%
        \includegraphics[
            width=0.48\linewidth
        ]{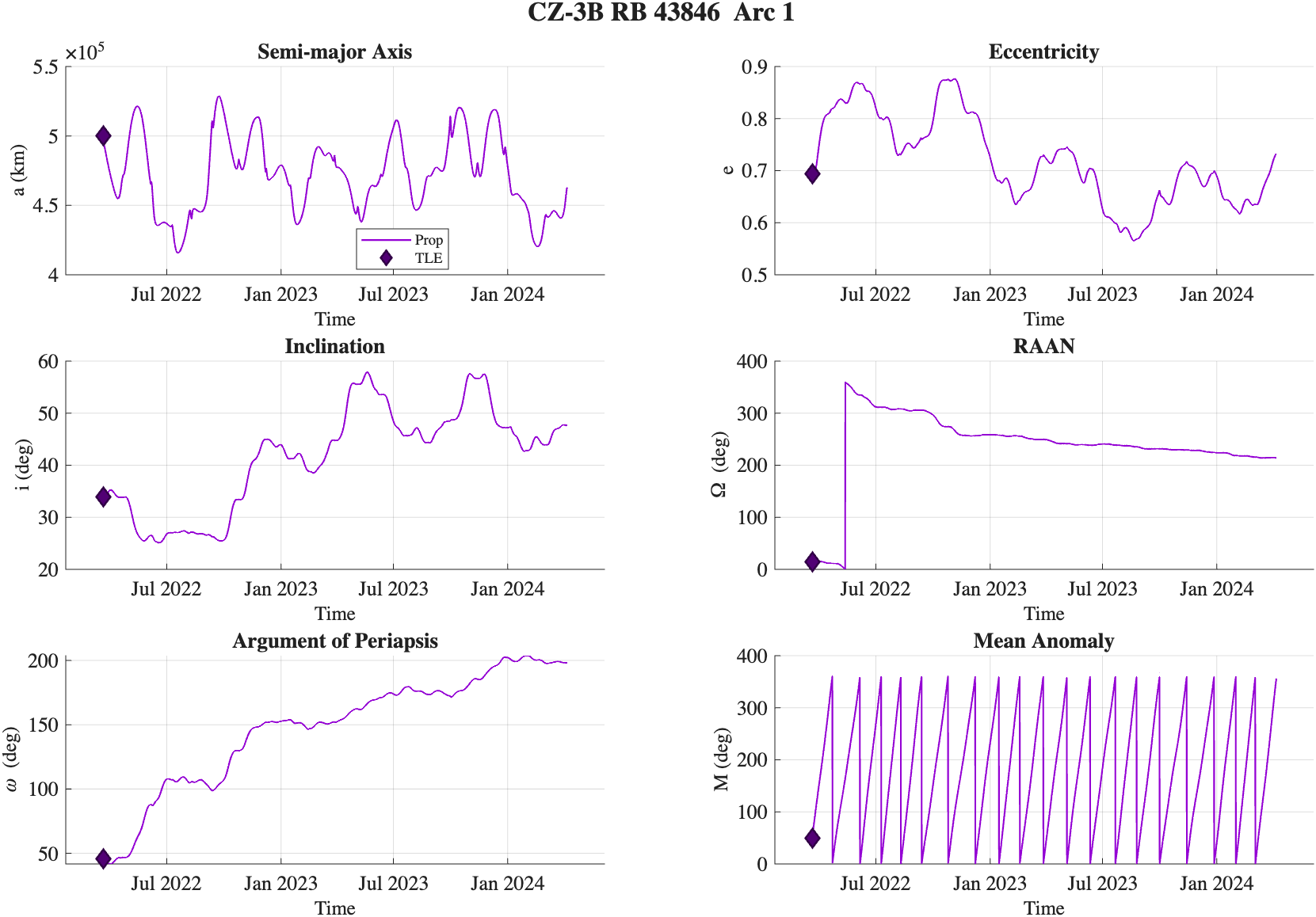}%
    }%

    \caption{
        Orbital-element histories of the five reconstructed analysis
        intervals used in the CR3BP comparison. Curves show the propagated
        dynamical reconstructions initialized from representative
        TLE-derived states, while colored diamonds denote available catalog
        epochs lying within the displayed interval. Portions of a
        reconstructed trajectory without contemporaneous TLE markers
        correspond to propagation through observational gaps or beyond the
        final catalog epoch and should not be interpreted as additional
        observations. The catalog points are geocentric osculating elements computed from SGP4 states at the TLE epochs, not the original TLE mean elements.
        Orbital elements are geocentric osculating elements
        referred to the ecliptic inertial frame; semi-major axis is given in
        km and angular elements in degrees. Each reconstruction is
        initialized at the epoch listed in Table~\ref{tab:obs_arcs}, which
        may lie outside the displayed interval.
    }
    \label{fig:ephem_orbital_elements}
\end{figure}

The reconstruction procedure described above follows the methodology of~\citet{rawatamos2026}. Figure~\ref{fig:ephem_orbital_elements} shows the five retained analysis intervals with the available TLE epochs overlaid. For AIMP-D (1969--1971) and CZ-3B~R/B~39459 (2014--2017), the observational arcs cover roughly half of the displayed intervals (Tables~\ref{tab:obs_arcs} and~\ref{tab:ephem_arcs}), and these are therefore the better constrained cases. The remaining intervals include substantial model-propagated extensions of either isolated observations or sparsely sampled ballistic arcs into observational gaps. These extensions should not be interpreted as recovered observations, but they remain useful as dynamically consistent trajectories anchored to the available catalog states and provide the same basis for the qualitative CR3BP comparisons developed below.

Apogees along each reconstructed trajectory are identified from the geocentric event condition
\begin{equation}
    \boldsymbol{r}\cdot\boldsymbol{v}=0,
\end{equation}
with the selected crossings verified to correspond to local maxima in geocentric distance. The inertial apogee states are transformed to the pulsating Earth--Moon synodic frame following~\citet{rawat2026cislunar} and nondimensionalized using the instantaneous Earth--Moon separation. The Jacobi constant is evaluated from the spatial synodic state at each apogee and averaged over the retained interval to define a representative CR3BP energy level. Although this quantity is not conserved along the reconstructed Earth--Moon--Sun trajectory, its mean value provides the reference energy at which the corresponding planar Poincar\'e map is generated. The synodic apogee states are then converted to geocentric osculating elements and projected onto the $(\varpi,a)$ coordinates used in the preceding sections. In the spatial CR3BP, the synodic longitude of perigee is defined as 
\begin{equation}
    \varpi=\Omega+\omega,
\end{equation}
where $\omega$ is the inertial argument of perigee and $\Omega$ is the synodic angle between the Earth--Moon line and the ascending-node direction. The angle $\varpi$ is not, in general, the azimuth of the eccentricity vector projected onto the lunar orbital plane.

To complement the Poincar\'e-map comparison, selected apogee states from each reconstructed trajectory are propagated forward and backward in the spatial Earth--Moon CR3BP over durations comparable to those listed in Table~\ref{tab:ephem_arcs}, and the resulting apogee crossings are mapped onto the same section. These integrations test whether the reduced model occupies the same resonant or chaotic phase-space region as the higher-fidelity reconstruction, rather than whether the two trajectories remain pointwise close over the full analysis interval. For chaotic arcs in particular, the resulting CR3BP evolution is sensitive to the epoch selected as the initial condition.

Several initial-condition selection criteria are therefore examined using the perturbation decomposition of~\citet{park2024assessment}: epochs of minimum solar perturbation, minimum lunar-pulsation perturbation, and minimum combined perturbation. Denoting the corresponding perturbation vectors by $\boldsymbol{\rho}_S$ and $\boldsymbol{\rho}_P$, these criteria minimize $\lVert\boldsymbol{\rho}_S\rVert$, $\lVert\boldsymbol{\rho}_P\rVert$, and $\lVert\boldsymbol{\rho}_S+\boldsymbol{\rho}_P\rVert$, respectively, along the reconstructed trajectory. 

The performance of each criterion is assessed qualitatively on the apogee Poincar\'e map in $(\varpi,a)$. A criterion is considered to perform best when the resulting CR3BP trajectory passes through the same resonant regions of phase space as the reconstructed trajectory in similar sequence. No single criterion performs best in every case. The minimum-combined-perturbation criterion is adopted for Explorer~33, CZ-3B~R/B~39459 (2017--2020), and CZ-3B~R/B~43846, and the minimum-pulsation criterion for CZ-3B~R/B~39459 (2014--2017) and Falcon~9~R/B~40391. The comparisons  below therefore emphasize the resonant regions occupied by each trajectory, the order in which they are visited, and the resonance transitions reproduced by the CR3BP, rather than detailed quantitative trajectory agreement.

\subsection{Explorer~33~(AIMP-D)~02258}
\label{subsec:explorer33}

\begin{figure}
    \centering

    \subfigure[]{%
        \label{fig:explorer33_xy}%
        \includegraphics[
            width=0.32\linewidth
        ]{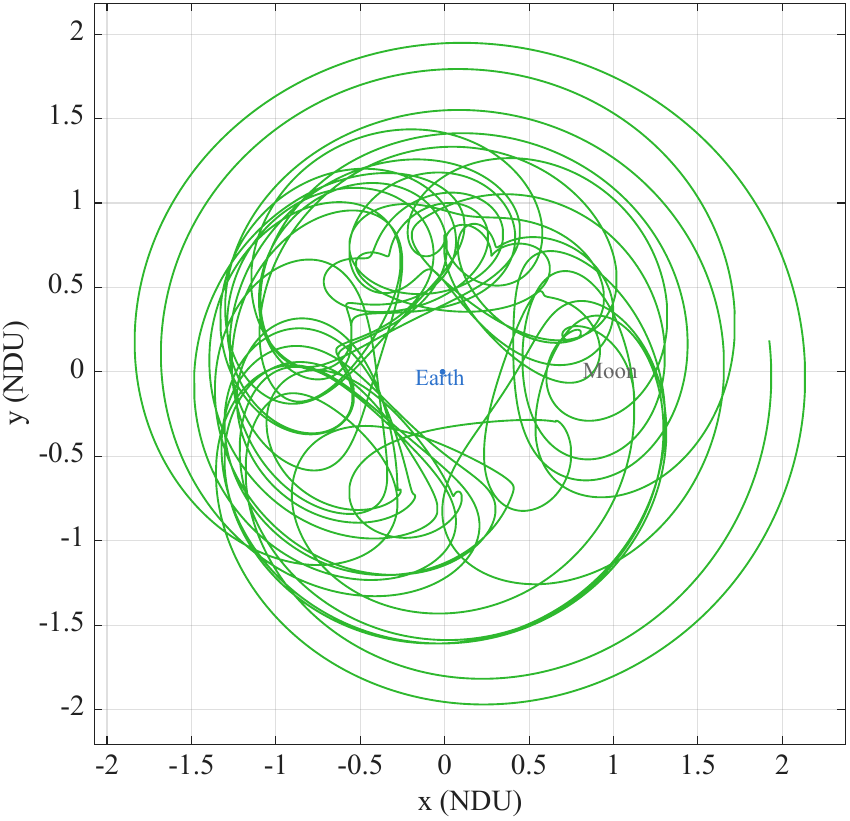}%
    }%
    \hfill
    \subfigure[]{%
        \label{fig:explorer33_map}%
        \includegraphics[
            width=0.65\linewidth
        ]{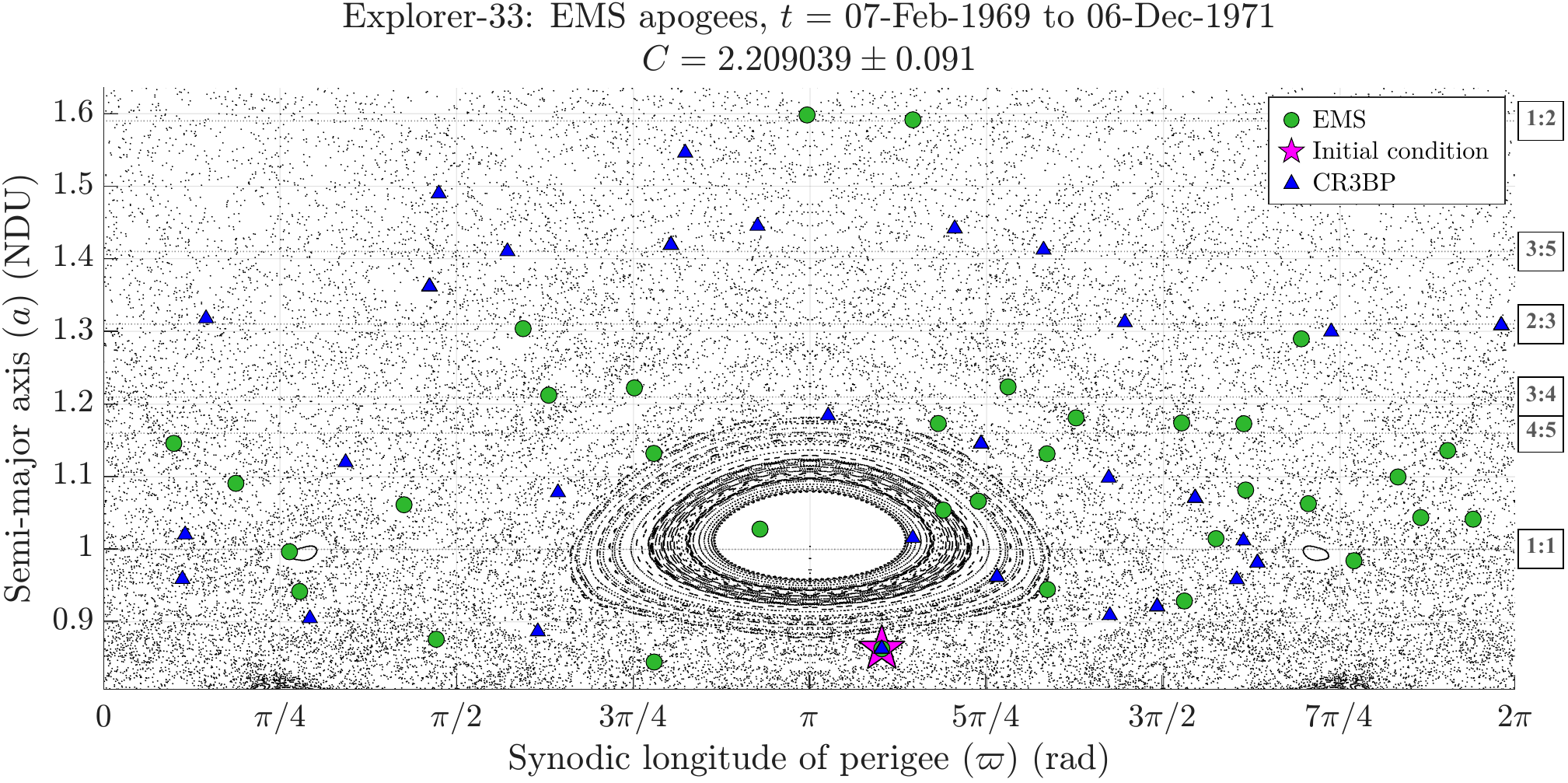}%
    }%

    \caption{
        Explorer~33 (1969--1971).
        (a) Planar projection of the reconstructed trajectory in the Earth--Moon rotating frame (green); the Earth and Moon are shown to scale.
        (b) Apogee Poincar\'e map at $\overline{C}=2.209$ showing the Earth--Moon--Sun (EMS) apogee crossings (circles) together with CR3BP crossings (triangles) generated from the minimum-$\lVert\boldsymbol{\rho}_S+\boldsymbol{\rho}_P\rVert$ initial condition (star).
    }
    \label{fig:explorer33}
\end{figure}

Explorer~33 (AIMP-D~02258) provides a historical example of a circumterrestrial interloper navigating strongly chaotic regions of phase space. Over the 1969--1971 interval, the trajectory spans a broad range of geocentric semi-major axes and evolves from the translunar regime into chaotic co-orbital motion, see Fig.~\ref{fig:explorer33}. It descends from near the exterior $1{:}2$ resonance ($a/a_m = 1.59$) to the region between the $3{:}4$ ($a/a_m = 1.21$) and $2{:}3$ ($a/a_m = 1.31$) resonances, and subsequently samples the asymmetric $1{:}1$ resonant regions---first near $\varpi=\pi/4$, then near $\varpi=7\pi/4$---before ultimately approaching the $\varpi=\pi$ co-orbital configuration, after which the reconstructed trajectory escapes Earth's Hill sphere.

The corresponding CR3BP propagation occupies the same broad chaotic phase-space region, descending from $1{:}2$, although after traversing the co-orbital regime it returns to the translunar domain. The individual apogee crossings and their chronological ordering diverge over the multi-year interval, as expected from perturbations present in the reconstructed Earth--Moon--Sun trajectory but absent from the CR3BP. The agreement is therefore best interpreted as topological rather than trajectory-by-trajectory: suitable CR3BP initial conditions populate broadly the same resonant and chaotic regions as the higher-fidelity model, even though the detailed phase evolution differs.

\subsection{CZ-3B~R/B~39459}
\label{subsec:cz39459}

\begin{figure}
    \centering

    \subfigure[]{%
        \label{fig:cz39459_arc2_xy}%
        \includegraphics[
            width=0.32\linewidth
        ]{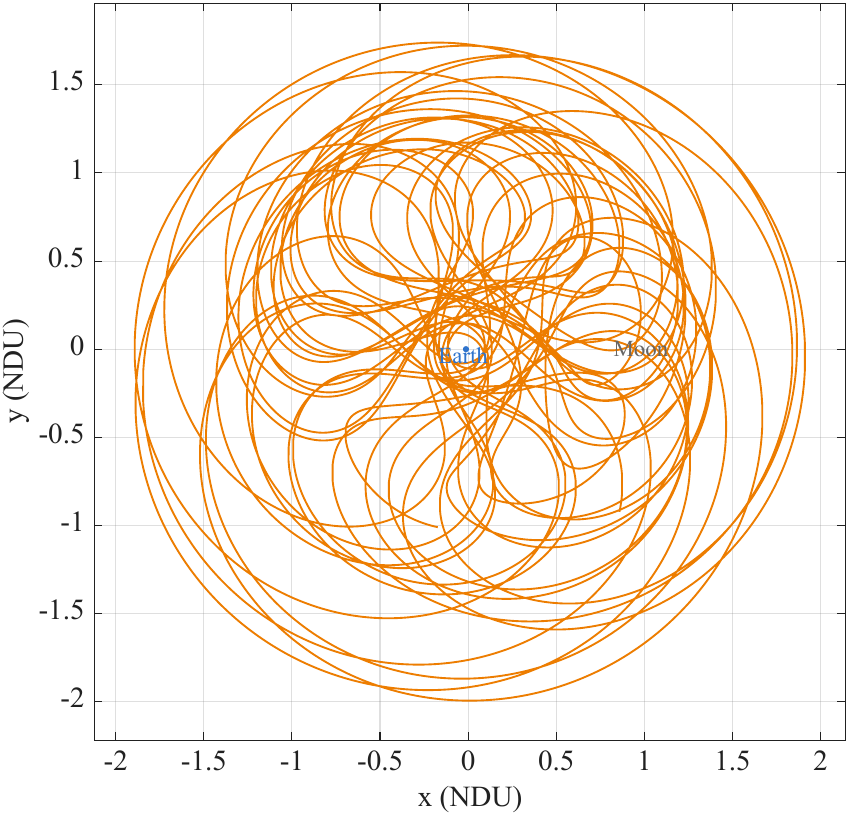}%
    }%
    \hfill
    \subfigure[]{%
        \label{fig:cz39459_arc2_map}%
        \includegraphics[
            width=0.65\linewidth
        ]{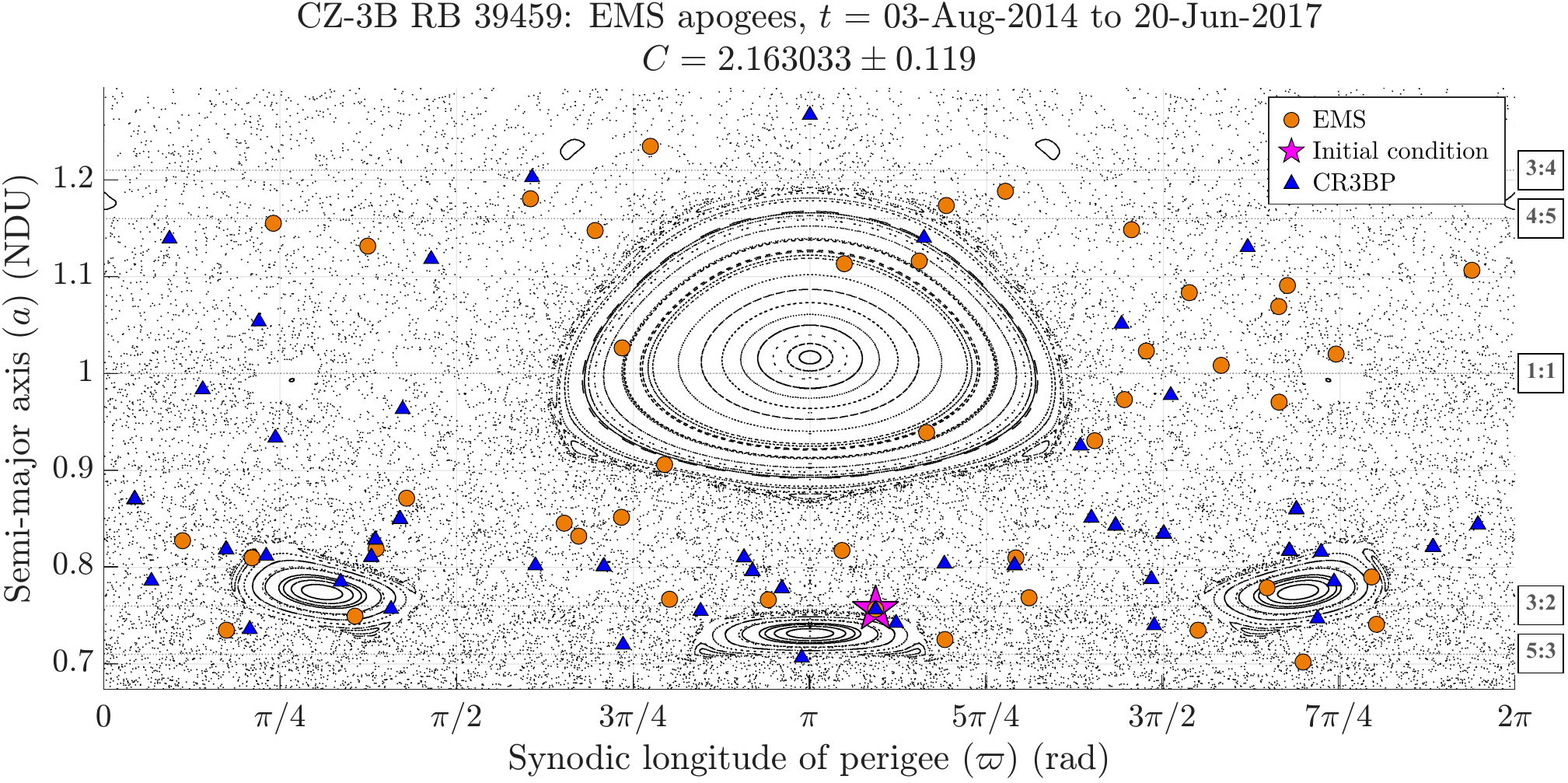}%
    }%

    \caption{
        CZ-3B~R/B~39459 (2014--2017).
        (a) Planar projection of the reconstructed trajectory in the Earth--Moon rotating frame (orange); the Earth and Moon are shown to scale.
        (b) Apogee Poincar\'e map at $\overline{C}=2.163$ showing the EMS apogee crossings (circles) together with CR3BP crossings (triangles) generated from the minimum-pulsation initial condition (star).
    }
    \label{fig:cz39459_arc2}
\end{figure}

\begin{figure}
    \centering

    \subfigure[]{%
        \label{fig:cz39459_arc3_xy}%
        \includegraphics[
            width=0.32\linewidth
        ]{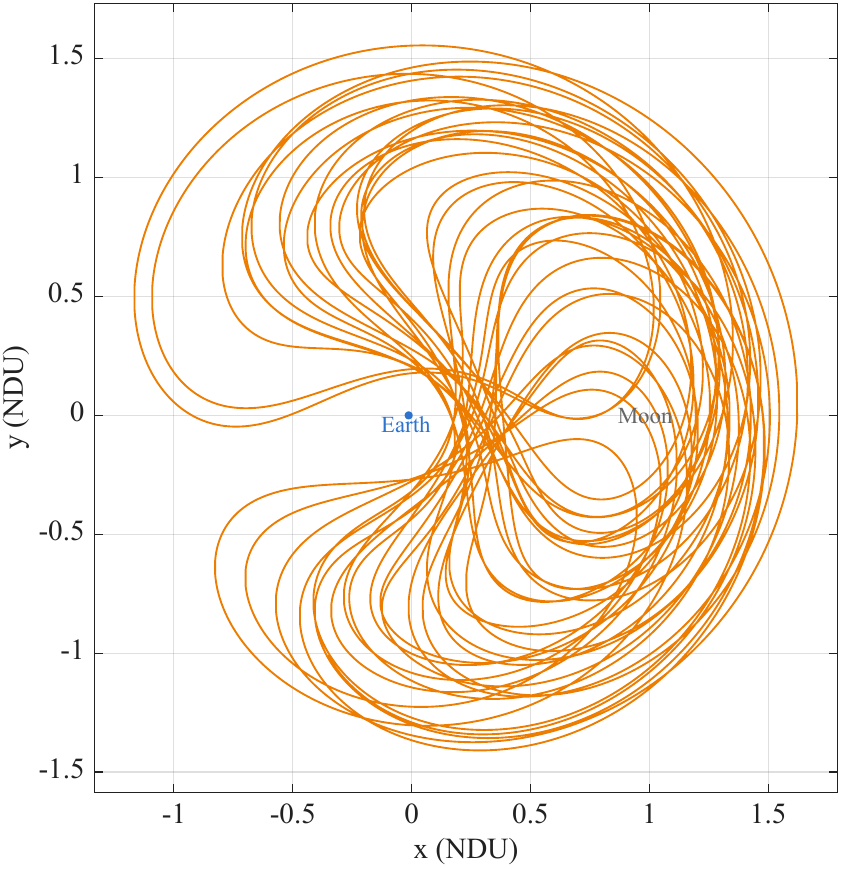}%
    }%
    \hfill
    \subfigure[]{%
        \label{fig:cz39459_arc3_map}%
        \includegraphics[
            width=0.65\linewidth
        ]{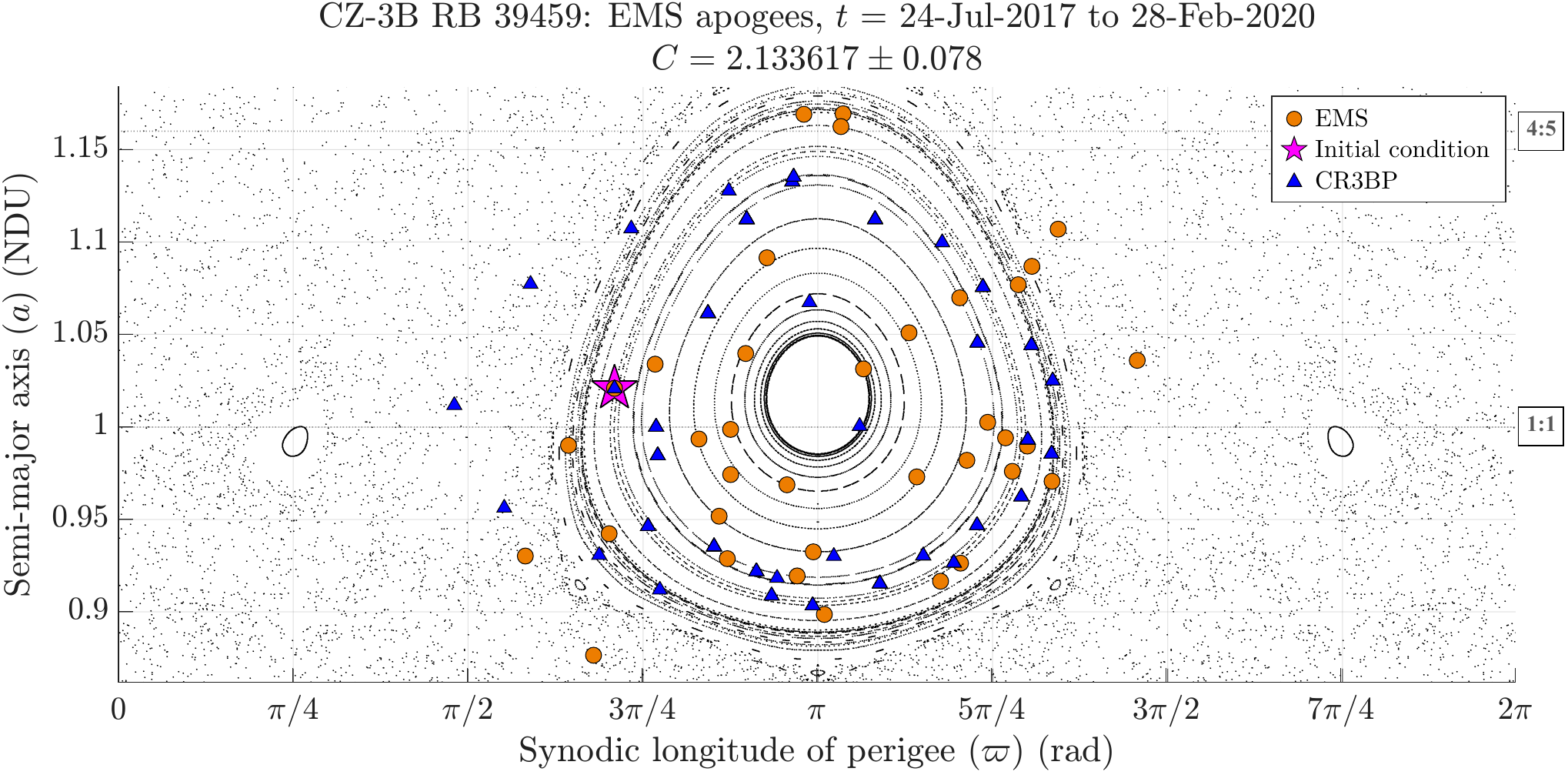}%
    }%

    \caption{
        CZ-3B~R/B~39459 (2017--2020).
        (a) Planar projection of the reconstructed trajectory in the Earth--Moon rotating frame (orange); the Earth and Moon are shown to scale.
        (b) Apogee Poincar\'e map at $\overline{C}=2.134$ showing the EMS apogee crossings (circles) together with CR3BP crossings (triangles) generated from the minimum-$\lVert\boldsymbol{\rho}_S+\boldsymbol{\rho}_P\rVert$ initial condition (star).
    }
    \label{fig:cz39459_arc3}
\end{figure}

CZ-3B~R/B~39459 is particularly informative because its catalog history samples both chaotic transport and stable quasi-periodic motion over distinct reconstructed intervals anchored by different observations. The 2014--2017 (Fig.~\ref{fig:cz39459_arc2}) interval exhibits a broad distribution of apogee crossings. From the chaotic region associated with the $1{:}1$ co-orbital dynamics near $\varpi=\pi$ and $7\pi/4$, the trajectory transitions briefly toward the $3{:}4$ resonance before descending into the $3{:}2$ resonant region, where it remains for several crossings before returning toward the $3{:}4$ resonance. A representative CR3BP propagation similarly transitions from the $\varpi=\pi$ co-orbital region toward the $3{:}4$ resonance, but subsequently descends through the asymmetric $1{:}1$ region near $\varpi=\pi/4$ into the $3{:}2$ resonance and does not return to $3{:}4$. The reduced model therefore reproduces the qualitative character of the chaotic transport and the principal regions of phase space visited, but not the precise sequence or timing of the resonance transitions.

A markedly different behavior is observed over the 2017--2020 interval, see Fig.~\ref{fig:cz39459_arc3}. The reconstructed Earth--Moon--Sun (EMS) apogees remain concentrated near the stable quasi-periodic $1{:}1$ libration region around $\varpi=\pi$, associated with distant retrograde orbit (DRO) dynamics, while CR3BP propagations initialized from different candidate epochs remain quasi-periodically confined to the same neighborhood. The additional EMS perturbations deform the motion without removing the trajectory from this resonant region over the interval examined. The corresponding CR3BP propagation produces a qualitatively similar spread about the stable $1{:}1$ libration region, and the planar resonant island encompasses most of the projected spatial quasi-periodic motion. This agreement supports the planar CR3BP as a useful baseline for identifying the underlying resonant structure, even though it does not reproduce the detailed spatial trajectory.

\subsection{Falcon~9~R/B~40391}
\label{subsec:falcon9}

\begin{figure}
    \centering

    \subfigure[]{%
        \label{fig:falcon9_xy}%
        \includegraphics[
            width=0.32\linewidth
        ]{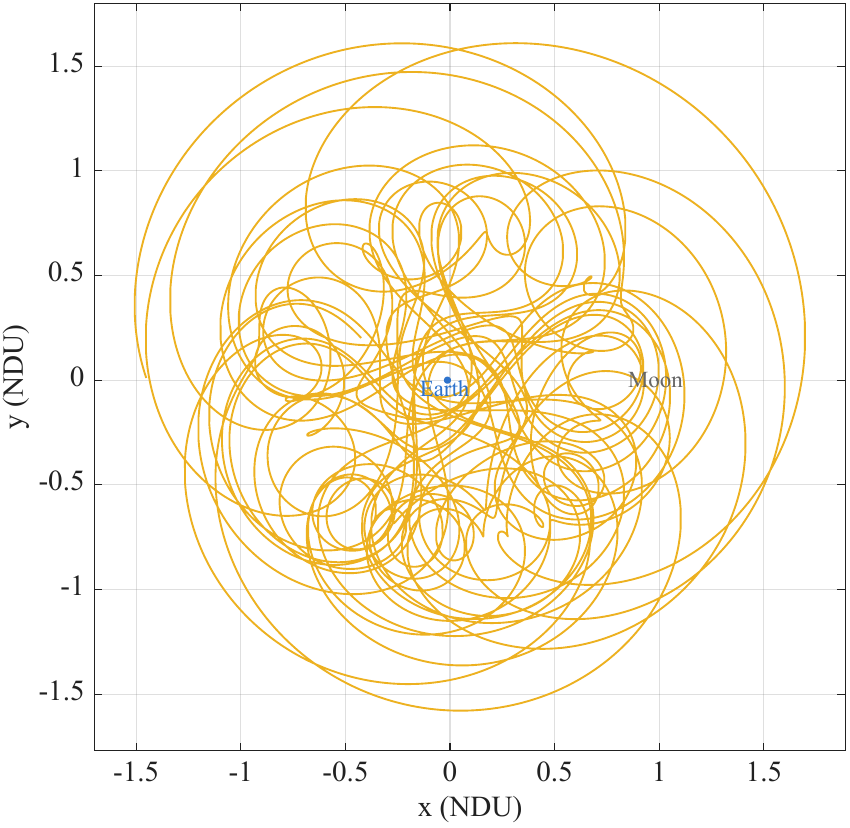}%
    }%
    \hfill
    \subfigure[]{%
        \label{fig:falcon9_map}%
        \includegraphics[
            width=0.65\linewidth
        ]{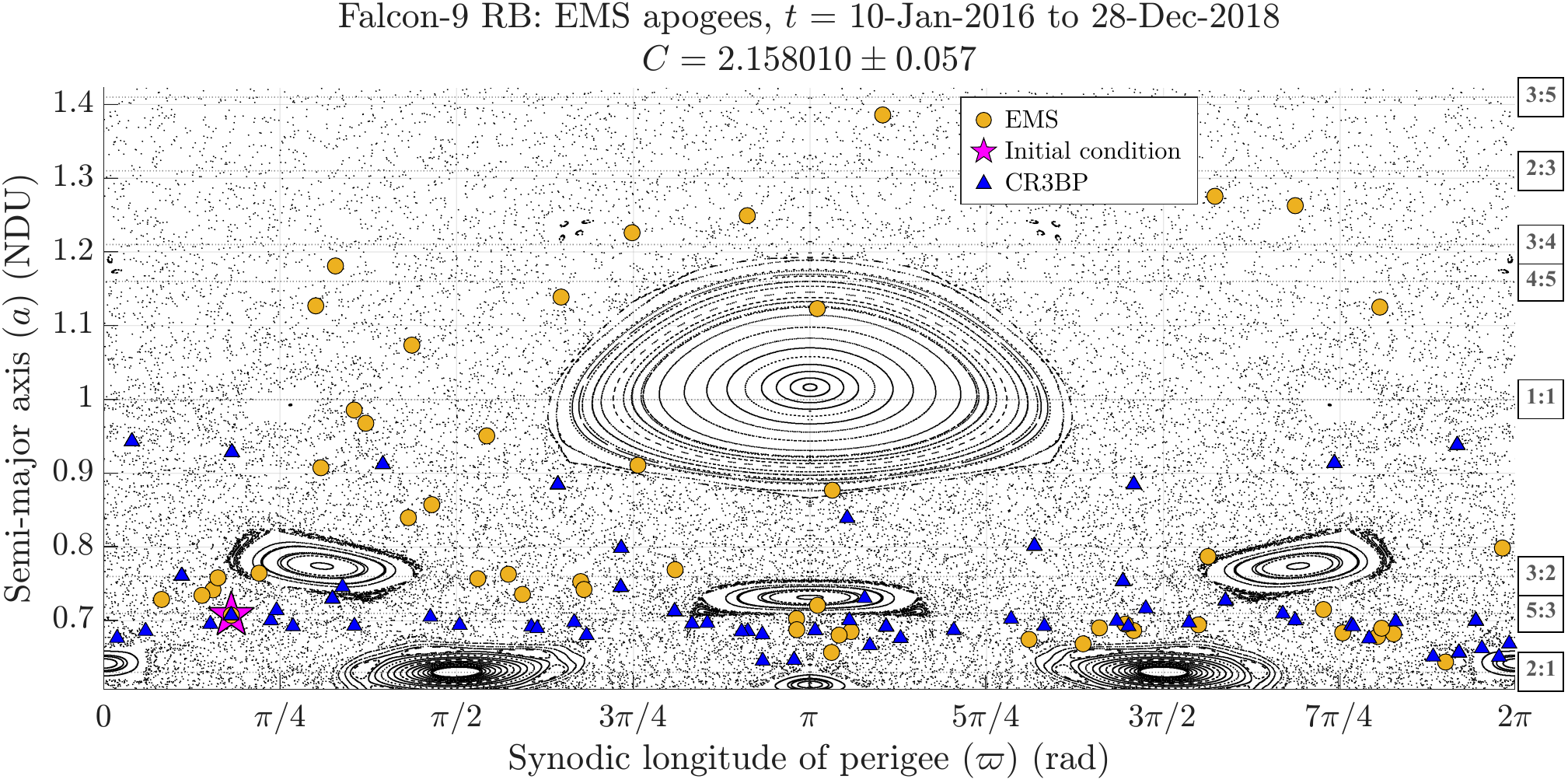}%
    }%

    \caption{
        Falcon~9~R/B~40391 (2016--2019).
        (a) Planar projection of the reconstructed trajectory in the Earth--Moon rotating frame (gold); the Earth and Moon are shown to scale.
        (b) Apogee Poincar\'e map at $\overline{C}=2.158$ showing the EMS apogee crossings (circles) together with CR3BP crossings (triangles) generated from the minimum-pulsation initial condition (star).
    }
    \label{fig:falcon9}
\end{figure}

Falcon~9~R/B~40391 provides another example of a circumterrestrial interloper. The 2016--2019 trajectory is obtained entirely by backward propagation from the representative initial condition of 20~March~2021 (Table~\ref{tab:obs_arcs}) and is therefore a model-based reconstruction rather than an observed history. Over the 2016--2019 interval (Fig.~\ref{fig:falcon9}), the reconstructed trajectory evolves from translunar semi-major axes near the $3{:}4$ MMR toward the asymmetric $1{:}1$ resonant region centered near $\varpi=\pi/4$ and subsequently into the $3{:}2$ MMR in cislunar space, sampling a broad chaotic portion of the apogee map. The corresponding CR3BP propagation reproduces the qualitative chaotic character of the motion after the trajectory enters the cislunar regime, but does not capture the full semi-major-axis excursion exhibited by the EMS reconstruction. This discrepancy suggests that perturbations absent from the CR3BP---including lunar eccentricity and solar gravity---play an important role in the transition across lunar distance. Agreement is therefore assessed through the phase-space regions occupied and the resonant structures sampled, rather than through direct trajectory correspondence over the complete reconstructed interval.

\subsection{CZ-3B~R/B~43846}
\label{subsec:cz43846}

\begin{figure}
    \centering

    \subfigure[]{%
        \label{fig:cz43846_xy}%
        \includegraphics[
            width=0.32\linewidth
        ]{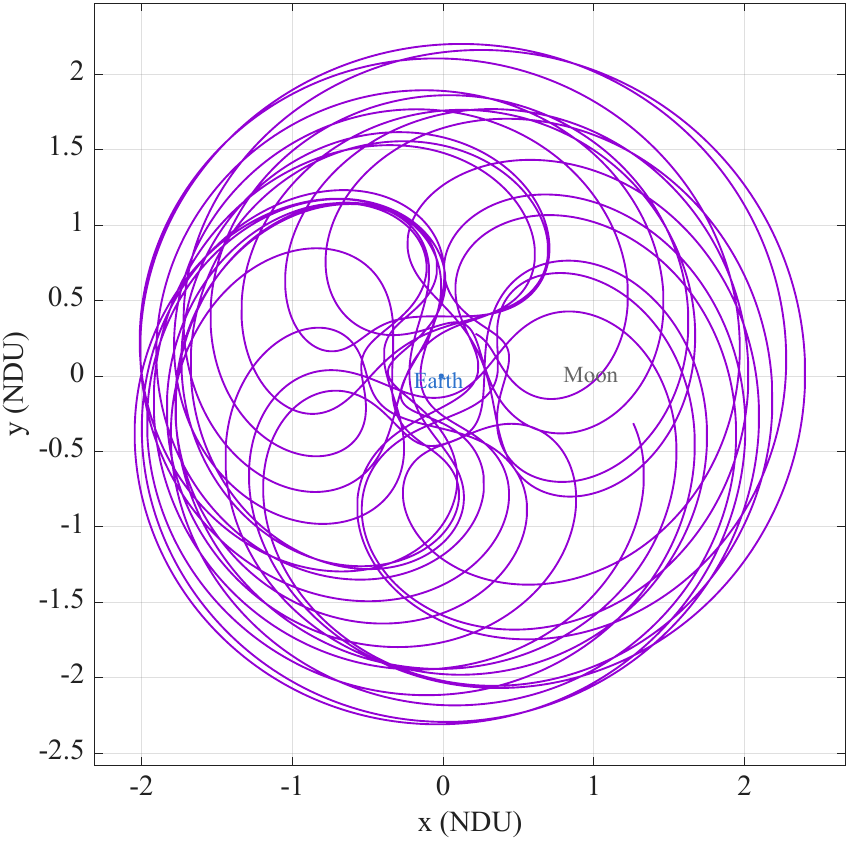}%
    }%
    \hfill
    \subfigure[]{%
        \label{fig:cz43846_map}%
        \includegraphics[
            width=0.65\linewidth
        ]{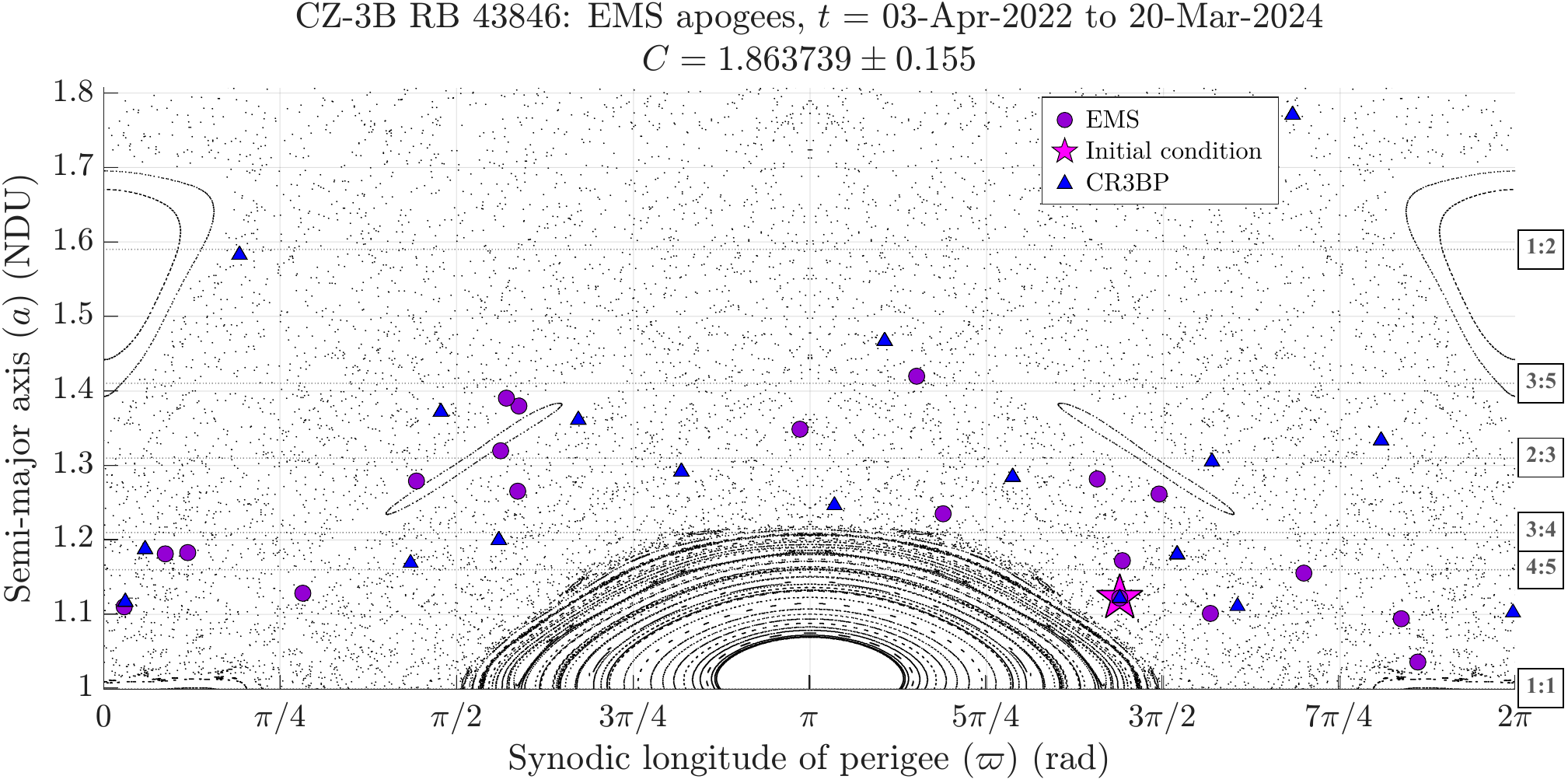}%
    }%

    \caption{
        CZ-3B~R/B~43846 (2022--2024).
        (a) Planar projection of the reconstructed trajectory in the Earth--Moon rotating frame (purple); the Earth and Moon are shown to scale.
        (b) Apogee Poincar\'e map at $\overline{C}=1.864$ showing the EMS apogee crossings (circles) together with CR3BP crossings (triangles) generated from the minimum-$\lVert\boldsymbol{\rho}_S+\boldsymbol{\rho}_P\rVert$ initial condition (star).
    }
    \label{fig:cz43846}
\end{figure}

CZ-3B~R/B~43846 is the only object in the present sample whose reconstructed trajectory remains entirely within the translunar regime, and it possesses an exceptionally sparse TLE record consisting of only two usable epochs. The 2022--2024 trajectory is therefore constrained by isolated catalog observations rather than by a densely sampled ballistic arc and should be interpreted as a model-consistent dynamical reconstruction rather than as a uniquely recovered observational ephemeris.

The reconstructed EMS apogees populate the chaotic region associated with the exterior $2{:}3$ Earth--Moon resonance ($a/a_m=1.31$), see Fig.~\ref{fig:cz43846}. The corresponding CR3BP propagation occupies broadly the same dynamical neighborhood, although toward the end of the integration it transitions toward the $1{:}2$ resonance near $a/a_m=1.59$. The two trajectories therefore do not coincide pointwise, but they exhibit qualitatively similar resonance-mediated chaotic morphology on the planar Poincar\'e map. Despite the limited observational constraint on this interval, the comparison suggests that the Earth--Moon CR3BP retains dynamical relevance for motion lying wholly within the translunar regime.

At greater geocentric distances, however, solar perturbations increasingly reshape the outer circumterrestrial phase space~\citep{rosengren2026primer, rosengren2026translunarIAC}. The reconstructed trajectory considered here remains within a region in which the lunar perturbation is still dynamically significant, allowing the Earth--Moon CR3BP to retain qualitative explanatory value despite the additional perturbations present in the EMS model.

\subsection{Implications for Translunar Modeling}
\label{subsec:ephem_implications}

The comparisons across the four objects indicate that PCR3BP Poincar\'e maps remain useful descriptors of the phase-space structure sampled by EMS trajectories of satellites and rocket bodies with non-negligible inclinations. In each case, the reconstructed EMS apogees occupy recognizable stable islands and chaotic regions associated with specific low-order resonances, while spatial CR3BP propagations broadly reproduce the same phase-space structure. These comparisons support the PCR3BP as a useful leading-order dynamical model even when it does not reproduce the detailed trajectory or chronological sequence of resonance transitions.

Solar gravity and lunar eccentricity can substantially modify the trajectory evolution---determining, for example, whether an object transitions between cislunar and translunar motion or between different resonant regions---and the PCR3BP is therefore not intended as a quantitative propagator for multi-year translunar prediction. As a first step toward assessing persistence, candidate sidereal--synodic resonant orbits from the $1{:}4$ family were continued from the PCR3BP to the bicircular restricted four-body problem (BCR4BP) using a multiple-shooting framework~\citep{rawat2026issfd}. These orbits persist under solar forcing in that model. A systematic analysis of persistence under combined solar and lunar-eccentricity perturbations is left for future work. Additional perturbations, including solar radiation pressure, may introduce further discrepancies, particularly for objects with high area-to-mass ratios. The principal value of the CR3BP framework developed in the preceding sections is instead as an organizing structure: it identifies the relevant resonant and chaotic regions, delineates the invariant-manifold tubes that mediate transport between them, and provides dynamically informed initial conditions for continuation into higher-fidelity models.

\section{Conclusion}
\label{sec:conclusion}

This work provides a systematic characterization of the translunar dynamical environment through three principal contributions. First, the resonance zones of the $1{:}2$, $1{:}3$, and $1{:}4$ exterior lunar MMRs are delineated from the separatrices associated with their strongly and weakly unstable periodic orbits and assembled into a global dynamical map in the $(a,e)$ plane. Collectively, these zones extend from cislunar space through much of the translunar region toward Earth's Hill sphere, with substantial mutual overlap at higher energies (lower Jacobi constants) that provides the phase-space geometry necessary for inter-resonance transport. Second, heteroclinic pathways connecting the exterior $1{:}3$ resonance to the interior $2{:}1$ and $3{:}1$ resonances are identified through their interaction with the $L_1$--$L_2$ Lyapunov-orbit manifold tubes, revealing energy-dependent ballistic routes between the translunar and cislunar regimes; at $C=3.15$, by contrast, no such connection is found within the selected manifold branches and the first two tube cuts. Operational times-of-flight for these asymptotic connections are quantified using a point-to-set proximity measure. Third, dynamical reconstructions of cataloged translunar spacecraft and rocket bodies, including circumterrestrial interlopers that transition between cislunar and translunar motion, are compared with the PCR3BP phase-space structure. Spatial CR3BP propagations qualitatively reproduce the principal resonant and chaotic regions sampled by these trajectories; this regional correspondence does not by itself demonstrate particular resonance transitions in the actual histories of these objects, but it supports the Earth--Moon PCR3BP as a useful baseline model for interpreting translunar dynamics.

Together, these results establish a quantitative dynamical framework for a region of Earth--Moon phase space that remains comparatively underexplored. The resulting resonance architecture exposes natural transport pathways that broaden the design space for lunar missions, cislunar--translunar transfers, and asteroid-retrieval concepts, while providing dynamically informed initial conditions for continuation into higher-fidelity models incorporating solar gravity, lunar eccentricity, and other perturbations. The persistence of these orbits and phase-space structures under solar and other perturbations is not addressed here and is left for future work. More broadly, this work characterizes a dynamical regime likely to become increasingly important as spacecraft operations, infrastructure, and exploration extend progressively beyond cislunar space into the translunar environment.

\section*{Acknowledgments}

A.J. Rosengren and S.D. Ross acknowledge support from the Air Force Office of Scientific Research (AFOSR) under Grant No.~FA9550-24-1-0194.

\begin{appendices}

\section{Poincar\'e Map at $y=0$}

\begin{figure}
    \centering
    \includegraphics[
        width=0.7\linewidth
    ]{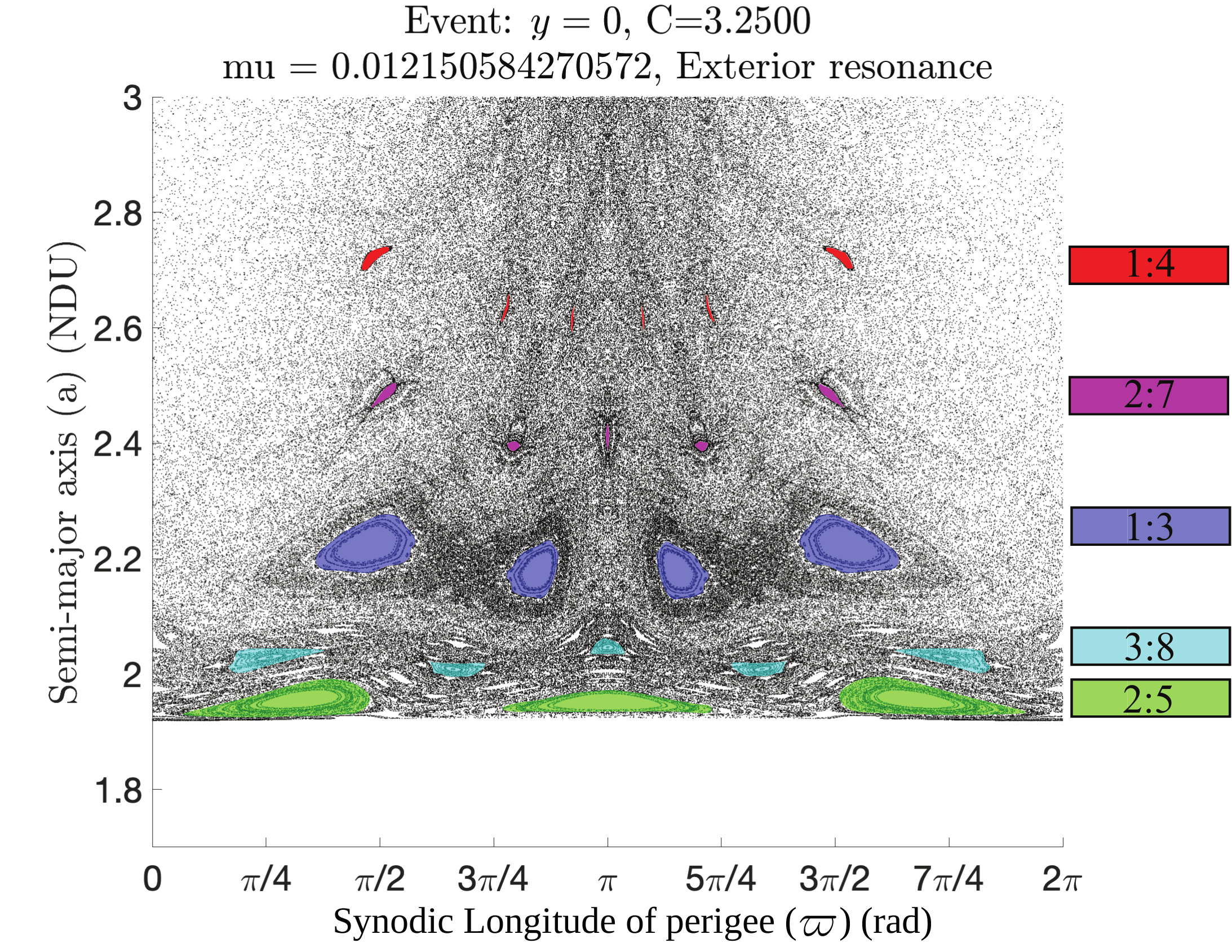}

    \caption{
        Poincar\'e map on the section $y=0$, $\dot{y}<0$, at $C=3.25$, showing the stable exterior $2{:}5$, $3{:}8$, $1{:}3$, $2{:}7$, and $1{:}4$ resonances. On this section and for this crossing direction, each stable periodic orbit produces $|k_m-k|$ islands; the asymmetric $1{:}3$ and $1{:}4$ resonances each contain two such orbits.
    }
    \label{fig:ext_resonance_y=0}
\end{figure}

Poincar\'e maps constructed on the section $y=0$ with $\dot{y}<0$ provide a complementary view of the exterior resonance structure by revealing the order of a resonance more directly than the apogee section. The asymmetric orbits at $C=3.25$ belong to the $1{:}3$ and $1{:}4$ resonances. Each resonance has two asymmetric families, which are mirror images under $\varpi\rightarrow2\pi-\varpi$, and the orbits have periods of $2.99(2\pi)$ and $3.99(2\pi)$~TU, or 82 and 109 days, respectively. On the apogee map, each asymmetric orbit is a period-1 fixed point surrounded by a single island (Fig.~\ref{fig:ext_resonance}). On the $y=0$ section in Fig.~\ref{fig:ext_resonance_y=0}, by contrast, each asymmetric $1{:}3$ orbit is a period-2 point and each asymmetric $1{:}4$ orbit a period-3 point, consistent with the resonance orders $|k_m-k|=2$ and $3$. The two families together therefore produce four and six islands, respectively.

More generally, for a $k{:}k_m$ commensurability each stable periodic orbit in Fig.~\ref{fig:ext_resonance_y=0} produces $|k_m-k|$ islands on the $y=0$ section, while the apogee section provides a more compact representation of the corresponding resonant phase-space structure in orbital-element coordinates. This correspondence is not a general property of the resonance: the number of islands depends on the choice of section and crossing direction. It holds here because the orbits cross $y=0$ with $\dot{y}<0$ once per synodic revolution; recording both crossing directions would double the count, and loops in the rotating frame at higher eccentricity can add further crossings. Using this multiplicity together with the nominal Keplerian commensurability relation in Eq.~\eqref{eq:keplerian_commensurability}, the prominent stable structures in Fig.~\ref{fig:ext_resonance_y=0} are identified as the exterior $2{:}5$, $3{:}8$, $1{:}3$, $2{:}7$, and $1{:}4$ resonances. Although the $y=0$ section is useful for identifying resonance order, the apogee section more clearly exposes the surrounding invariant-manifold geometry and permits the phase-space slice to be expressed entirely in orbital elements. The apogee section is therefore adopted throughout the main analysis.

\section{Energy Manifold in Translunar Space}
\label{subsec:ext_curvature}

The Tisserand relation provides a leading-order approximation to the projection of a constant-Jacobi manifold $\mathcal{M}_C$ into the $(a,e)$ plane. In the interior Earth--Moon region, this approximation closely follows the fixed-$C$ Poincar\'e structure, so that eccentricity at a given energy is primarily determined by semi-major axis (cf.\ Eq.~\ref{eq:tisserand}). In the exterior region, however, the corresponding projection exhibits a pronounced dependence on the apsidal orientation $\varpi$. Consequently, fixed-$C$ Poincar\'e-map points projected into the $(a,e)$ plane possess a finite eccentricity spread at a given semi-major axis and depart from the idealized Tisserand curve. This behavior follows from an exact relation between the Jacobi integral and the geocentric osculating elements, which we now derive.

Let $\mathbf{r}=(x+\mu,\,y,\,z)$ denote the geocentric position of the spacecraft in rotating components, and let $\hat{\mathbf{x}}$ and $\hat{\mathbf{z}}$ be the unit vectors directed from the Earth toward the Moon and along the angular momentum of the primaries, respectively. With the Earth--Moon separation normalized to unity, the geocentric position of the Moon is $\hat{\mathbf{x}}$. The geocentric \emph{inertial} velocity, expressed in rotating components, and the corresponding specific angular momentum are
\begin{equation}
    \mathbf{v}=\dot{\mathbf{r}}+\hat{\mathbf{z}}\times\mathbf{r},
    \qquad
    \mathbf{L}=\mathbf{r}\times\mathbf{v},
\end{equation}
and the geocentric and selenocentric distances are $r_1=\lVert\mathbf{r}\rVert$ and $r_2=\lVert\mathbf{r}-\hat{\mathbf{x}}\rVert$. In normalized units the gravitational parameter of the Earth is $1-\mu$, so the geocentric osculating vis-viva relation reads $v^2=(1-\mu)\left(2/r_1-1/a\right)$. Substituting $\dot{\mathbf{r}}=\mathbf{v}-\hat{\mathbf{z}}\times\mathbf{r}$ into the Jacobi integral (Eq.~\ref{eq:jacobi}, in its spatial form) and using vis-viva, the quadratic centrifugal terms cancel and
\begin{equation}
    \mathcal{C}=\frac{1-\mu}{a}+2L_z+2\mu\left(\frac{1}{r_2}-r_x\right)+\mu^2,
    \label{eq:exactC}
\end{equation}
where $L_z=\mathbf{L}\cdot\hat{\mathbf{z}}$ and $r_x=\mathbf{r}\cdot\hat{\mathbf{x}}=x+\mu$. For an elliptic osculating orbit, $L_z=\sqrt{(1-\mu)a(1-e^2)}\cos i$, with $i$ measured relative to the lunar orbital plane. Equation~\eqref{eq:exactC} is an exact instantaneous identity, even though neither the geocentric Keplerian energy nor the angular momentum is conserved in the restricted problem. The Tisserand approximation (Eq.~\ref{eq:tisserand}) follows from it at leading order in $\mu$. That approximation is not uniform, however: the direct lunar term $2\mu/r_2$ grows without bound near the Moon, and the indirect term $-2\mu r_x$ grows linearly with geocentric distance. At an apogee distance of $3.9$~NDU, close to Earth's Hill radius, the indirect term reaches $2\mu r_1\approx0.095$, several times the spacing $\Delta C=0.02$ of the energy levels used for the global map in Section~\ref{sec:zones_global}.

On the prograde planar apogee section $\Sigma_C$, $r_1=Q=a(1+e)$ and, since the apogee lies opposite the perigee, $r_x=-Q\cos\varpi$. Equation~\eqref{eq:exactC} then becomes
\begin{equation}
    \mathcal{C}(a,e,\varpi)=\frac{1-\mu}{a}+2\sqrt{(1-\mu)a(1-e^2)}
    +2\mu\left[\frac{1}{\sqrt{1+Q^2+2Q\cos\varpi}}+Q\cos\varpi\right]+\mu^2.
    \label{eq:apogeeC}
\end{equation}
At fixed $a$ and $e$, and for $Q=a(1+e)>2$~NDU, the bracketed lunar term is largest at $\varpi=0$, where the perigee points toward the Moon and the apogee away from it, and smallest at $\varpi=\pi$ (for smaller $Q$, the minimum shifts away from $\varpi=\pi$). Under this condition, met by the examples below, the eccentricity that satisfies Eq.~\eqref{eq:apogeeC} at given $a$ and $C$ is largest at $\varpi=0$ and smallest at $\varpi=\pi$. At $C=3.25$, for example, Eq.~\eqref{eq:apogeeC} gives $e=0.197$ at $\varpi=\pi$ and $e=0.344$ at $\varpi=0$ for $a=2.10$~NDU, compared with the Tisserand value $e=0.290$; for $a=2.45$~NDU the corresponding values are $0.348$, $0.465$ and $0.419$. This apsidal dependence is the source of the finite curvature and thickness of the fixed-$C$ projection in the $(a,e)$ plane.

\begin{figure}
    \centering
    \includegraphics[
        width=\linewidth
    ]{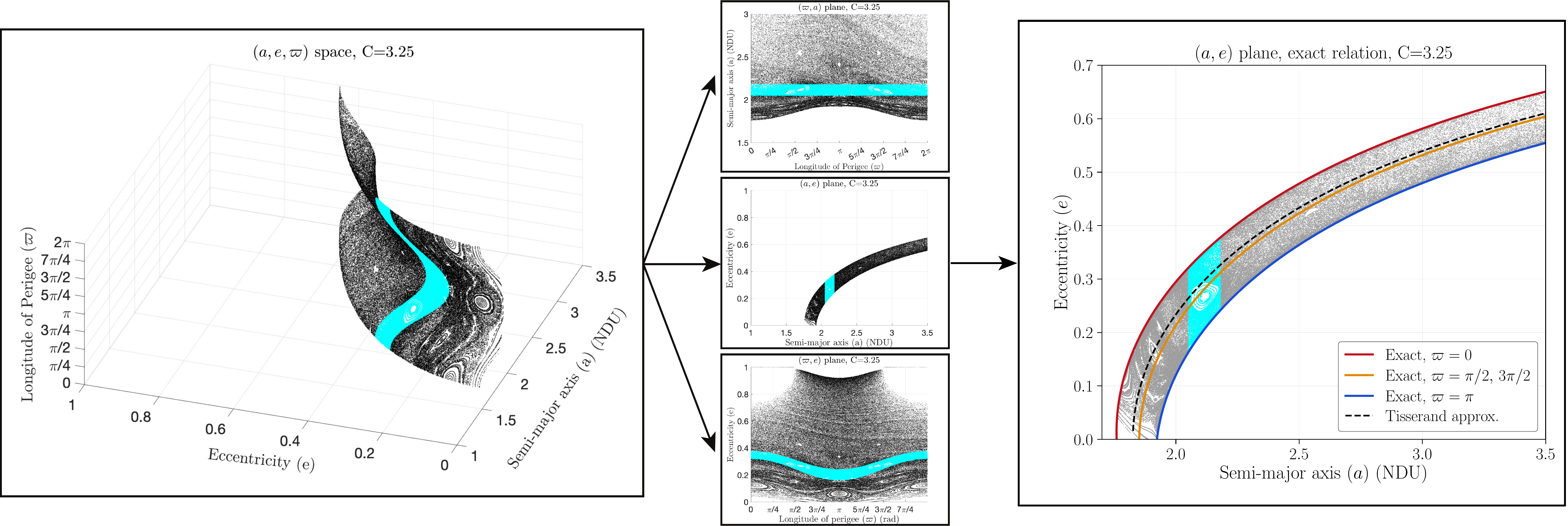}

    \caption{
        Apogee Poincar\'e map at $\ell=\pi$ and $C=3.25$, viewed in $(a,e,\varpi)$ space and projected onto the $(\varpi,a)$, $(a,e)$, and $(\varpi,e)$ planes. Cyan curves identify loci of constant semi-major axis and illustrate the apsidal dependence of the fixed-$C$ energy-manifold projection. The enlarged $(a,e)$ panel compares the map points (gray) with the exact relation of Eq.~\eqref{eq:apogeeC} at fixed $\varpi$ (solid curves) and with the Tisserand approximation of Eq.~\eqref{eq:tisserand} (dashed). The exact curves at $\varpi=0$ and $\varpi=\pi$ bound the projection.
    }
    \label{fig:ext_resonance_curvature}
\end{figure}

Figure~\ref{fig:ext_resonance_curvature} illustrates this geometry at $C=3.25$ by displaying the apogee Poincar\'e map in $(a,e,\varpi)$ space together with its projections onto the $(\varpi,a)$, $(a,e)$, and $(\varpi,e)$ planes. Consistent with Eq.~\eqref{eq:apogeeC}, the eccentricity at fixed semi-major axis reaches its minimum near $\varpi=\pi$ and increases as the apsidal orientation approaches $\varpi=0$ or $2\pi$, producing the finite curvature and thickness visible in the $(a,e)$ projection.

Equation~\eqref{eq:apogeeC} also shows that $(\varpi,a)$ need not be global coordinates on $\Sigma_C$. Away from singular points,
\begin{equation}
    \frac{\partial\mathcal{C}}{\partial e}=-\frac{2e\sqrt{(1-\mu)a}}{\sqrt{1-e^2}}
    +2\mu a\left[\cos\varpi-\frac{Q+\cos\varpi}{\left(1+Q^2+2Q\cos\varpi\right)^{3/2}}\right],
    \label{eq:dCde}
\end{equation}
which can vanish at small eccentricity, so that the implicit relation $\mathcal{C}(a,e,\varpi)=C$ may admit more than one root $e=e_C(a,\varpi)$. For $a=2.08$~NDU and $\varpi=0$, for instance, $\mathcal{C}$ has a local maximum of $3.400733$ at $e=0.0158$, and at $C=3.400554$ both $e=0.0046$ and $e=0.0270$ satisfy the undirected apogee condition. Such multiple roots are confined to nearly circular orbits, for which the apsidal angle itself becomes ill defined as $e\rightarrow0$; a directional crossing condition may also discard one of them. Throughout this work the section is restricted to prograde, bound osculating orbits ($0<e<1$).

For the global resonance-zone maps in Section~\ref{sec:zones_global}, each fixed-$C$ resonance zone is represented by its full semi-major-axis extent over all $\varpi$. This construction is an envelope rather than the actual projection of the zone, which at each $\varpi$ follows Eq.~\eqref{eq:apogeeC}: it intentionally encloses the complete apsidal variation of the separatrix structure and therefore slightly broadens the projected resonance footprint relative to a single apsidal slice, particularly at lower eccentricities.

\end{appendices}

\bibliographystyle{spbasic}
\bibliography{translunar_refs}

\begin{thebibliography}{45}
\providecommand{\natexlab}[1]{#1}
\providecommand{\url}[1]{{#1}}
\providecommand{\urlprefix}{URL }
\expandafter\ifx\csname urlstyle\endcsname\relax
  \providecommand{\doi}[1]{DOI~\discretionary{}{}{}#1}\else
  \providecommand{\doi}{DOI~\discretionary{}{}{}\begingroup
  \urlstyle{rm}\Url}\fi
\providecommand{\eprint}[2][]{\url{#2}}

\bibitem[{Belbruno et~al(2008)Belbruno, Topputo, and
  Gidea}]{belbruno2008resonance}
Belbruno E, Topputo F, Gidea M (2008) Resonance transitions associated to weak
  capture in the restricted three-body problem. Advances in Space Research
  42:1330--1351

\bibitem[{Bonasera and Bosanac(2023)}]{BonaseraBosanac2023}
Bonasera S, Bosanac N (2023) Computing natural transitions between tori near
  resonances in the {Earth--Moon} system. Journal of Guidance, Control, and
  Dynamics 46:443--454

\bibitem[{Boudad(2022)}]{boudad2022trajectory}
Boudad KK (2022) Trajectory design between cislunar space and {Sun--Earth}
  libration points in a four-body model. PhD thesis, Purdue University

\bibitem[{Cui and Wang(2027)}]{cui2026cislunar}
Cui S, Wang Y (2027) Cislunar resonant orbit families. Advances in Space
  Research 79:2456--2482

\bibitem[{Dellnitz et~al(2005)Dellnitz, Junge, Koon, Lekien, Lo, Marsden,
  Padberg, Preis, Ross, and Thiere}]{dellnitz2005transport}
Dellnitz M, Junge O, Koon WS, Lekien F, Lo MW, Marsden JE, Padberg K, Preis R,
  Ross SD, Thiere B (2005) Transport in dynamical astronomy and multibody
  problems. International Journal of Bifurcation and Chaos 15:699--727

\bibitem[{Folkner et~al(2009)Folkner, Williams, and
  Boggs}]{folkner2009planetary}
Folkner WM, Williams JG, Boggs DH (2009) The planetary and lunar ephemeris {DE}
  421. IPN Progress Report 42-178, Jet Propulsion Laboratory

\bibitem[{Grebow(2010)}]{grebow2010trajectory}
Grebow DJ (2010) Trajectory design in the {Earth--Moon} system and lunar south
  pole coverage. PhD thesis, Purdue University

\bibitem[{Greene et~al(1981)Greene, MacKay, Vivaldi, and
  Feigenbaum}]{greene1981universal}
Greene JM, MacKay RS, Vivaldi F, Feigenbaum MJ (1981) Universal behaviour in
  families of area-preserving maps. Physica D: Nonlinear Phenomena 3:468--486

\bibitem[{Guido and Efthymiopoulos(2026)}]{guido2026arches}
Guido AF, Efthymiopoulos C (2026) Arches of chaos, heteroclinic connections of
  first-order {MMRs}, and the chaotic transport of small bodies in the
  {Sun--Jupiter} system. Celestial Mechanics and Dynamical Astronomy 138:32 (19
  pp.)

\bibitem[{Hiraiwa et~al(2024)Hiraiwa, Bando, Nisoli, and
  Sato}]{hiraiwa2024designing}
Hiraiwa N, Bando M, Nisoli I, Sato Y (2024) Designing robust trajectories by
  lobe dynamics in low-dimensional {Hamiltonian} systems. Physical Review
  Research 6:{L022}{046} (5 pp.)

\bibitem[{Hiraiwa et~al(2026)Hiraiwa, Bando, Sato, and
  Hokamoto}]{hiraiwa2026design}
Hiraiwa N, Bando M, Sato Y, Hokamoto S (2026) Design of low-energy transfers in
  cislunar space using sequences of lobe dynamics. Acta Astronautica
  248:139--158

\bibitem[{Koon et~al(2000)Koon, Lo, Marsden, and Ross}]{koon2000heteroclinic}
Koon WS, Lo MW, Marsden JE, Ross SD (2000) Heteroclinic connections between
  periodic orbits and resonance transitions in celestial mechanics. Chaos: An
  Interdisciplinary Journal of Nonlinear Science 10:427--469

\bibitem[{Koon et~al(2001)Koon, Lo, Marsden, and Ross}]{koon2001resonance}
Koon WS, Lo MW, Marsden JE, Ross SD (2001) Resonance and capture of {Jupiter}
  comets. Celestial Mechanics and Dynamical Astronomy 81:27--38

\bibitem[{Koon et~al(2004)Koon, Marsden, Ross, Lo, and
  Scheeres}]{koon2004geometric}
Koon WS, Marsden JE, Ross SD, Lo MW, Scheeres DJ (2004) Geometric mechanics and
  the dynamics of asteroid pairs. Annals of the New York Academy of Sciences
  1017:11--38

\bibitem[{Koon et~al(2022)Koon, Lo, Marsden, and Ross}]{koon2022dynamical}
Koon WS, Lo MW, Marsden JE, Ross SD (2022) Dynamical systems, the three-body
  problem and space mission design. Marsden Books, version 1.3, ISBN
  978-0-615-24095-4

\bibitem[{Kumar(2026)}]{kumar2026multi}
Kumar B (2026) Multi-shooting parameterization methods for invariant manifolds
  and heteroclinics of 2 {DOF} {Hamiltonian} {Poincar{\'e}} maps, with
  applications to celestial resonant dynamics. Journal of Nonlinear Science
  36:57 (38 pp.)

\bibitem[{Kumar and Anderson(2024)}]{kumar2024survey}
Kumar B, Anderson RL (2024) A survey of {Oberon} mean motion resonant unstable
  orbit properties and connections for {Uranian} tours. In: AAS/AIAA
  Astrodynamics Specialist Conference, Broomfield, CO, paper AAS 24-288

\bibitem[{Kumar and Moreno(2025)}]{kumar2025networks}
Kumar B, Moreno A (2025) Networks of periodic orbits in the {Earth--Moon}
  system through a regularized and symplectic lens. In: AAS/AIAA Astrodynamics
  Specialist Conference, Boston, MA, paper AAS 25-677

\bibitem[{Kumar et~al(2026)Kumar, Rawat, Rosengren, and
  Ross}]{kumar2025cislunar}
Kumar B, Rawat A, Rosengren AJ, Ross SD (2026) Cislunar resonant transport and
  heteroclinic pathways: {From} 3:1 to 2:1 to {L1}. Advances in Space Research
  77:3815--3843

\bibitem[{Lan and Malhotra(2019)}]{lan2019neptune}
Lan L, Malhotra R (2019) {Neptune's} resonances in the scattered disk.
  Celestial Mechanics and Dynamical Astronomy 131:39 (26 pp.)

\bibitem[{Lei and Xu(2018)}]{lei2018resonance}
Lei H, Xu B (2018) Resonance transition periodic orbits in the circular
  restricted three-body problem. Astrophysics and Space Science 363:70 (11 pp.)

\bibitem[{Malhotra and Chen(2023)}]{malhotra2023non}
Malhotra R, Chen Z (2023) Non-perturbative investigation of low-eccentricity
  exterior mean motion resonances. Monthly Notices of the Royal Astronomical
  Society 521:1253--1263

\bibitem[{Meiss(1992)}]{Meiss1992}
Meiss JD (1992) Symplectic maps, variational principles, and transport. Reviews
  of Modern Physics 64:795--848

\bibitem[{Meiss(2015)}]{meiss2015thirty}
Meiss JD (2015) Thirty years of turnstiles and transport. Chaos: An
  Interdisciplinary Journal of Nonlinear Science 25:{097}{602} (16 pp.)

\bibitem[{Naik et~al(2017)Naik, Lekien, and Ross}]{naik2017computational}
Naik S, Lekien F, Ross SD (2017) Computational method for phase space transport
  with applications to lobe dynamics and rate of escape. Regular and Chaotic
  Dynamics 22:272--297

\bibitem[{Pan and Hou(2022)}]{pan2022resonant}
Pan S, Hou XY (2022) Resonant families of periodic orbits in the restricted
  three-body problem. Research in Astronomy and Astrophysics 22:{072}{002} (18
  pp.)

\bibitem[{Park and Howell(2024)}]{park2024assessment}
Park B, Howell KC (2024) Assessment of dynamical models for transitioning from
  the circular restricted three-body problem to an ephemeris model with
  applications. Celestial Mechanics and Dynamical Astronomy 136:6 (39 pp.)

\bibitem[{Parker and Anderson(2014)}]{parker2014low}
Parker JS, Anderson RL (2014) Low-energy lunar trajectory design. Wiley,
  Hoboken

\bibitem[{Rawat et~al(2025)Rawat, Kumar, Rosengren, and
  Ross}]{rawat2025regions}
Rawat A, Kumar B, Rosengren AJ, Ross SD (2025) Regions of influence of exterior
  mean-motion resonances in the {Earth--Moon} system: {Bifurcations},
  separatrices, and heteroclinic pathways. In: AAS/AIAA Astrodynamics
  Specialist Conference, Boston, MA, paper AAS 25-569

\bibitem[{Rawat et~al(2026{\natexlab{a}})Rawat, Kumar, Rosengren, and
  Ross}]{rawat2026cislunar}
Rawat A, Kumar B, Rosengren AJ, Ross SD (2026{\natexlab{a}}) Cislunar
  mean-motion resonances: {Definitions}, widths, and comparisons with resonant
  satellites. Journal of Guidance, Control, and Dynamics 49:1068--1082

\bibitem[{Rawat et~al(2026{\natexlab{b}})Rawat, Kumar, Rosengren, and
  Ross}]{rawat2026issfd}
Rawat A, Kumar B, Rosengren AJ, Ross SD (2026{\natexlab{b}}) Lunar exterior
  mean-motion resonances. In: 30th International Symposium on Space Flight
  Dynamics (ISSFD), Toulouse, France

\bibitem[{Rawat et~al(2026{\natexlab{c}})Rawat, Rosengren, Ross, and
  Kumar}]{rawatamos2026}
Rawat A, Rosengren AJ, Ross SD, Kumar B (2026{\natexlab{c}}) From cislunar to
  translunar: {A} spatiography for space domain awareness. In: Advanced Maui
  Optical and Space Surveillance Technologies Conference (AMOS), Maui, HI,
  paper 26267

\bibitem[{Rimmer(1978)}]{rimmer1978symmetry}
Rimmer R (1978) Symmetry and bifurcation of fixed points of area-preserving
  maps. Journal of Differential Equations 29:329--344

\bibitem[{Rom-Kedar and Wiggins(1990)}]{romkedar1990transport}
Rom-Kedar V, Wiggins S (1990) Transport in two-dimensional maps. Archive for
  Rational Mechanics and Analysis 109:239--298

\bibitem[{Rosengren et~al(2026{\natexlab{a}})Rosengren, Rawat, Kumar, and
  Ross}]{rosengren2026translunarIAC}
Rosengren AJ, Rawat A, Kumar B, Ross SD (2026{\natexlab{a}}) The astrodynamics
  of translunar space: {Lunisolar} resonant structure beyond the {Moon}. In:
  77th International Astronautical Congress (IAC), Antalya, T{\"u}rkiye, paper
  IAC-26-C1,8,1,x116975

\bibitem[{Rosengren et~al(2026{\natexlab{b}})Rosengren, Rawat, Kumar, and
  Ross}]{rosengren2026primer}
Rosengren AJ, Rawat A, Kumar B, Ross SD (2026{\natexlab{b}}) The astrodynamics
  primer on cislunar and translunar space, arXiv:2606.26367

\bibitem[{Ross(2003)}]{ross2003trade}
Ross SD (2003) Trade-off between fuel and time optimization. In: New Trends in
  Astrodynamics and Applications, College Park, MD

\bibitem[{Ross and Scheeres(2007)}]{RoSc2007}
Ross SD, Scheeres DJ (2007) Multiple gravity assists, capture, and escape in
  the restricted three-body problem. SIAM Journal on Applied Dynamical Systems
  6:576--596

\bibitem[{Ross and Tallapragada(2012)}]{ross2012detecting}
Ross SD, Tallapragada P (2012) Detecting and exploiting chaotic transport in
  mechanical systems. In: Banerjee S, Rondoni L, Mitra M (eds) Applications of
  Chaos and Nonlinear Dynamics in Science and Engineering, Vol. 2,
  Springer-Verlag, Berlin, pp 155--183

\bibitem[{Topputo et~al(2008)Topputo, Belbruno, and
  Gidea}]{topputo2008resonant}
Topputo F, Belbruno E, Gidea M (2008) Resonant motion, ballistic escape, and
  their applications in astrodynamics. Advances in Space Research 42:1318--1329

\bibitem[{Vaquero and Howell(2014)}]{VaqueroHowell2014}
Vaquero M, Howell KC (2014) Design of transfer trajectories between resonant
  orbits in the {Earth--Moon} restricted problem. Acta Astronautica 94:302--317

\bibitem[{Voyatzis et~al(2005)Voyatzis, Kotoulas, and
  Hadjidemetriou}]{voyatzis2005symmetric}
Voyatzis G, Kotoulas T, Hadjidemetriou JD (2005) Symmetric and nonsymmetric
  periodic orbits in the exterior mean motion resonances with {Neptune}.
  Celestial Mechanics and Dynamical Astronomy 91:191--202

\bibitem[{Werner(2022)}]{werner2022multiple}
Werner MA (2022) Multiple gravity assists for low energy transport in the
  planar circular restricted three-body problem. Master's thesis, Virginia Tech

\bibitem[{Wiggins(1990)}]{wiggins1990geometry}
Wiggins S (1990) On the geometry of transport in phase space {I. Transport} in
  $k$-degree-of-freedom {Hamiltonian} systems, $2 \leq k < \infty$. Physica D:
  Nonlinear Phenomena 44:471--501

\bibitem[{Winter and Murray(1997)}]{winter1997resonance}
Winter OC, Murray CD (1997) Resonance and chaos: {II.} {Exterior} resonances
  and asymmetric libration. Astronomy and Astrophysics 328:399--408

\end{thebibliography}

\end{document}